\documentclass{iopjournal}

\usepackage{amsthm}
\usepackage{amsmath, amssymb, amsfonts, mathtools, bm}
\usepackage{microtype}
\usepackage{makecell}
\usepackage{multicol}
\usepackage{enumitem} %
\usepackage{caption, subcaption, float}

\usepackage{graphicx}
\usepackage{tikz}
\usepackage{pgfplots}
\pgfplotsset{compat=1.18}
\usetikzlibrary{positioning,calc,arrows.meta,decorations.markings}
\tikzset{
  posnode/.style={circle, draw=black, line width=1.6pt, fill=white,
                   minimum size=5mm, inner sep=0pt, font=\small\color{gray!60!black}},
  negnode/.style={circle, draw=black, line width=1.6pt, fill=gray!25,
                 minimum size=5mm, inner sep=0pt, font=\small\color{gray!45!black}},
  posedge/.style={black, line width=1.6pt},
  negedge/.style={red!70!black, line width=1.6pt, dashed},
}

\theoremstyle{plain}
\newtheorem{theorem}{Theorem}[section]
\newtheorem{proposition}[theorem]{Proposition}
\newtheorem{lemma}[theorem]{Lemma}

\theoremstyle{definition}
\newtheorem{definition}{Definition}[section]

\theoremstyle{remark}

\theoremstyle{plain}
\newtheorem*{restatedinner}{\restatedname}
\newenvironment{restated}[2]
  {\def\restatedname{#1~\ref{#2} of the main text}\begin{restatedinner}}
  {\end{restatedinner}}

\newcommand{\sgn}{\operatorname{sign}}

\newcommand{\diag}{\operatorname{diag}}

\begin{document}

\articletype{Topical Review}
\title{A primer on the mathematics of signed networks}

\author{Fernando Diaz-Diaz$^1$\orcid{0000-0002-3292-3913}, Renaud Lambiotte$^2$\orcid{0000-0002-0583-4595}}

\affil{$^1$Universidad Carlos III de Madrid, Departamento de Matemáticas, Grupo Interdisciplinar de Sistemas Complejos, 28911 Leganés, Spain}

\affil{$^2$Mathematical Institute, University of Oxford, Oxford, United Kingdom}

\email{fddiaz@math.uc3m.es}

\begin{abstract}
Signed networks encode interactions of opposing types, such as trust and distrust or cooperation and conflict, with positive edges favouring agreement between their endpoints and negative edges favouring disagreement. In this primer, we develop the mathematics of signed networks around the simple observation that, unlike in unsigned networks, these local constraints on agreement and disagreement may be impossible to satisfy simultaneously. We show how structural balance characterizes whether these constraints are compatible and how the frustration index quantifies their incompatibility. Using the signed Laplacian, we then extend these ideas to continuous vertex states. Along the way, we connect classical combinatorial results on cycles, partitions, and switching with spectral methods and dynamical processes, including consensus, random walks, and coupled oscillators. Our aim is to provide a self-contained introduction that brings together mathematical tools developed across graph theory, social science, physics, and control theory.

\end{abstract}

\section{Introduction}

Networks provide a powerful representation of complex systems. In many situations, interactions come in two opposite kinds, e.g.\ trust and distrust between users of online platforms \cite{leskovec_signed_2010}, cooperation and conflict between countries \cite{diaz-diaz_mathematical_2024}, or activation and inhibition in biological networks \cite{iacono2010determining}. Signed networks capture this distinction by assigning to each edge a positive or a negative sign~\cite{diaz-diaz_signed_2026}. This apparently minor modification has deep consequences, as the relations imposed by the edge signs may conflict with each other: a positive edge requires its endpoints to agree and a negative edge requires them to disagree, but in some networks no configuration can satisfy all these requirements simultaneously. 

The study of signed networks has a long and interdisciplinary history. In the 1940s, Heider investigated which patterns of positive and negative relations are psychologically stable and which produce tension \cite{heider_attitudes_1946, heider_psychology_1958}. Cartwright and Harary translated Heider's insights into graph-theoretic terms. They called a network balanced when it contains no tensions, that is, when all its relations can be satisfied at once, and unbalanced otherwise. Starting from this definition, they showed that a network is balanced if and only if every cycle has an even number of negative edges~\cite{harary_notion_1953, cartwright_structural_1956}. Later, Zaslavsky introduced the concept of switching and built around it a general mathematical theory of signed graphs \cite{zaslavsky_signed_1982}. Physicists encountered the same type of incompatibility (which they called frustration) in spin glasses, where random couplings of both signs make it impossible for the ground state to minimize the energy of every bond~\cite{toulouse_theory_1977}. Similarly, in control theory, the study of consensus dynamics with antagonistic interactions revealed that balance plays a major role in determining whether the system is driven towards consensus or polarization~\cite{altafini_consensus_2013}.  More recently, the increasing availability of large online datasets moved the study of balance from small groups to networks with millions of edges \cite{leskovec_predicting_2010}.

As a consequence of this interdisciplinarity, the literature on signed networks is scattered across communities that use different languages, e.g.\ balance is called polarization in social sciences, lack of frustration in physics and bipartite consensus in control theory. Comprehensive accounts exist, including a mathematical bibliography of signed graphs \cite{zaslavsky_mathematical_2018}, surveys of dynamics \cite{shi_dynamics_2019} and of partitioning methods \cite{traag_partitioning_2019}, and a recent review of theory, methods and applications \cite{diaz-diaz_signed_2026}. However, a newcomer still lacks a short and self-contained entry point to the mathematical core of the field, in which the main results are developed with a common notation and connected to each other.

In this article, we provide such a primer. Since most of the results that we will present are known, the originality of this work lies primarily in the connections that we draw between combinatorial, algebraic and dynamical approaches, which have usually been presented separately. As a common thread, we will ask how many relations can be satisfied at the same time if each edge requires its endpoints to agree when it is positive and to disagree when it is negative. Since Harary~\cite{cartwright_structural_1956}, much of the mathematical work on signed networks has either characterized the case in which all edges can be satisfied, known as structural balance, or measured how far a network is from it. After introducing the basic definitions in Section~\ref{sec:defs}, we will adopt a combinatorial point of view in Section~\ref{sec:balance}, where we will characterize balance through cycles, vertex partitions and switching before introducing the frustration index. In Section~\ref{sec:laplacian}, we will see how balance and frustration are encoded in the spectrum of the signed Laplacian. Next, in Section~\ref{sec:dynamics}, we will frame dynamical processes on signed networks in terms of satisfied and violated relations and show how balance determines their long-time behaviour. We will close by summarizing the main messages and discussing open questions in Section~\ref{sec:conclusion}. To make a first reading easier, we will restrict ourselves to undirected and unweighted networks and keep the bibliography deliberately selective.
\section{Definitions and basic properties}
\label{sec:defs}

\subsection{Signs, degrees, and walks} \label{subsec:walks}

A \emph{signed graph} is a triple $G = (V, E, \sigma)$, where $V$ is a set of $n=|V|$ vertices, $E$ a set of $m=|E|$ edges, and
\(\sigma : E \longrightarrow \{+1, -1\}\)
is the \emph{sign function}, which assigns a sign to every edge. Removing the signs leaves an ordinary graph $(V,E)$, the \emph{underlying graph}. An all-positive (resp.\ all-negative) graph is a graph containing only positive (resp.\ negative) edges. Reversing every sign at once gives the \emph{negation} $-G=(V,E,-\sigma)$. From now on, we assume that the graphs are connected, undirected, unweighted, and simple unless we say otherwise. We also use the terms ``graph'' and ``network'' interchangeably. Table~\ref{tab:notation} collects the notation that we will use.

Every vertex has two associated notions of degree. The \emph{unsigned degree} $d_u$ of a vertex $u$ is the number of edges incident to $u$, regardless of sign. The \emph{net degree} $d^{n}_u$ is the sum of the signs of its incident edges, that is, each positive edge contributes $+1$ and each negative edge contributes $-1$. Equivalently, $d^n_u=d^+_u-d^-_u$, where the \emph{positive degree} $d^+_u$ and the \emph{negative degree} $d^-_u$ are the numbers of positive and negative edges incident to $u$. Unless stated otherwise, the term \emph{degree} will refer to the unsigned degree, as it is the notion used in most practical applications.

Just as individual edges have a sign, we can also assign a sign to collections of edges, such as walks, paths, and cycles. Recall that a \textit{walk} is a sequence of vertices in which consecutive vertices are adjacent, a \textit{path} is a walk in which no vertex is repeated, and a \textit{cycle} is a closed walk of length at least three in which no vertex is repeated except for the first and last, which coincide. The \emph{length} of a walk is its number of edges.  The \textit{sign} of a walk, path, or cycle is the product of the signs of its constituent edges. For a walk $W=(u_0,u_1,\dots,u_k)$, this reads $\sigma(W) = \prod_{i=1}^{k} \sigma(u_{i-1}u_i)$. Hence a walk is positive when it contains an even number of negative edges, and negative otherwise. This matches the familiar rules that the friend of my friend is a friend, the enemy of my enemy is a friend, and the friend of my enemy is an enemy, and extends them to chains of any length. 

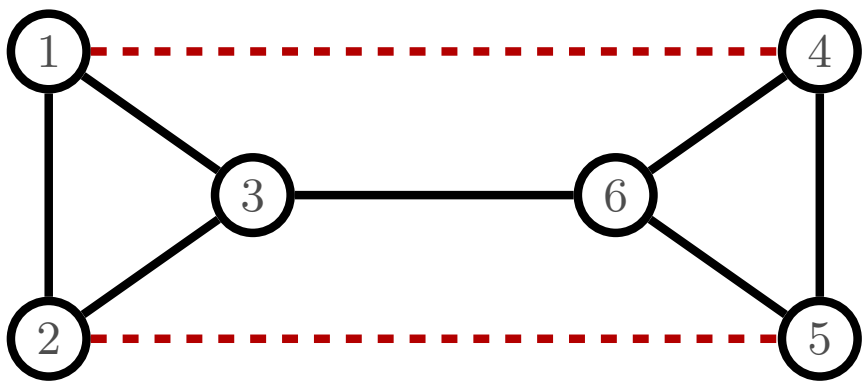
\begin{figure}[htbp]
\centering
\begin{tikzpicture}
\node[posnode] (v1) at (0,1.9) {1};
\node[posnode] (v2) at (0,0) {2};
\node[posnode] (v3) at (1.35,0.95) {3};
\node[posnode] (v6) at (3.75,0.95) {6};
\node[posnode] (v4) at (5.1,1.9) {4};
\node[posnode] (v5) at (5.1,0) {5};
\draw[posedge] (v1)--(v2);
\draw[posedge] (v1)--(v3);
\draw[posedge] (v2)--(v3);
\draw[posedge] (v4)--(v5);
\draw[posedge] (v4)--(v6);
\draw[posedge] (v5)--(v6);
\draw[negedge] (v1)--(v4);
\draw[negedge] (v2)--(v5);
\draw[posedge] (v3)--(v6);
\end{tikzpicture}
\caption{A simple graph to exemplify several of the concepts in this primer. Here and elsewhere, black solid lines denote positive edges and red dashed lines are negative edges. }
\label{fig:running}
\end{figure}

We now illustrate these notions with a simple example that we will revisit throughout this primer. Consider the graph shown in Figure~\ref{fig:running}.

The edge 1$-$2 is positive, so we can write $\sigma(12)=+1$. Similarly, $\sigma(14)=-1$. Every vertex has unsigned degree three, but the net degree varies: $d^{n}_1=d^{n}_2=d^{n}_4=d^{n}_5=1$, while $d^{n}_3=d^{n}_6=3$. Now let us look at the signs of some selected walks. The path $1-4-5-2$ is positive, since it contains two negative edges. By contrast, the path $1-2-5-6$ and the cycle $1-3-6-4-1$ are both negative, as they contain one negative edge.

The \emph{signed adjacency matrix} $A $ is the $n \times n$ matrix defined by
\[
A_{uv} =
\begin{cases}
\sigma(uv) & \text{if } \{u,v\} \in E, \\
0 & \text{otherwise.}
\end{cases}
\]
The matrix $A$ records both which pairs are adjacent and, for each adjacent pair, whether the edge is positive or negative. Because the graph is undirected, $A$ is symmetric, so all of its eigenvalues are real. If we take the entrywise absolute value of $A$, we recover the adjacency matrix of the underlying graph $(V,E)$, which we denote $|A|$. The unsigned degree $d_u$ and the net degree $d^n_u$ are the sums of the $u$-th row of $|A|$ and $A$, respectively.
The signed adjacency matrix of the graph in Figure~\ref{fig:running} is
\[
A =
\begin{pmatrix}
\phantom{-}0 & \phantom{-}1 & \phantom{-}1 & -1 & \phantom{-}0 & \phantom{-}0 \\
\phantom{-}1 & \phantom{-}0 & \phantom{-}1 & \phantom{-}0 & -1 & \phantom{-}0 \\
\phantom{-}1 & \phantom{-}1 & \phantom{-}0 & \phantom{-}0 & \phantom{-}0 & \phantom{-}1 \\
-1 & \phantom{-}0 & \phantom{-}0 & \phantom{-}0 & \phantom{-}1 & \phantom{-}1 \\
\phantom{-}0 & -1 & \phantom{-}0 & \phantom{-}1 & \phantom{-}0 & \phantom{-}1 \\
\phantom{-}0 & \phantom{-}0 & \phantom{-}1 & \phantom{-}1 & \phantom{-}1 & \phantom{-}0
\end{pmatrix}.
\]

The powers of the signed adjacency matrix have a natural combinatorial interpretation. Just as powers of the adjacency matrix count walks in ordinary graphs, powers of the signed adjacency matrix encode both the number and the sign of walks. In particular\footnote{The proofs of all the results in this primer can be found in the Supplementary Information (SI).}:

\begin{theorem}\label{thm:walks}
Let $G=(V,E,\sigma)$ be a signed graph with signed adjacency matrix $A$. For every integer $k\geq 1$, the $(u,v)$-entry of $A^k$ is equal to the number of positive walks of length $k$ from $u$ to $v$ minus the number of negative walks of length $k$ from $u$ to $v$. That is,
\[
(A^k)_{uv}=w_{uv}^+(k)-w_{uv}^-(k),
\]
where $w_{uv}^+(k)$ and $w_{uv}^-(k)$ denote the number of positive and negative walks of length $k$ from $u$ to $v$.
\end{theorem}

As an example, in Figure~\ref{fig:running}, $(A^3)_{13} =4$, because although there are six walks of length three between vertices 1 and 3, five of them are positive ($1-3-1-3$, $1-2-1-3$, $1-4-1-3$, $1-3-2-3$, and $1-3-6-3$), and one is negative ($1-4-6-3$).

\begin{table}[t]
\centering
\begin{tabular}{l>{\raggedright\arraybackslash}p{0.62\textwidth}}
\hline
Symbol & Meaning \\
\hline
$G = (V,E,\sigma)$ & signed graph with vertex set $V$, edge set $E$ and sign function $\sigma$ \\
$\sigma(uv)$ & sign of the edge $\{u,v\}$, equal to $+1$ or $-1$ \\
$n$, $m$ & number of vertices and number of edges \\
$d_u$, $d^n_u$ & unsigned and net degrees of vertex $u$ \\
$A$, $|A|$  & adjacency matrix of the signed graph and its underlying graph\\
$\theta$, $\Theta = \diag(\theta)$ & switching function and switching matrix \\
$G^\theta$ & graph obtained by switching $G$ with respect to $\theta$ \\
$\ell(G)$ & frustration index \\
$D$ & diagonal matrix of unsigned degrees\\
$L = D - A$ & signed Laplacian \\
$B$ & signed incidence matrix ($n\times m$), with $L=BB^{T}$ \\
$\bar L = D-|A|$ & Laplacian of the underlying graph \\
$\lambda_1\le\dots\le\lambda_n$, $\psi_1,\dots,\psi_n$ & eigenvalues of $L$ and corresponding orthonormal eigenvectors \\
$x$, $x_u$ & state vector in $\mathbb{R}^n$ and its value at vertex $u$ \\
$L_{\mathrm{rw}}=D^{-1}L$ & random walk Laplacian \\
\hline
\end{tabular}
\caption{Notation used throughout the primer.}
\label{tab:notation}
\end{table}

\subsection{Graph switching}
\label{sec:switching}

Introducing signs on the edges gives rise to new properties and operations on graphs. The simplest of these is graph switching \cite{zaslavsky_signed_1982}. Switching consists of selecting a subset of vertices and reversing the sign of every edge between that subset and its complement. Formally:

\begin{definition}
Let $G=(V,E,\sigma)$ be a signed graph and let $U\subseteq V$. The \emph{switching} of $G$ with respect to $U$ is the signed graph $G^U=(V,E,\sigma^U)$, where
\[
\sigma^U(uv)=
\begin{cases}
-\sigma(uv), & \text{if exactly one of }u,v\text{ belongs to }U,\\
\phantom{-}\sigma(uv), & \text{otherwise.}
\end{cases}
\]
\end{definition}

\begin{figure}[htbp]
\centering
\begin{subfigure}[t]{0.3\textwidth}
\centering
\begin{tikzpicture}
\node at (2.1,2.6) {\bf Original graph};

\node[negnode] (v1) at (0,1.9) {1};
\node[negnode] (v2) at (0,0) {2};
\node[negnode] (v3) at (1.35,0.95) {3};

\node[posnode] (v6) at (2.75,0.95) {6};
\node[posnode] (v4) at (4.1,1.9) {4};
\node[posnode] (v5) at (4.1,0) {5};

\draw[posedge] (v1)--(v2);
\draw[posedge] (v1)--(v3);
\draw[posedge] (v2)--(v3);

\draw[posedge] (v4)--(v5);
\draw[posedge] (v4)--(v6);
\draw[posedge] (v5)--(v6);

\draw[negedge] (v1)--(v4);
\draw[negedge] (v2)--(v5);
\draw[posedge] (v3)--(v6);
\end{tikzpicture}
\caption{}
\end{subfigure}
\begin{subfigure}[t]{0.3\textwidth}
\centering
\begin{tikzpicture}
    \node at (2.1,2.6) {\bf Switching with respect to $\{1,2,3\}$};
    \node[negnode] (u1) at (0,1.9) {1};
    \node[negnode] (u2) at (0,0) {2};
    \node[negnode] (u3) at (1.35,0.95) {3};

    \node[posnode] (u6) at (2.75,0.95) {6};
    \node[posnode] (u4) at (4.1,1.9) {4};
    \node[posnode] (u5) at (4.1,0) {5};

    \draw[posedge] (u1)--(u2);
    \draw[posedge] (u1)--(u3);
    \draw[posedge] (u2)--(u3);

    \draw[posedge] (u4)--(u5);
    \draw[posedge] (u4)--(u6);
    \draw[posedge] (u5)--(u6);

    \draw[posedge] (u1)--(u4);
    \draw[posedge] (u2)--(u5);
    \draw[negedge] (u3)--(u6);
\end{tikzpicture}
\caption{}
\end{subfigure}

\caption{Illustration of a switching transformation. Given a graph and a set $U$ (panel (a); here, $U=\{1,2,3\}$, shaded in grey), switching with respect to $U$ swaps the signs of every edge with exactly one endpoint in $U$ (panel (b)). }
\label{fig:switching}
\end{figure}
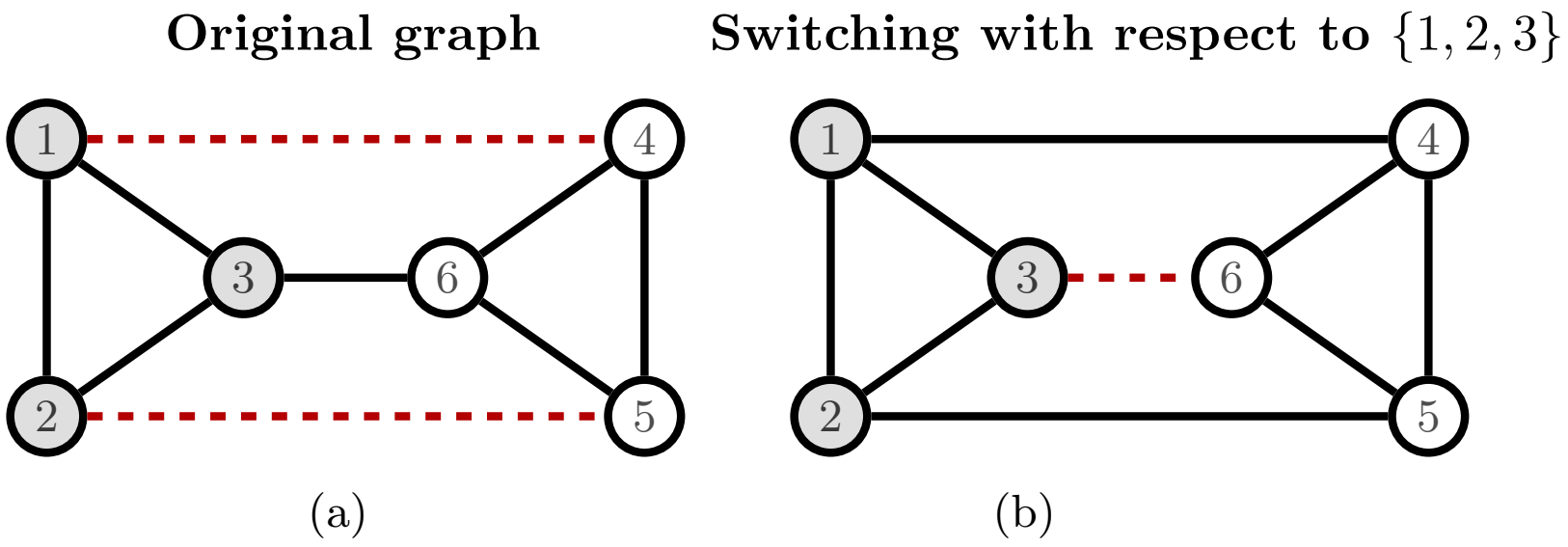

Equivalently, switching can be described by a \emph{switching function}
$\theta:V\to\{\pm1\}$, where $\theta(v)=-1$ if $v\in U$ and
$\theta(v)=1$ otherwise. Then the switched sign function is simply
\(
\sigma^U(uv)=\theta(u)\theta(v)\sigma(uv)
\). To exemplify this operation, consider again our running example. In Figure~\ref{fig:switching}, we show the result of switching the subset $\{1,2,3\}$. Observe that only the edges crossing the cut separating the switched vertices from the rest of the graph change sign; edges with both endpoints inside or outside the switched subset do not change. Note that all cycles have the same sign before and after the switching; for example, the cycle $1-2-5-4-1$ changes from having two negative edges to having zero, but it is still positive. We will soon see that this is the case for any switching.

Switching also has an intuitive interpretation. Let us think of each edge as a relation imposed on its endpoints. Specifically, a positive edge requires them to agree, whereas a negative edge requires them to disagree. To make this precise, we give each vertex $u$ one of two opposite states, $+1$ or $-1$, e.g.\ two opposite opinions. These states form a function $\theta:V\to\{+1,-1\}$, which is the same kind of object as a switching function. So a positive edge $\{u,v\}$ is satisfied when $\theta(u)=\theta(v)$ and a negative edge when $\theta(u)=-\theta(v)$. In both cases, the edge is satisfied when $\theta(u)=\sigma(uv)\theta(v)$, that is, when
\begin{equation}\label{eq:satisfied}
\theta(u)\,\sigma(uv)\,\theta(v)=+1 .
\end{equation}
The sign of an edge in the switched graph $G^\theta$ therefore records whether its relation is satisfied by the states $\theta$. In Figure~\ref{fig:switching}, for example, edges $\{1,4\}$ and $\{3,6\}$ join opposite states, so both change sign. The negative edge $\{1,4\}$ is satisfied and becomes positive, but the positive edge $\{3,6\}$ is violated and becomes negative. We say that an edge whose relation is violated by $\theta$ is \textit{frustrated} with respect to $\theta$.

Even though switching alters the local sign pattern of the graph, many structural and spectral properties are invariant under it. In fact, signed graphs related by switching are often regarded as equivalent representations of the same signed structure. We say that two signed graphs $G_1$ and $G_2$ with the same underlying graph are \emph{switching equivalent} if $G_2=G_1^U$ for some $U\subseteq V$. This is an equivalence relation\footnote{Recall that an equivalence relation is a relation that is reflexive ($G\sim G$ for every $G$), symmetric (if $G_1 \sim G_2$, then $G_2 \sim G_1$) and transitive (if $G_1 \sim G_2$ and $G_2 \sim G_3$, then $G_1 \sim G_3$).}, which we denote as $G_1\sim G_2$. In particular, it is transitive, because switching with respect to $U$ and then to $W$ has the same effect as switching once with respect to the symmetric difference $U\triangle W$.

Like any equivalence relation, switching partitions all possible sign functions on a fixed underlying graph into switching classes. A quantity that depends only on the switching class, and not on the particular sign function chosen within it, is a \emph{switching invariant}. The most important example of a switching invariant is the sign of any cycle. Switching a vertex changes the signs of exactly two edges of every cycle through
it, so the product of the signs does not change (see the SI for a proof). Note that two signed graphs having the same underlying graph is not sufficient for them to be switching equivalent. If a cycle is positive in one of them and negative in the other, no switching can transform one graph into the other, since any switching must preserve the sign of the cycle. For example, the running example of Figure~\ref{fig:running} is not switching equivalent to the all-positive graph with the same underlying graph, because the cycle $1-3-6-4-1$ is negative in the former and positive in the latter. Conversely, two signed graphs with the same underlying graph are switching equivalent whenever every cycle has the same sign in both~\cite{zaslavsky_signed_1982}.

Switching operations can be written compactly using matrix algebra \cite{zaslavsky_matrices_2013}. If we rewrite the switching function $\theta$ as a diagonal \emph{switching matrix} $\Theta = \diag(\theta)$, then the adjacency matrix of the switched graph can be obtained via the following similarity transformation\footnote{Note that $\Theta = \Theta^{ T}$ and $\Theta^2 = I$, so $\Theta$ is its own inverse.}:
\[
A(G^\theta) = \Theta\, A(G)\, \Theta^{-1} .
\]
Checking entrywise, $(\Theta A \Theta^{-1})_{uv} = \theta(u) A_{uv} \theta(v)$, which reproduces the definition of $\sigma^U$. Switching is therefore a {similarity transformation} by an involution. Because similar matrices have the same eigenvalues with the same multiplicities, we have proven the following:

\begin{proposition} \label{prop:switching-invariance}
The spectrum of the signed adjacency matrix is a switching invariant. Two signed graphs that differ only by switching have identical eigenvalues.
\end{proposition}

Switching plays for signed graphs the role that relabelling vertices plays for ordinary ones. Isomorphic graphs are distinct but redundant descriptions of the same object, and so are signed graphs in the same switching class, at least as far as switching-invariant properties are concerned. So, just as a graph measure should not depend on how we label the vertices, many measures of the signed structure should not depend on which member of the switching class we use to describe it. As we shall see next, one of the most fundamental properties of signed graphs can be characterized precisely in terms of switching.

\section{Structural balance}
\label{sec:balance}

In Section~\ref{sec:switching}, we interpreted a switching function $\theta$ as an assignment of states $\pm1$ to the vertices. Under this interpretation, an edge $\{u,v\}$ is satisfied when $\theta$ fulfils Eq.~\eqref{eq:satisfied}, that is, when a positive edge joins vertices in the same state or a negative edge joins vertices in opposite states.  A natural question to ask is whether all the relations imposed by a signed graph can be satisfied at the same time. In other words, can a graph be switched into an all-positive graph? The graphs that fulfil this property are said to be \textit{structurally balanced} and, in some sense, they are equivalent to an unsigned graph. Thus, unsurprisingly, they have attractive properties that have been studied by mathematicians for decades. 

Defining balance in terms of switching is rather abstract. Fortunately, we can easily rewrite the definition in terms of partitions. Each function $\theta$ splits the vertices into two groups, one containing the vertices in state $+1$, and the other containing the vertices in state $-1$.  All the relations are then satisfied when every positive edge is inside one of these groups and every negative edge connects different groups. Conversely, given such a partition, assigning the state $\theta(u)=+1$ to the vertices of one group and $\theta(u)=-1$ to those of the other satisfies all the relations and gives an all-positive switched graph. As a consequence, we can define balance in more intuitive terms~\cite{harary_notion_1953, cartwright_structural_1956}.

\begin{definition}\label{def:balance}
A signed graph $G=(V,E,\sigma)$ is \emph{structurally balanced}, or simply \emph{balanced}, if its vertex set can be partitioned into two subsets $V_1$ and $V_2$ (one possibly empty), called \emph{balanced factions}, such that every positive edge joins two vertices in the same subset and every negative edge joins vertices in different subsets. Otherwise, $G$ is \emph{unbalanced}.
\end{definition}

This definition focuses on how to partition the network as a whole. However, balance can also be characterized through the signs of the cycles, without searching for a partition. Let us follow a cycle and record the state of each vertex that we visit. Every positive edge keeps the state, whereas every negative edge reverses it. When we return to the starting vertex, its state must coincide with the initial one, so the cycle must contain an even number of negative edges. Harary showed that this condition is also sufficient. We can now group together all the equivalent ways of defining balance:

\begin{theorem}[Harary \cite{harary_notion_1953}; Zaslavsky \cite{zaslavsky_signed_1982}]
\label{thm:harary}
For a signed graph $G$, the following statements are equivalent.
\begin{enumerate}[noitemsep]
\item $G$ is balanced.
\item $G$ can be switched into an all-positive graph.\label{it:switching}
\item Every cycle of $G$ is positive.
\item Any two paths joining the same pair of vertices have the same sign.
\end{enumerate}
\end{theorem}

\begin{figure}[t]
\centering
\tikzset{
  neghalo/.style={red!20, line width=8pt, line cap=round, line join=round},
  poshalo/.style={blue!18, line width=8pt, line cap=round, line join=round},
  coltitle/.style={font=\bfseries\small},
  rowtitle/.style={font=\bfseries\small, rotate=90},
}
\newcommand{\bncoords}[2]{
  \coordinate (1) at ($(#1,#2)+(0,1.9)$);
  \coordinate (2) at ($(#1,#2)+(0,0)$);
  \coordinate (3) at ($(#1,#2)+(0.6,0.95)$);
  \coordinate (6) at ($(#1,#2)+(1.7,0.95)$);
  \coordinate (4) at ($(#1,#2)+(2.3,1.9)$);
  \coordinate (5) at ($(#1,#2)+(2.3,0)$);
}
\newcommand{\bnedges}[3]{
  \draw[posedge] (1)--(2); \draw[posedge] (1)--(3); \draw[posedge] (2)--(3);
  \draw[posedge] (4)--(5); \draw[posedge] (4)--(6); \draw[posedge] (5)--(6);
  \draw[#1] (1)--(4); \draw[#2] (2)--(5); \draw[#3] (3)--(6);
}
\newcommand{\bnnodesplain}{\foreach \v in {1,...,6} \node[posnode] at (\v) {\v};}
\newcommand{\bnnodesstates}{\foreach \v in {1,2,3} \node[negnode] at (\v) {\v};
                            \foreach \v in {4,5,6} \node[posnode] at (\v) {\v};}
\newcommand{\bnpathhalos}[2]{
  \draw[#1!25, line width=5pt, line cap=round] (3)--(6);
  \draw[#2!25, line width=5pt, line cap=round, line join=round] (3)--(1)--(2)--(5)--(6);
}
\newcommand{\bnmidarrow}[3]{
  \draw[#1!80!black, line width=1.3pt, -{Stealth[length=3.2mm, width=2.6mm]}]
    ($(#2)!0.40!(#3)$) -- ($(#2)!0.62!(#3)$);
}
\newcommand{\bnpatharrows}[2]{
  \bnmidarrow{#1}{3}{6}
  \bnmidarrow{#2}{3}{1} \bnmidarrow{#2}{1}{2} \bnmidarrow{#2}{2}{5} \bnmidarrow{#2}{5}{6}
}
\begin{tikzpicture}
\def\dx{3.5}
\def\ytop{2.85}
\foreach \t [count=\i from 0] in {Partition, Switching, Cycles, Paths}
  \node[coltitle] at ({\i*\dx+1.15}, {\ytop+2.45}) {\t};
\node[rowtitle] at (-0.7, {\ytop+0.95}) {Balanced};
\node[rowtitle] at (-0.7, 0.95) {Unbalanced};
\bncoords{0}{\ytop}
\bnedges{negedge}{negedge}{negedge}
\bnnodesstates
\bncoords{\dx}{\ytop}
\bnedges{posedge}{posedge}{posedge}
\bnnodesstates
\bncoords{2*\dx}{\ytop}
\draw[poshalo] (1)--(3)--(6)--(4)--cycle;
\bnedges{negedge}{negedge}{negedge}
\bnnodesplain
\bncoords{3*\dx}{\ytop}
\bnpathhalos{red}{red}
\bnedges{negedge}{negedge}{negedge}
\bnpatharrows{red}{red}
\bnnodesplain
\bncoords{0}{0}
\draw[neghalo] (3)--(6);
\bnedges{negedge}{negedge}{posedge}
\bnnodesstates
\bncoords{\dx}{0}
\bnedges{posedge}{posedge}{negedge}
\bnnodesstates
\bncoords{2*\dx}{0}
\draw[neghalo] (1)--(3)--(6)--(4)--cycle;
\bnedges{negedge}{negedge}{posedge}
\bnnodesplain
\bncoords{3*\dx}{0}
\bnpathhalos{blue}{red}
\bnedges{negedge}{negedge}{posedge}
\bnpatharrows{blue}{red}
\bnnodesplain
\end{tikzpicture}
\caption{The four characterizations of structural balance on a balanced graph (top row) and on the running example of Figure~\ref{fig:running} (bottom row). Partition: the white and grey vertices form the two groups, and a red halo marks the relation violated by the partition in the unbalanced case. Switching: the graph obtained by switching the grey vertices. Cycles: the cycle $1-3-6-4-1$, with a blue halo if it is positive and a red halo if it is negative. Paths: the two paths $3-6$ and $3-1-2-5-6$, marked in blue if positive and in red if negative, and with arrows that indicate the direction of the path.}
\label{fig:balance-notions}
\end{figure}
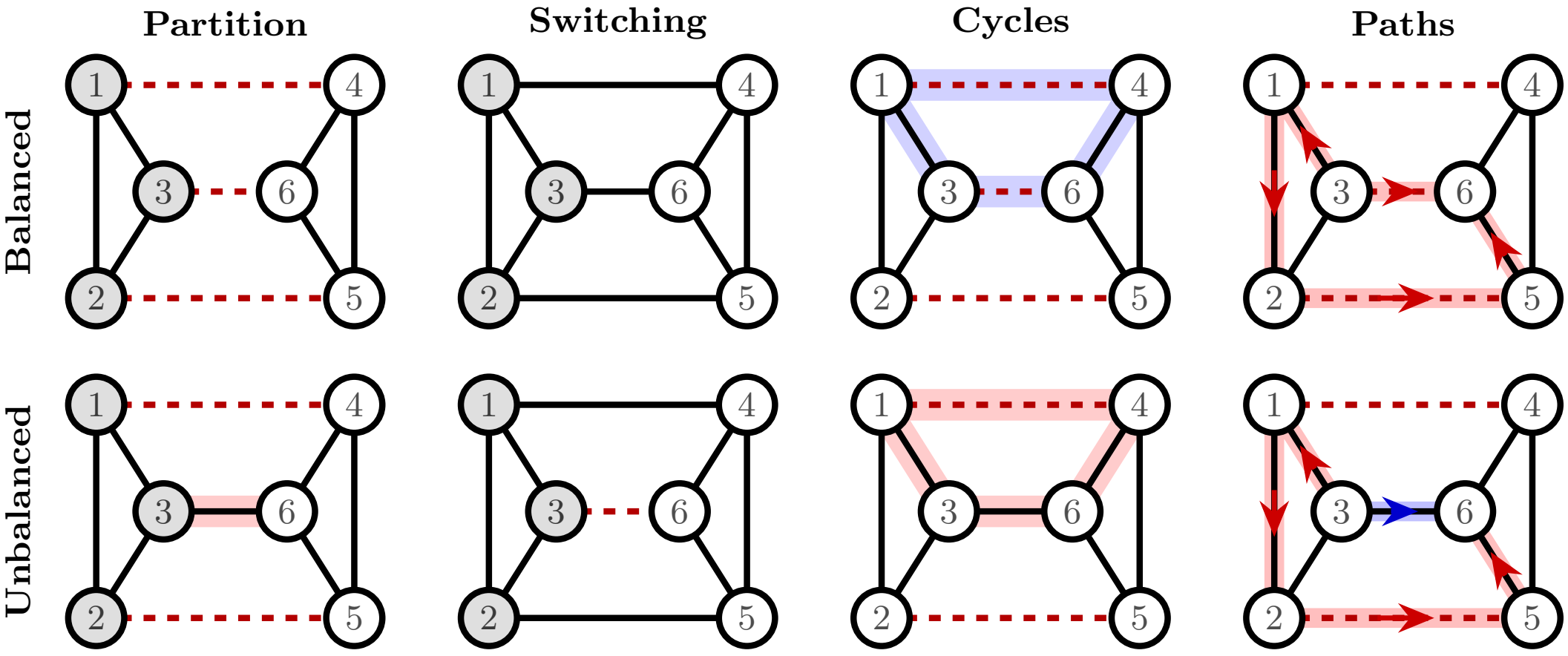

Let us illustrate Theorem~\ref{thm:harary} on two concrete networks that differ only in the sign of one edge, $\{3,6\}$ (Figure~\ref{fig:balance-notions}). In the balanced graph (top row), the grey and white vertices form a partition in which every positive edge is inside a group and every negative edge joins the two groups, so switching the grey vertices gives an all-positive graph. Accordingly, all cycles (e.g.\ the cycle $1-3-6-4-1$) are positive, and all paths between any given pair of vertices (e.g.\ the two paths $3\to 6$ and  $3\to1\to2\to5\to6$) have the same sign. In the running example (bottom row), which is unbalanced, every characterization fails. The partition violates the relation of the edge $\{3,6\}$, so this edge becomes negative after switching. The cycle $1-3-6-4-1$ is negative and the two paths from $3$ to $6$ have opposite signs. 

Although we have introduced balance through the notion of satisfied relations, it was historically defined through cycles. Heider's central idea was that people prefer triadic relationships that feel cognitively consistent \cite{heider_attitudes_1946, heider_psychology_1958}, like two friends with a common enemy. In our language, these consistent triads correspond to positive triangles. Cartwright and Harary extended this principle to networks of arbitrary size \cite{cartwright_structural_1956}, defining balanced networks as those containing only positive cycles\footnote{Heider's and Harary's notions of balance are not equivalent. For example, Heider's theory considers only small motifs, so a network whose unbalanced cycles are all long is balanced in Heider's sense but not in Harary's. Conversely, Heider considers relations of different types, e.g.\ liking, ownership or belonging, which a signed network cannot fully capture (see Chapter 3 of~\cite{diaz-diaz_signed_2026}).}. By Theorem~\ref{thm:harary}, this conceptualization is equivalent to ours.

We can also express balance in matrix form. If we list the vertices of the faction $V_1$ first and those of $V_2$ second, the adjacency matrix of a balanced graph has the block form
$A=\left(\begin{array}{c|c} + & - \\ \hline - & +\\ \end{array}\right),$
where each ``$+$'' denotes a matrix with entries in $\{0,+1\}$ and each ``$-$'' a matrix with entries in $\{0,-1\}$. Switching the second faction via
$\Theta=\left(\begin{array}{c|c} I & 0 \\ \hline 0 & -I\\ \end{array}\right)$
reverses the sign of the off-diagonal blocks, so that
$\Theta A\Theta=|A|.$
A balanced graph can thus be thought of as ``an unsigned graph in disguise''. Whenever a graph is balanced, we can switch it to an unsigned graph, analyse its unsigned adjacency matrix $|A|$ with standard tools, and then switch back to the signed setting.

We end this section by noting that structural balance can be understood as the signed counterpart of bipartiteness. A graph is bipartite if and only if every cycle has even length, whereas a signed graph is balanced if and only if every cycle contains an even number of negative edges. Likewise, the vertex set of a bipartite graph can be partitioned into two subsets so that every edge joins different subsets, whereas the vertex set of a balanced graph can be partitioned into two balanced factions so that every negative edge joins different subsets and every positive edge joins vertices within the same subset. Bipartiteness can even be seen as a special case of balance. Indeed, an all-negative signed graph is balanced if and only if it is bipartite.

\subsection{Weak balance}

With only two states, a balanced network splits into at most two factions. In practice, however, social and political systems often contain more than two factions. To describe this type of configuration, Davis \cite{davis_clustering_1967} allowed an arbitrary number of states and relaxed the relation imposed by a negative edge. Positive edges still require their endpoints to be in the same state, but negative edges only require their endpoints to be in different states\footnote{In statistical physics terms, balance corresponds to the Ising model, whose spins take only two values, and weak balance to the Potts model, whose spins take $q\ge2$ values and whose negative couplings only require neighbouring spins to be different.}. As with balance, we can group the vertices that share the same state, which leads to the following definition:

\begin{definition}
A signed graph $G=(V,E,\sigma)$ is \emph{weakly balanced} if its vertex set can be partitioned into some number $k\ge1$ of subsets $V_1,\ldots,V_k$ such that every positive edge joins two vertices in the same subset and every negative edge joins vertices in different subsets.
\end{definition}

\begin{figure}[htbp]
\centering

\begin{tikzpicture}[scale=0.75]
  \node[posnode] (B) at (0,4) {B};
  \node[posnode] (A) at (-1.1,3.1) {A};
  \node[posnode] (C) at (1.1,3.1) {C};
  \node[posnode] (D) at (-2.9,1.4) {D};
  \node[posnode] (I) at (2.9,1.4) {I};
  \node[posnode] (E) at (-3.4,-0.2) {E};
  \node[posnode] (H) at (3.4,-0.2) {H};
  \node[posnode] (F) at (-1.9,-0.9) {F};
  \node[posnode] (G) at (1.9,-0.9) {G};

  \draw[posedge] (A) -- (B);
  \draw[posedge] (B) -- (C);
  \draw[posedge] (A) -- (C);
  \draw[posedge] (D) -- (E);
  \draw[posedge] (D) -- (F);
  \draw[posedge] (E) -- (F);
  \draw[posedge] (G) -- (H);
  \draw[posedge] (G) -- (I);
  \draw[posedge] (H) -- (I);

  \draw[negedge] (A) -- (D);
  \draw[negedge] (D) -- (G);
  \draw[negedge] (G) -- (A);
  \draw[negedge] (B) -- (E);
  \draw[negedge] (E) -- (H);
  \draw[negedge] (H) -- (B);
  \draw[negedge] (C) -- (F);
  \draw[negedge] (F) -- (I);
  \draw[negedge] (I) -- (C);
\end{tikzpicture}

\caption{A weakly balanced signed network with three factions, $V_1=\{A,B,C\}$, $V_2=\{D,E,F\}$, and $V_3=\{G,H,I\}$. All positive edges are within a faction and all negative edges join different ones.}
\label{fig:weak-balance}
\end{figure}
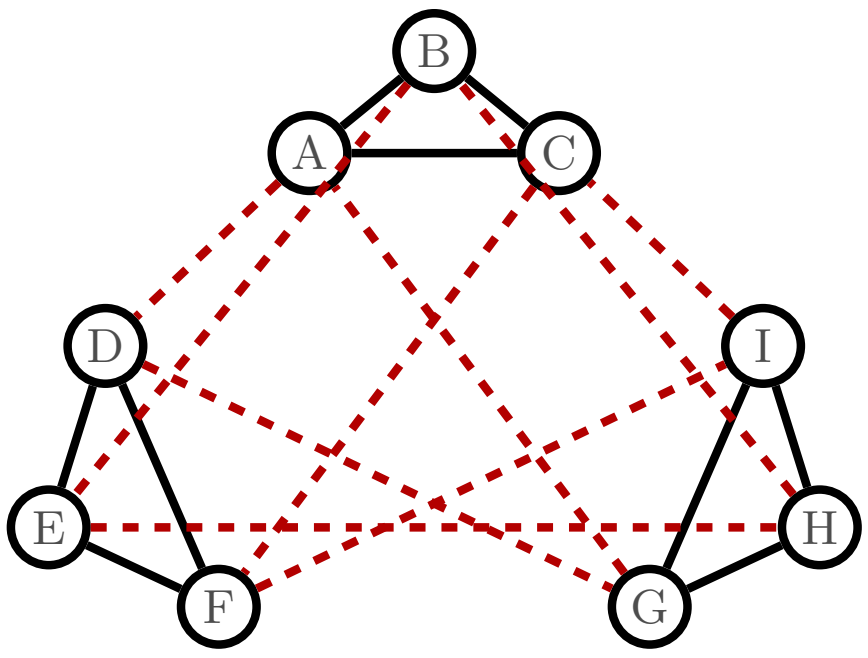

Structural balance is recovered as the special case $k\le2$. For this reason, structural balance is also called \emph{strong balance}. Figure~\ref{fig:weak-balance} shows an example of a weakly balanced graph and its partition into three factions\footnote{The number of factions of a weakly balanced network is not unique, because we can merge two factions that are not joined by a negative edge, or divide a faction into groups that are not joined by a positive edge, without violating any relation.}.

Allowing more states (or subsets) makes some negative cycles harmless. For example, a triangle with only negative edges is negative, but its relations are satisfied if each vertex can take a different state. This can be seen, for instance, in triangle  $A,D,G$ of Figure \ref{fig:weak-balance}. Nevertheless, some negative cycles are still impossible to satisfy. In a cycle with exactly one negative edge, the positive edges force all the vertices into the same state, which contradicts the negative edge. Davis showed that these cycles are the only obstruction to weak balance, in analogy with Harary's theorem:

\begin{theorem}[Davis~\cite{davis_clustering_1967}]\label{thm:davis}
A signed graph is weakly balanced if and only if it does not contain any cycle with exactly one negative edge.
\end{theorem}

\subsection{Antibalance}
\label{sec:antibalance}

So far, positive edges have required agreement and negative edges disagreement. From a mathematical point of view, however, nothing prevents us from reversing these relations, so that positive edges require their endpoints to be in opposite states and negative edges require them to be in the same state. A graph in which all the reversed relations can be satisfied at the same time is called \emph{antibalanced} \cite{harary_structural_1957}:

\begin{definition}
A signed graph $G=(V,E,\sigma)$ is \emph{antibalanced} if its vertex set can be partitioned into two subsets $V_1$ and $V_2$ (one possibly empty) such that every negative edge joins two vertices in the same subset and every positive edge joins vertices in different subsets.
\end{definition}

Equivalently, $G$ is antibalanced if and only if its negation $-G$ is balanced. Applying Theorem~\ref{thm:harary} to $-G$, a graph is therefore antibalanced if and only if it can be switched into an all-negative graph, or equivalently if and only if every cycle contains an even number of positive edges.

Balance and antibalance are often presented as opposite notions, but they are not mutually exclusive. A signed tree, for example, is both balanced and antibalanced because it contains no cycles. At the other extreme, a graph may satisfy neither property, as in the example of Figure \ref{fig:running}. 

\subsection{The double cover}
\label{sec:double-cover}

Balance and antibalance have a transparent interpretation in terms of an unsigned graph with twice as many vertices. The idea is to keep track of signs by duplicating vertices. Every vertex $u$ of $G$ gets two copies, $u^+$ and $u^-$. A positive edge $\{u,v\}$ joins $u^+$ with $v^+$ and $u^-$ with $v^-$, whereas a negative edge joins $u^+$ with $v^-$ and $u^-$ with $v^+$. The resulting unsigned graph $\widetilde G$, with $2n$ vertices and $2m$ edges, is called the \emph{double cover} of $G$ in topology and graph theory~\cite{zaslavsky_signed_1982}, and the \emph{Gremban expansion} in numerical linear algebra and network science~\cite{gremban_combinatorial_1996,fox_numerical_2017,diaz-diaz_gremban_2025}. Intuitively, $u^+$ and $u^-$ represent $u$ seen as a friend and as an enemy. Indeed, a walk in $G$ from $u$ to $v$ lifts to a walk in $\widetilde G$ that starts at $u^+$ and ends at $v^+$ if the walk is positive, and at $v^-$ if it is negative. In particular, a negative cycle through $u$ lifts to a path from $u^+$ to $u^-$, which connects the two copies (Figure~\ref{fig:doublecover}). This observation leads to the following characterization of balance as connectivity and antibalance as bipartiteness:

\newcommand{\dccoords}{
  \foreach \v/\x/\y in {1/0/1.3,2/0/0,3/0.85/0.65,6/1.95/0.65,4/2.8/1.3,5/2.8/0}
    \coordinate (g\v) at (\x,{\y+6.0});
  \foreach \v/\x/\y in {1/0/1.3,2/0/0,3/0.85/0.65,6/1.95/0.65,4/2.8/1.3,5/2.8/0}{
    \coordinate (p\v) at (\x,{\y+3.1});
    \coordinate (m\v) at (\x,\y);}
  \draw[-{Stealth}, black, line width=0.8pt] (1.4,5.75) -- (1.4,4.75);
}
\newcommand{\dcsigned}[4]{
  \draw[#1] (g1)--(g2); \draw[#1] (g1)--(g3); \draw[#1] (g2)--(g3);
  \draw[#1] (g4)--(g5); \draw[#1] (g4)--(g6); \draw[#1] (g5)--(g6);
  \draw[#2] (g1)--(g4); \draw[#3] (g2)--(g5); \draw[#4] (g3)--(g6);
  \foreach \v in {1,...,6} \node[snA] at (g\v) {$\v$};
}
\newcommand{\coverpos}[2]{\draw[cedge] (p#1)--(p#2); \draw[cedge] (m#1)--(m#2);}
\newcommand{\coverneg}[2]{\draw[cedge] (p#1)--(m#2); \draw[cedge] (m#1)--(p#2);}
\newcommand{\covertriangles}[1]{#1{1}{2} #1{1}{3} #1{2}{3} #1{4}{5} #1{4}{6} #1{5}{6}}
\newcommand{\pl}{^{+}}
\newcommand{\mi}{^{-}}
\newcommand{\covernodesplain}{\foreach \v in {1,...,6} {\node[snA] at (p\v) {$\v\pl$}; \node[snA] at (m\v) {$\v\mi$};}}
\newcommand{\covernodestwo}{
  \foreach \v in {1,2,3} {\node[snA] at (p\v) {$\v\pl$}; \node[snB] at (m\v) {$\v\mi$};}
  \foreach \v in {4,5,6} {\node[snB] at (p\v) {$\v\pl$}; \node[snA] at (m\v) {$\v\mi$};}}
\begin{figure}[t]
\centering
\tikzset{
  sposedge/.style={black, line width=1pt},
  snegedge/.style={red!70!black, line width=1pt, dashed},
  cedge/.style={black, line width=0.8pt},
  snA/.style={circle, draw=black, line width=0.8pt, fill=white, minimum size=5.2mm, inner sep=0pt, font=\footnotesize\color{black!75}},
  snB/.style={snA, fill=gray!25},
  cyclepath/.style={red!25, line width=5pt, line cap=round, line join=round},
}
\begin{subfigure}[b]{0.31\textwidth}\centering
\begin{tikzpicture}
  \node[font=\bfseries\normalsize] at (1.4,8.1) {Balanced};
  \dccoords
  \dcsigned{sposedge}{snegedge}{snegedge}{snegedge}
  \covertriangles{\coverpos}
  \coverneg{1}{4} \coverneg{2}{5} \coverneg{3}{6}
  \covernodestwo
\end{tikzpicture}\caption{}\end{subfigure}\hfill
\begin{subfigure}[b]{0.31\textwidth}\centering
\begin{tikzpicture}
  \node[font=\bfseries\normalsize] at (1.4,8.1) {Antibalanced};
  \dccoords
  \dcsigned{snegedge}{sposedge}{sposedge}{sposedge}
  \covertriangles{\coverneg}
  \coverpos{1}{4} \coverpos{2}{5} \coverpos{3}{6}
  \covernodestwo
\end{tikzpicture}\caption{}\end{subfigure}\hfill
\begin{subfigure}[b]{0.31\textwidth}\centering
\begin{tikzpicture}
  \node[font=\bfseries\normalsize] at (1.4,8.1) {Unbalanced};
  \dccoords
  \draw[cyclepath] (p1)--(p3)--(p6)--(p4)--(m1);
  \dcsigned{sposedge}{snegedge}{snegedge}{sposedge}
  \covertriangles{\coverpos}
  \coverneg{1}{4} \coverneg{2}{5} \coverpos{3}{6}
  \covernodesplain
\end{tikzpicture}\caption{}\end{subfigure}
\caption{The double cover of three signed graphs. Each panel shows a signed graph (top) and its double cover (bottom). (a) The balanced graph of Figure~\ref{fig:balance-notions} (top row). Its double cover consists of two disjoint copies of the underlying graph, distinguished by the fill of the vertices. Every edge of this double cover joins two vertices with the same colour. (b) An antibalanced graph, whose double cover is bipartite. Every edge of this double cover joins a white vertex with a grey vertex. (c) The running example, which is neither balanced nor antibalanced and whose double cover is connected. The red halo marks the path $1^+-3^+-6^+-4^+-1^-$, which lifts the negative cycle $1-3-6-4-1$.}
\label{fig:doublecover}
\end{figure}
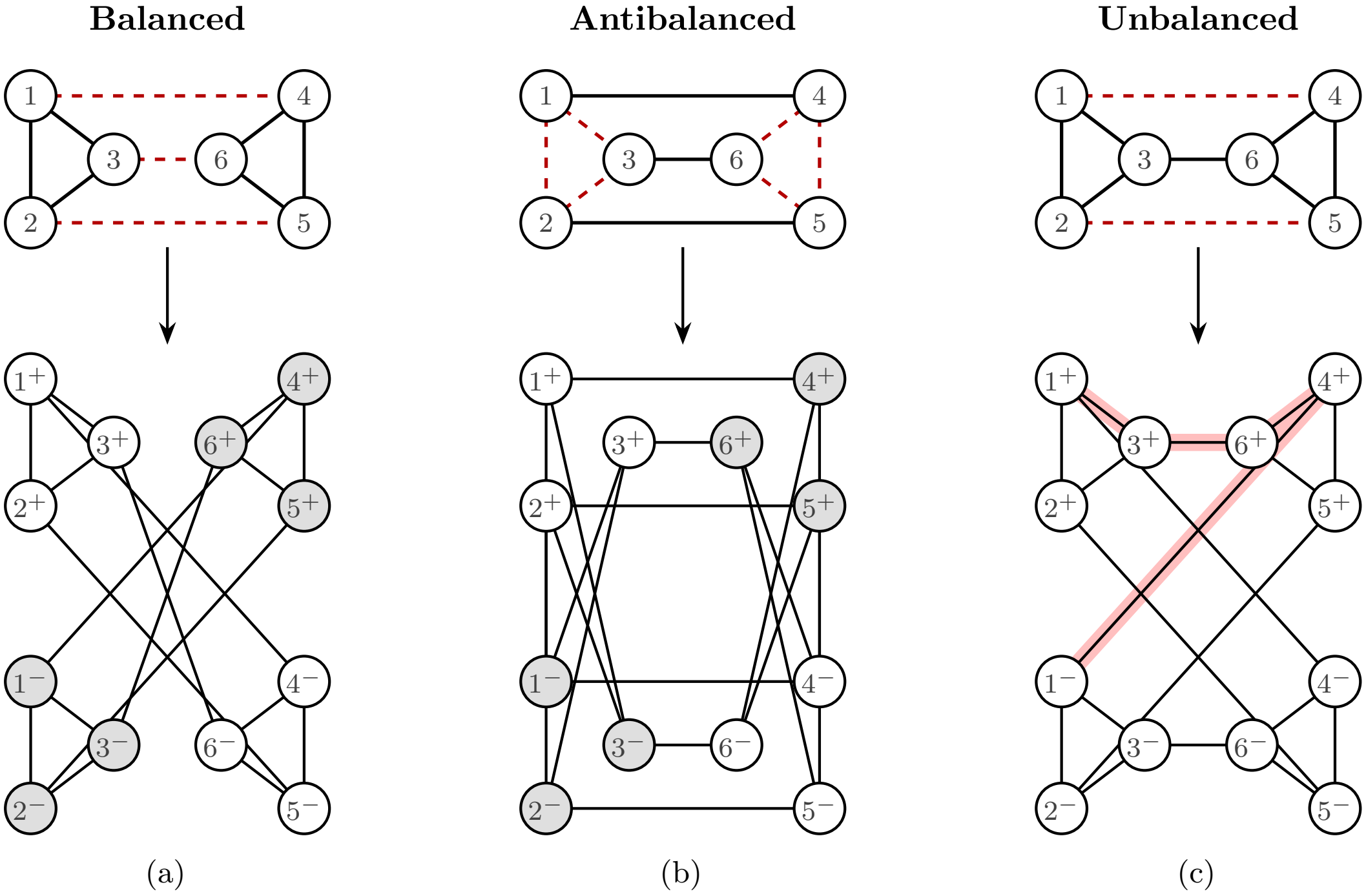

\begin{proposition}\label{prop:double-cover}
Let $G$ be a connected signed graph and let $\widetilde G$ be its double cover. Then $G$ is balanced if and only if $\widetilde G$ is disconnected, in which case $\widetilde G$ consists of two copies of the underlying graph. If, moreover, the underlying graph of $G$ is not bipartite, then $G$ is antibalanced if and only if $\widetilde G$ is bipartite.
\end{proposition}

The spectrum of the double cover also allows us to analyse the spectra of $A$ and $|A|$ at the same time. Let $A^+$ and $A^-$ be the adjacency matrices of the subgraphs formed by the positive and by the negative edges, so that $A=A^+-A^-$ and $|A|=A^++A^-$. If we list the vertices $u^+$ first and the vertices $u^-$ second, the adjacency matrix of $\widetilde G$ and its transformation by the orthogonal matrix $U$ are
\begin{equation}\label{eq:double-cover}
\widetilde A=\begin{pmatrix} A^+ & A^-\\ A^- & A^+\end{pmatrix},
\qquad
U\widetilde AU^{T}=\begin{pmatrix} |A| & 0\\ 0 & A\end{pmatrix},
\qquad
U=\frac{1}{\sqrt2}\begin{pmatrix} I & I\\ I & -I\end{pmatrix}.
\end{equation}
Hence the eigenvalues of $\widetilde A$ are those of $|A|$ together with those of $A$. 

Beyond these structural results, the double cover is a practical tool. Gremban introduced it to solve linear systems involving signed Laplacians with methods designed for unsigned ones~\cite{gremban_combinatorial_1996,fox_numerical_2017}, and it has been used to detect communities and factions at the same time~\cite{diaz-diaz_gremban_2025}. We will use it again for the signed Laplacian in Section~\ref{sec:kernel} and for random walks in Section~\ref{sec:rw}.

\subsection{Degree of balance}

According to the mathematical definition, balance is a binary property: a signed network is either balanced or unbalanced. However, this binary classification is too coarse for empirical applications, where perfectly balanced networks are rare. A more informative question is how much a network deviates from perfect balance, a question already considered by Harary~\cite{cartwright_structural_1956,harary_measurement_1959}. Here we will discuss two common approaches to quantify this \textit{degree of balance}. The two approaches build on different characterizations of balance in Theorem~\ref{thm:harary}. The first measures balance through cycles, or more precisely through closed walks. The second looks for the partition of the network that violates the fewest relations, and measures balance by the number of edges whose relation is violated\footnote{Note that a balance index measures how close a network is to balance, not whether this closeness is statistically significant, which requires a comparison with an appropriate null model~\cite{hao2024proper,gallo_testing_2024}. Whether empirical networks are significantly balanced is still debated \cite{diaz-diaz_signed_2026}.}.

\subsubsection{Walk-based indices}

Walk-based indices exploit the result of Theorem~\ref{thm:harary}, according to which every cycle of a balanced network is positive. The fraction of positive cycles would therefore indicate how close a network is to balance. However, counting cycles is computationally prohibitive, since their number may grow exponentially with the size of the network. A common approach is therefore to use closed walks instead, which can be counted efficiently with the powers of the adjacency matrix (Section~\ref{subsec:walks}). These indices then aggregate closed walks of different lengths into a single number, with weights that typically penalize longer walks. Depending on how walks of different lengths are weighted, the resulting index
captures balance at different length scales. 

To build these indices, recall from Section~\ref{subsec:walks} that $(A^k)_{uu} = w^+_{uu}(k) - w^-_{uu}(k)$, where $w^\pm_{uu}(k)$ are the numbers of positive and negative closed walks of length $k$ based at $u$. The same argument applied to $|A|$ gives $(|A|^k)_{uu} = w^+_{uu}(k) + w^-_{uu}(k)$. Hence $-(|A|^k)_{uu} \le (A^k)_{uu} \le (|A|^k)_{uu}$, with equality on the right if and only if all closed walks of length $k$ based at $u$ are positive. To combine all lengths, we will weight the walks of length $k$ by a coefficient $\omega_k \ge 0$ that decays fast enough to ensure convergence, and define the function $f$ through its Taylor expansion around zero, $f(x) = \sum_{k \ge 0} \omega_k x^k$, so that $f(A)=\sum_{k\ge0}\omega_k A^k$. We then define the index\footnote{Here we focus on indices for strong balance. Analogous indices for weak balance exist, but their expressions are less straightforward; see, for example, \cite{kirkley_balance_2019, talaga_polarization_2023}.}
\begin{equation}
K_f(G) \;=\; \frac{\operatorname{tr} f(A)}{\operatorname{tr} f(|A|)}.
\notag
\end{equation}

\begin{proposition}\label{prop:Kf}
For any signed graph $G$, $K_f(G)$ is switching-invariant. Moreover, if $\operatorname{tr}f(|A|)>0$, then $-1 \le K_f(G) \le 1$, and if $\omega_k > 0$ for every $k \ge 0$, then $K_f(G) = 1$ if and only if $G$ is balanced.
\end{proposition}

Many indices in the literature correspond to particular choices of the weights $\omega_k$ \cite{kirkley_balance_2019}. The weights $\omega_k=\beta^k/k!$, with $\beta>0$, give the Estrada--Benzi index $K_{\mathrm{EB}}(G)=\operatorname{tr}e^{\beta A}/\operatorname{tr}e^{\beta |A|}$ \cite{estrada_walk-based_2014,diaz-diaz_mathematical_2024}. The geometric weights $\omega_k=\alpha^k$ give a Katz-type index \cite{singh_measuring_2017}, which converges for $0<\alpha<1/\rho(|A|)$, where $\rho(|A|)$ is the largest eigenvalue of $|A|$. In both cases, the parameter ($\beta$ or $\alpha$) sets the characteristic length of the walks: small values give more importance to short walks, whereas large values give more weight to long ones. At the other extreme, setting $\omega_3=1$ and every other weight to zero gives the triangle index
\begin{equation}
K_{\triangle}(G)=\frac{\operatorname{tr}A^{3}}{\operatorname{tr}|A|^{3}}=\frac{T^{+}-T^{-}}{T^{+}+T^{-}},
\notag
\end{equation}
where $T^{+}$ and $T^{-}$ are the numbers of positive and negative triangles. This index is widely used \cite{leskovec_predicting_2010} because it is cheap to compute and easy to interpret, and because it captures social mechanisms such as transitivity. However, it cannot capture imbalances produced by cycles of length larger than three. For example, it equals $1$ on the running example of Figure~\ref{fig:running} because the two triangles of the graph are positive, even though the network is unbalanced. It is also undefined on triangle-free graphs.

\subsubsection{Frustration indices}
\label{sec:frustration}

A different approach measures the degree of balance by checking the minimum number of relations that any partition into two groups must violate. It has the advantage of directly identifying the edges responsible for unbalancing the network, and also opens up the possibility of using combinatorial and integer programming methods.

\begin{definition}
Let $G=(V,E,\sigma)$ be a signed graph. A subset $F\subseteq E$ is a
\emph{frustration set} of $G$ if its deletion results in a balanced signed
graph. Equivalently, $F$ contains at least one edge of every negative cycle of
$G$.
\end{definition}

Recall that an edge whose relation is violated by a partition (or equivalently, a switching) $\theta$ is
said to be frustrated with respect to $\theta$. Deleting these edges leaves a graph
whose relations are all satisfied by $\theta$, so the frustrated edges of any
$\theta$ form a frustration set.
A signed graph may have many frustration sets of different sizes, but to study (im)balance, we should focus on those of minimum size.

\begin{definition}
The \emph{frustration index} of $G$, denoted $\ell(G)$, is the minimum
size of a frustration set,
\[
\ell(G)=\min\{|F|:\;F\text{ is a frustration set of }G\}.
\]
\end{definition}

This quantity was introduced by Harary under the name \emph{line index of
balance} \cite{harary_measurement_1959}. By definition, $\ell(G)=0$ if and only if
$G$ is balanced. Since $\ell$ typically depends on the size of the network, sometimes it is useful to introduce a normalized version, for example to compare across networks of different sizes. The most popular normalization is $B(G) = 1 - \frac{2\,\ell(G)}{m},$ which ranges from $0$ to $1$, attaining the latter when the network is perfectly balanced\footnote{The factor $2/m$ ensures $B(G) \ge 0$, since $\ell(G) \le m/2$
(see the SI for a proof).}.

The frustration index admits several equivalent characterizations. Instead of deleting edges, one can flip edge signs or minimize the number of negative edges over all switchings. The following proposition shows that these definitions coincide.

\begin{proposition}
\label{prop:frustequiv}
For any signed graph $G$, the following quantities are equal.
\begin{enumerate}
    \item The minimum number of edge deletions that produce a balanced graph.
    \item The minimum number of edge sign flips that produce a balanced graph.
    \item The minimum number of frustrated edges over all bipartitions
    $V = V_1 \cup V_2$, where one of the two subsets may be empty.
    \item The minimum, over all switchings, of the number of negative edges in
    the switched graph,
    \begin{equation} \label{eq:frustration_as_switching}
        \ell(G) = \min_\theta \
        \big|\{\ e = \{u,v\} \in E : \ \theta(u) \sigma(uv) \theta(v) = -1 \ \}\big| .
    \end{equation}
\end{enumerate}
\end{proposition}

Each of the four formulations is useful in a different context. Formulation 3 formalizes the intuitive idea that the frustration index is the minimum number
of relations that any bipartition must violate. On the other hand, the switching formulation 4 allows us to exploit the switching formalism that we developed in Section~\ref{sec:switching}. Since Eq.~\eqref{eq:frustration_as_switching} minimizes the number of negative edges over all graphs in the switching class of $G$, and switching equivalent graphs have the same switching class, $\ell(G)$ is switching-invariant.  Moreover, $\ell(G')\le\ell(G)$ for every subgraph $G'$ of $G$, so removing edges can only decrease the amount of frustration in the network.

As an example, deleting the two negative edges in Figure~\ref{fig:running} gives a frustration set of size two, but the partition of
Figure~\ref{fig:balance-notions} violates only the relation of the positive
edge $\{3,6\}$, so the set $F=\{\{3,6\}\}$ is also a valid frustration set and $\ell(G) = 1$. A frustration set therefore need not contain any negative edge. When we speak of ``the frustrated edges'' of a network, we will implicitly assume a minimizing partition, as with $\{3,6\}$ here.

Formulation 4 of Proposition~\ref{prop:frustequiv} is  equivalent to finding the ground state of an Ising system. To see this, note that the number of negative edges after a switching $\theta$ is
\(\sum_{\{u,v\}\in E}\frac12[1-\theta(u)\sigma(uv)\theta(v)]
\),
since each term equals $1$ if the switched edge is negative (that is, if $\theta$ violates the relation of the edge, Eq.~\eqref{eq:satisfied}), and $0$ otherwise.
Therefore,
\[
\ell(G)
=\min_{\theta\in\{\pm1\}^n}
\frac12\sum_{\{u,v\}\in E}(1-\theta(u)\sigma(uv)\theta(v))
=\frac{m}{2}-\frac12
\max_{\theta\in\{\pm1\}^n}
\sum_{\{u,v\}\in E}\sigma(uv)\theta(u)\theta(v).
\]
 The sum $\sum_{\{u,v\}\in E}\sigma(uv)\theta(u)\theta(v)$ is minus the energy of an Ising system, where the switching variables $\theta(u)$ play the role of Ising spins
and the edge signs $\sigma(uv)$ are the coupling constants. Computing $\ell(G)$ via minimization over switchings is therefore as hard as finding the ground state of an Ising spin
glass, which is NP-hard in general \cite{barahona_computational_1982}. In practice, we can estimate $\ell(G)$ with heuristics and bounds, or compute it exactly with integer linear programming for networks of moderate size (see the SI).

\newcommand{\bookgraph}{
  \coordinate (u) at (-1.9,0);
  \coordinate (v) at (1.9,0);
  \coordinate (p1) at (0,0.65);
  \coordinate (p2) at (0,1.3);
  \coordinate (p3) at (0,1.95);
  \coordinate (p4) at (0,-0.65);
  \coordinate (p5) at (0,-1.3);
  \coordinate (p6) at (0,-1.95);
}
\newcommand{\booknodes}{
  \node[posnode] at (u) {$u$};
  \node[posnode] at (v) {$v$};
  \foreach \p in {p1,p2,p3,p4,p5,p6} \node[posnode] at (\p) {};
}

\begin{figure}[t]
\centering
\begin{subfigure}[t]{0.48\textwidth}
\centering
\begin{tikzpicture}
  \bookgraph
  \foreach \p in {p1,p2,p3,p4,p5,p6}{
    \draw[posedge] (u) -- (\p);
    \draw[posedge] (v) -- (\p);}
  \draw[negedge] (u) -- (v);
  \booknodes
\end{tikzpicture}
\caption{}
\end{subfigure}
\hfill
\begin{subfigure}[t]{0.48\textwidth}
\centering
\begin{tikzpicture}
  \bookgraph
  \foreach \p in {p4,p5,p6}{
    \draw[posedge] (u) -- (\p);
    \draw[posedge] (v) -- (\p);}
  \draw[posedge] (u) -- (p1);
  \draw[posedge] (v) -- (p2);
  \draw[posedge] (u) -- (p3);
  \draw[posedge] (u) -- (v);
  \draw[negedge] (v) -- (p1);
  \draw[negedge] (u) -- (p2);
  \draw[negedge] (v) -- (p3);
  \booknodes
\end{tikzpicture}
\caption{}
\end{subfigure}
\caption{Two signings of the same underlying graph, formed by six triangles
sharing the edge $\{u,v\}$. (a) The edge $uv$ is negative, so all six triangles are unbalanced. In this case, $\ell(G) = 1$,
$B(G) \approx 0.85$ and $K_{\mathrm{EB}}(G) \approx 0.46$ (with $\beta = 1$).  (b) Same underlying graph, but with three negative edges located in different triangles. Now $\ell(G)=3$ and $B(G)\approx0.54$, while $K_{\mathrm{EB}}(G)\approx0.53$.}
\label{fig:measures-differ}
\end{figure}
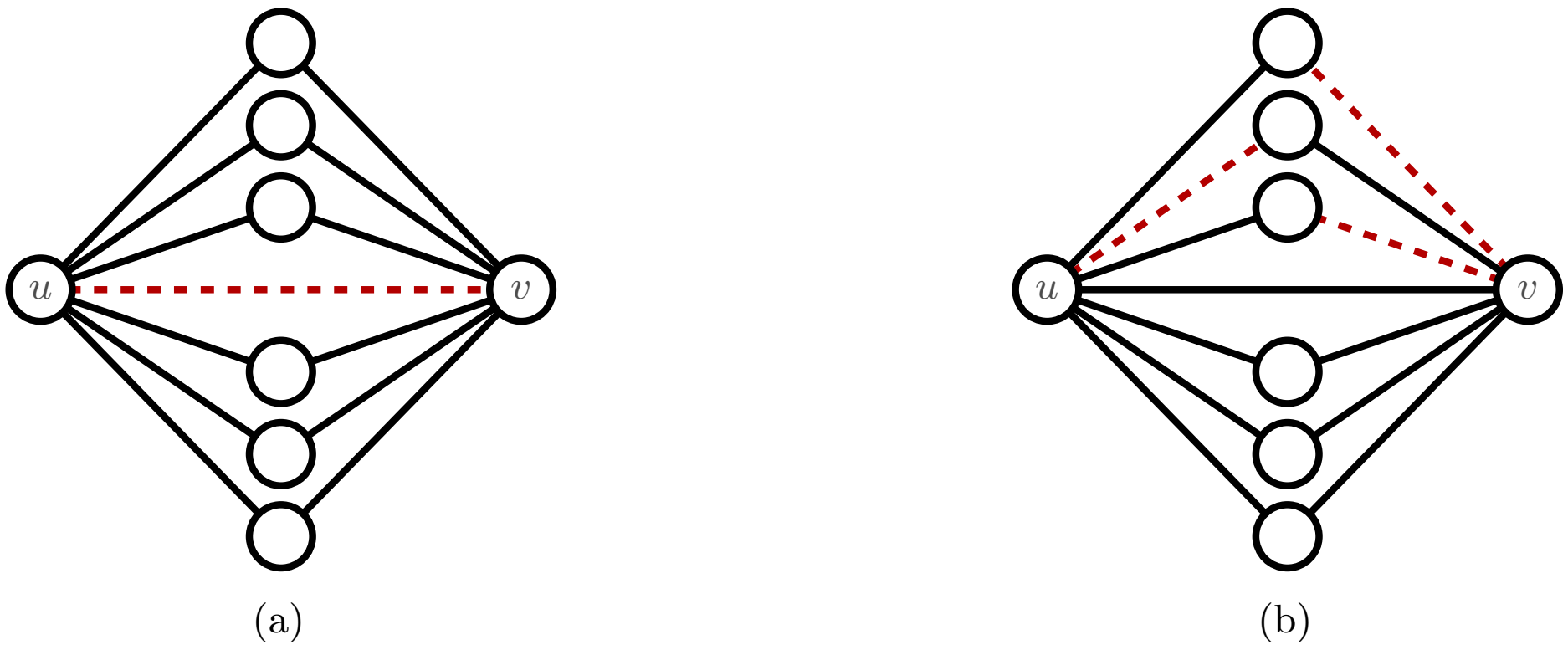

We can extend the frustration index to weak balance. The \emph{weak frustration index} $\ell_w(G)$ is the minimum number of edges whose deletion, or equivalently whose sign flip, produces a weakly balanced graph. It is also the minimum number of frustrated edges over all partitions of $V$ into any number of factions. Unlike $\ell$, however, the weak frustration index has no formulation in terms of switching, because a switching function takes only two values and can therefore encode only bipartitions. As a consequence, $\ell_w$ is not a switching invariant. For example, an all-negative triangle is weakly balanced, with each vertex in its own faction, so $\ell_w=0$. But switching one of its vertices leaves a triangle with a single negative edge, for which $\ell_w=1$.

We end this section by comparing the two approaches that we discussed, as they conceptualize balance in different ways \cite{estrada_rethinking_2019} (closed walks vs individual edges). The two conceptualizations usually agree, but in some cases they can reach opposite conclusions. Take for example the two graphs in Figure~\ref{fig:measures-differ}, which consist of six triangles sharing the edge $\{u,v\}$. In panel (a), all six triangles are unbalanced, but flipping a single sign restores balance. In panel (b), in contrast, only three triangles are unbalanced, but each of them has its own negative edge, so three sign changes are needed. As a result, the frustration index indicates that (a) is closer to balance, whereas the walk-based index indicates that (b) is closer. Unless we have more information on what the graph represents, there is no way to decide which one is correct. As is usually the case when using a single number to capture a complex phenomenon, the adequacy of a given measure of balance depends on the specific scientific question we are asking.

\subsection{Balance at the mesoscale}
\label{sec:mesoscale}

The balanced factions of Definition~\ref{def:balance} are an example of a \textit{mesoscale structure}, that is, an organization of the network at the intermediate level of groups of vertices instead of individual edges or the network as a whole. However, as we already discussed, perfectly balanced networks are uncommon. If a network is only approximately balanced, does a similar mesoscale organization still exist?

Before addressing this question, it is useful to distinguish factions from the more familiar notion of communities, as the two concepts are often conflated. Communities are groups of vertices that are connected more densely internally than externally, regardless of edge signs. Factions, in contrast, are groups of vertices connected predominantly by positive edges internally and by negative edges externally, regardless of the edge density. Figure~\ref{fig:comm-vs-faction} shows an example of each structure. The two structures may coexist, but neither implies the other~\cite{diaz-diaz_gremban_2025}.

\newcommand{\commgraph}{
  \coordinate (1) at (0,0.95); \coordinate (2) at (0,-0.95);
  \coordinate (3) at (1.4,0); \coordinate (4) at (0.47,0);
  \coordinate (5) at (3.0,0); \coordinate (8) at (3.93,0);
  \coordinate (6) at (4.4,0.95); \coordinate (7) at (4.4,-0.95);
}
\newcommand{\factgraph}{
  \coordinate (1) at (0,1.35); \coordinate (2) at (0,0.45);
  \coordinate (3) at (0,-0.45); \coordinate (4) at (0,-1.35);
  \coordinate (5) at (2.8,1.35); \coordinate (6) at (2.8,0.45);
  \coordinate (7) at (2.8,-0.45); \coordinate (8) at (2.8,-1.35);
}

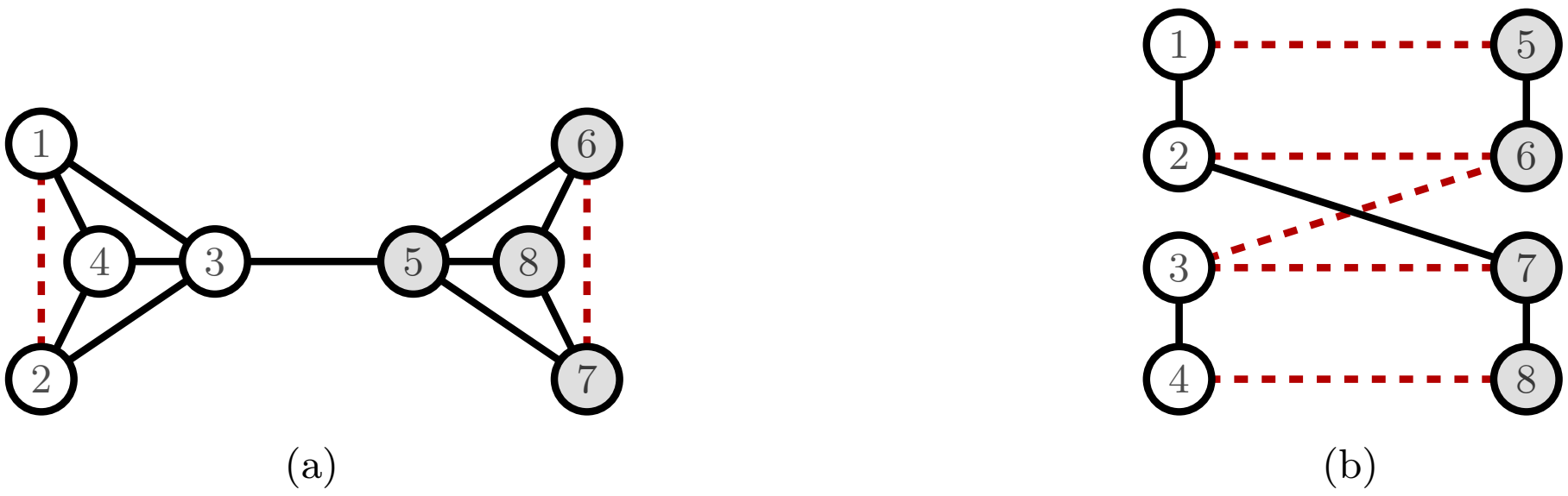
\begin{figure}[htbp]
\centering
\begin{subfigure}[b]{0.48\textwidth}
\centering
\begin{tikzpicture}[scale=0.95]
  \commgraph
  \draw[posedge] (1) -- (3); \draw[posedge] (2) -- (3);
  \draw[posedge] (1) -- (4); \draw[posedge] (2) -- (4);
  \draw[posedge] (3) -- (4); \draw[negedge] (1) -- (2);
  \draw[posedge] (5) -- (6); \draw[posedge] (5) -- (7);
  \draw[posedge] (5) -- (8); \draw[posedge] (6) -- (8);
  \draw[posedge] (7) -- (8); \draw[negedge] (6) -- (7);
  \draw[posedge] (3) -- (5);
  \foreach \n in {1,2,3,4} \node[posnode] at (\n) {\n};
  \foreach \n in {5,6,7,8} \node[negnode] at (\n) {\n};
\end{tikzpicture}
\caption{}
\end{subfigure}
\hfill
\begin{subfigure}[b]{0.48\textwidth}
\centering
\begin{tikzpicture}[scale=0.95]
  \factgraph
  \draw[negedge] (1) -- (5); \draw[negedge] (2) -- (6);
  \draw[negedge] (3) -- (7); \draw[negedge] (4) -- (8);
 \draw[negedge] (3) -- (6); \draw[posedge] (7) -- (2);
  \draw[posedge] (1) -- (2); \draw[posedge] (3) -- (4);
  \draw[posedge] (5) -- (6); \draw[posedge] (7) -- (8);
  \foreach \n in {1,2,3,4} \node[posnode] at (\n) {\n};
  \foreach \n in {5,6,7,8} \node[negnode] at (\n) {\n};
\end{tikzpicture}
\caption{}
\end{subfigure}
\caption{Communities and factions as different mesoscale structures. Panel (a) shows a network with community structure, while panel (b) shows one with faction structure. In both panels the best partition is into subsets $\{1,2,3,4\}$ (white) and $\{5,6,7,8\}$ (shaded). Note that factions are not necessarily connected subgraphs.}
\label{fig:comm-vs-faction}
\end{figure}

By definition, a balanced (resp.\ weakly balanced) network admits a partition into at most two factions (resp.\ any number of factions) that violates no relation. A faction structure relaxes this requirement, allowing a small number of violated relations, that is, of frustrated edges. 
As a result, networks with a clear faction structure are typically close to weak balance and have a low weak frustration index.

Detecting factions becomes considerably harder once we allow some relations to be violated. Finding the partition with the fewest frustrated edges is NP-hard \cite{bansal_correlation_2004}. Also, very different partitions can have nearly the same number of frustrated edges, which traps many local search algorithms. Finally, a partition with few frustrated edges is not necessarily meaningful, since random networks may also admit such partitions, so assessing its significance requires a careful statistical analysis~\cite{peixoto_descriptive_2023}. For surveys of methods to detect mesoscale structure in signed networks, see \cite{traag_partitioning_2019,diaz-diaz_signed_2026}.

\section{The Laplacian and associated operators}
\label{sec:laplacian}

In Sections~\ref{sec:defs} and~\ref{sec:balance}, we studied balance and frustration with combinatorial tools, namely cycles, partitions and switching. We used matrices only occasionally, mostly to count signed walks with the powers of the adjacency matrix. These combinatorial approaches, however, tend to be computationally expensive; for example, minimizing the number of violated relations is NP-hard (Section~\ref{sec:frustration}). Moreover, since the states $\theta$ only take the values $\pm 1$, a relation is either satisfied or violated, with no middle ground. In this section, we will let the states take any real value, which will allow us to quantify \textit{how much} each relation is violated. Allowing real values will also open the door to all the machinery of linear algebra through a matrix known as the signed Laplacian. As we will see, we can read balance and frustration directly from the kernel and the smallest eigenvalue of this matrix. The Laplacian has also been used to partition and draw signed networks
\cite{kunegis_spectral_2010} and to model consensus with antagonistic interactions \cite{altafini_consensus_2013}.

\subsection{The signed Laplacian as an energy}
\label{sec:quadratic-form}

In Section~\ref{sec:switching}, we saw that a switching function $\theta$ satisfies the relation of an edge $\{u,v\}$ when Eq.~\eqref{eq:satisfied} is fulfilled, that is, when $\theta(u)-\sigma(uv)\theta(v)=0$. The fundamental idea of this section is to allow values different from $\pm 1$ in $\theta$; that is, to replace $\theta$ by a vector $x\in\mathbb{R}^n$ of real states, and measure how the notion of ``violated relations'' changes in this new setting. Since $x_u-\sigma(uv)x_v$ can deviate from zero in both directions, we will
measure how much $x$ violates the relation of $\{u,v\}$ with the squared difference $(x_u-\sigma(uv)x_v)^2$. For the whole network, we add these terms over all edges:
\begin{equation}\label{eq:energy}
\varepsilon(x):=\sum_{\{u,v\}\in E}(x_u-\sigma(uv)x_v)^2 .
\end{equation}
We will call $\varepsilon$ the \emph{energy} of $x$. The intuition behind this terminology is that violating a relation would cost some energy, so that the system would try to reach states with minimum violation through energy minimization. Unlike a switching function, the energy can distinguish between strong and weak violations, depending on the values of $x_u$ and $x_v$. For example, a negative edge with $x_u=x_v=1$ contributes $4$, whereas the same edge with $x_u=x_v=0.1$ only contributes $0.04$.

The energy is a homogeneous quadratic function of $x$, so we can write it in the cleaner form $x^{T}Lx$ for some symmetric $n\times n$ matrix $L$, which we can compute directly:
\begin{align*}
\varepsilon(x)
&=\sum_{\{u,v\}\in E}\big(x_u-\sigma(uv)x_v\big)^2 \\
&=\sum_{\{u,v\}\in E}\big(x_u^2+x_v^2\big)-2\sum_{\{u,v\}\in E}\sigma(uv)\,x_ux_v \\
&=\sum_{u\in V}d_u\,x_u^2-\sum_{u,v\in V}A_{uv}\,x_ux_v \\
&=x^{T}Dx-x^{T}Ax=x^{T}(D-A)\,x ,
\end{align*}
where $D$ is the diagonal matrix of unsigned degrees. In the third line, we have used that $x_u^2$ appears
once for every edge incident to $u$, that is, $d_u$ times, and that the double
sum over $u,v\in V$ counts every edge twice. We thus conclude that $\varepsilon(x)=x^TLx$, with $L=D-A$. We will call $L$ the \textit{signed Laplacian} of the network \cite{zaslavsky_signed_1982,hou_laplacian_2003}. The Laplacian for the graph of Figure~\ref{fig:running} is
\begin{equation}
L =
\begin{pmatrix}
 3 &-1 &-1 & 1 & 0 & 0\\
-1 & 3 &-1 & 0 & 1 & 0\\
-1 &-1 & 3 & 0 & 0 &-1\\
 1 & 0 & 0 & 3 &-1 &-1\\
 0 & 1 & 0 &-1 & 3 &-1\\
 0 & 0 &-1 &-1 &-1 & 3
\end{pmatrix}.
\notag
\end{equation}

A direct calculation shows that, unlike in the unsigned case, the constant state $x=\vec 1$ has nonzero energy $\vec 1^{T}L\vec 1=8$, since it violates the relations of the two negative edges, each of which contributes $4$.

\subsection{Signed gradients and the incidence matrix}
\label{sec:incidence}

The signed Laplacian can be interpreted as an energy but, as its name  suggests, this operator is also directly connected with the notion of  derivative, particularly with $\operatorname{div}\circ\operatorname{grad}$. To see this, let us consider a discretization of the signed gradient and construct a Laplacian from it.
In an unsigned graph, the discrete gradient of a state $x$ along an edge is the
difference $x_u-x_v$, which vanishes exactly when the relation imposed by a
positive edge is satisfied. But we know that on a signed graph, the quantity
measuring the dissatisfaction of an edge is $x_u-\sigma(uv)x_v$, so we can take
it as a natural extension of the gradient\footnote{Note that, both in the signed and unsigned cases, the gradient depends on which
endpoint we call $u$. This means we have to impose an arbitrary orientation on the edges of the network. Even though the choice of orientation changes the gradient (and thus the incidence matrix), it does not affect the signed Laplacian.}.  And because a graph is discrete, we can compute this gradient for all the edges with a single
matrix-vector product involving the so-called signed incidence matrix:

\begin{definition}
Let $G=(V,E,\sigma)$ be a signed graph whose edges have an arbitrary orientation.
The \emph{signed incidence matrix} $B\in\mathbb{R}^{n\times m}$ has entries
\[
B_{we}=
\begin{cases}
+1, & \text{if } w \text{ is the tail of } e,\\
-\sigma(e), & \text{if } w \text{ is the head of } e,\\
0, & \text{otherwise}.
\end{cases}
\]
\end{definition}

With this definition, $(B^{T}x)_e=x_u-\sigma(e)x_v$ for every edge $e$
oriented from $u$ to $v$, so $B^{T}$ is the signed gradient. In the continuum, the adjoint of the gradient is minus
the divergence, so we can interpret $B$ as minus a divergence operator. Hence $BB^{T}$
is the discrete counterpart of $-\operatorname{div}\circ\operatorname{grad}=-\Delta$,
and it is natural to call it a Laplacian. Let us now check that it is indeed the
signed Laplacian of Section~\ref{sec:quadratic-form}. For every
$x\in\mathbb{R}^n$, we have
\[
x^{T}BB^{T}x=\|B^{T}x\|^2=\sum_{e\in E}(B^{T}x)_e^2=\sum_{\{u,v\}\in E}\big(x_u-\sigma(uv)x_v\big)^2=x^{T}Lx .
\]
Since $BB^{T}$ and $L$ are symmetric, and a symmetric matrix is
determined by its quadratic form, we conclude that $L=BB^{T}$. In particular, $x^{T}Lx=\|B^{T}x\|^2\ge0$ for every $x\in\mathbb{R}^n$, so $L$ is positive semidefinite and its eigenvalues are real and nonnegative. We will denote them by $\lambda_1\le\dots\le\lambda_n$, with corresponding orthonormal eigenvectors $\psi_1,\dots,\psi_n$.

\subsection{The spectrum of $L$ captures structural balance}
\label{sec:kernel}

In Section~\ref{sec:balance}, we asked whether all the relations imposed by a signed graph can be satisfied at the same time with states $\pm1$. We will now ask the same question with real states: can some nonzero state $x$ have zero energy? We will show that the answer is affirmative if and only if the graph is balanced. To do so, we will first characterize the states with zero energy, and then compare them with appropriate switching functions.

To characterize the states with zero energy, we will use the factorization $L=BB^{T}$. Since $x^{T}Lx=\|B^{T}x\|^2$, a state has zero energy if and only if its signed gradient $B^{T}x$ vanishes. In that case, $Lx=B(B^{T}x)=0$, so the states with zero energy form the kernel of $L$. If we write $B^{T}x$ entry by entry, we obtain $(B^{T}x)_e=x_u-\sigma(uv)x_v$ for an edge $e$ oriented from $u$ to $v$. Hence a state is in the kernel of $L$ if and only if $x_u=\sigma(uv)\,x_v$ for every edge $\{u,v\}\in E$, that is, if and only if it satisfies all the relations imposed by the edges, now with real values instead of $\pm1$.

We now compare these states with those of a balanced network. If $G$ is balanced, the switching function $\theta$ of Theorem~\ref{thm:harary}(\ref{it:switching}) satisfies all the relations imposed by the edges, so $\theta$ is a nonzero vector in the kernel of $L$, and $L$ is singular. The converse is also true for connected networks: if we can find a nonzero state in the kernel of $L$, then $G$ is balanced. These results can be extended to disconnected networks:

\begin{proposition}[\cite{zaslavsky_signed_1982,hou_laplacian_2003}]\label{prop:laplacian-kernel}
For every signed graph $G$, $\dim\ker(L)$ is equal to the number of balanced connected components of $G$. In particular, a connected signed graph is balanced if and only if its signed Laplacian is singular, and its signed Laplacian is positive definite otherwise.
\end{proposition}

The double cover of Section~\ref{sec:double-cover} gives an intuitive proof of this result. The change of basis $U$ of Eq.~\eqref{eq:double-cover} turns the Laplacian $\widetilde L$ of $\widetilde G$ into $\diag(\bar L,L)$, where $\bar L=D-|A|$ is the Laplacian of the underlying graph. Hence $\dim\ker\widetilde L=\dim\ker L+\dim\ker\bar L$. The kernel of an unsigned Laplacian has one dimension per connected component, and each component of $G$ lifts to two components of $\widetilde G$ if it is balanced and to one otherwise, so $\dim\ker L$ is the number of balanced components.

For a connected balanced graph, Proposition~\ref{prop:laplacian-kernel} gives $\dim\ker L=1$, so the switching function $\theta=\Theta\vec 1$ spans the kernel of $L$, with entries $+1$ on one faction and $-1$ on the other. Note also that, for any switching function $\theta$ with switching matrix $\Theta$, we have $L^\theta=D-A(G^\theta)=\Theta L\Theta^{-1}$, so switching preserves the spectrum of $L$.

\subsection{Frustration and spectral faction detection}
\label{sec:smooth-states}

The frustration index $\ell(G)$ of Section~\ref{sec:frustration} was introduced to measure the minimum number of relations that have to be violated in an unbalanced graph. But we have just shown that, in a connected unbalanced graph, every nonzero state has positive energy, because in that case the eigenvalues of $L$ are strictly positive. In this section, we will connect these two points of view. Additionally, we will also connect the Laplacian with the mesoscale structure of the graph, using the eigenvector $\psi_1$ to find an approximate partition into factions.

To compare $\ell(G)$ and the eigenvalues of $L$ (particularly $\lambda_1$), we first restrict the states $x$ to switching functions $\theta\in\{\pm1\}^n$. As we know, in this restricted problem each
edge contributes $2-2\theta(u)\sigma(uv)\theta(v)$
to the energy, which is $0$ if the edge is satisfied in the sense of Eq.~\eqref{eq:satisfied} and $4$ if it is frustrated with respect to $\theta$. Hence, by formulation 4 of
Proposition~\ref{prop:frustequiv},
\begin{equation}\label{eq:frustration_laplacian}
\ell(G)=\frac14\min_{\theta\in\{\pm1\}^n}\theta^{T}L\theta .
\end{equation}
Equation~\eqref{eq:frustration_laplacian} expresses the frustration index as the minimum of a quadratic form, instead of as the minimum size of a set of edges. Sadly, this minimization is still NP-hard, but it becomes tractable if we relax the constraint
and allow any real vector with the same squared norm $\|\theta\|^2=n$. The
Rayleigh--Ritz theorem states that $x^{T}Lx\ge\lambda_1\|x\|^2$ for every
$x\in\mathbb{R}^n$, with equality when $x$ is an eigenvector associated with  $\lambda_1$. If we apply it to a switching function $\theta^*$ that leaves
exactly $\ell(G)$ frustrated edges, we obtain
\begin{equation}\label{eq:frustration-bound}
\ell(G)=\frac14(\theta^*)^{T}L\theta^*\ge\frac{n\lambda_1}{4}.
\end{equation}
This way, we have obtained a lower bound on the frustration index that we can compute in polynomial time and that can be loosely interpreted as a spectral measure of balance~\cite{kunegis_spectral_2010}.

We can also connect the eigenvector $\psi_1$ with frustration. For a connected balanced graph, $\psi_1$ is in $\ker L$ and is proportional to $\Theta\vec 1$ (Section~\ref{sec:kernel}), so the signs of its entries identify the two balanced factions. For an unbalanced graph, we have no guarantee that the entries of $\psi_1$ are $\pm1$ up to a constant factor. Nevertheless, we can take the vector with entries $\sgn((\psi_1)_u)$ as an approximation of the optimal switching function $\theta^*$, and assign each vertex to a faction according to the sign of its entry \cite{kunegis_spectral_2010}\footnote{This procedure adapts the standard spectral partitioning of unsigned networks, which divides the vertices according to the signs of the Fiedler vector, that is, the eigenvector of the second smallest eigenvalue of $\bar L$~\cite{fiedler_algebraic_1973}. In an unsigned network, the eigenvector of the smallest eigenvalue of $\bar L$ is constant and does not distinguish any vertex, so the partition comes from the second eigenvector. In a signed network, $\psi_1$ is in general not constant, so the partition already comes from the first eigenvector.}. In this way, we replace an NP-hard problem by a tractable eigenvalue problem, although the rounded bipartition may not have the minimum number of frustrated edges. For a more quantitative connection between the spectrum of the signed Laplacian and the presence of nearly balanced subsets, we refer to the Cheeger inequalities for signed graphs~\cite{atay_cheeger_2020}, which we discuss in the SI.

If the network has $k>2$ factions, the signs of a single eigenvector are not enough, because they can only separate two groups. One possible approach is to place the eigenvectors of the $k-1$ smallest eigenvalues of $L$ as the columns of a matrix $X$, and then interpret the $u$-th row of $X$ as the coordinates of vertex $u$ in $\mathbb{R}^{k-1}$. After this so-called \textit{spectral embedding}, we can perform a clustering algorithm such as $k$-means in the new $(k-1)$-dimensional space \cite{kunegis_spectral_2010}\footnote{The case $k>2$ is less well understood than the case of two factions. A network can be weakly balanced without being balanced (for example, the triangle $A,D,G$ of Figure~\ref{fig:weak-balance} is negative), so $\lambda_1>0$ even though there is a partition that violates no relation. As a result, a lower bound in the form of Eq.~\eqref{eq:frustration-bound} cannot be extended to the weak frustration index. This is one of the reasons why other matrices are used in alternative methods for $k>2$, such as SPONGE~\cite{cucuringu_sponge_2019}.}.

\begin{figure}[t]
\centering
\includegraphics{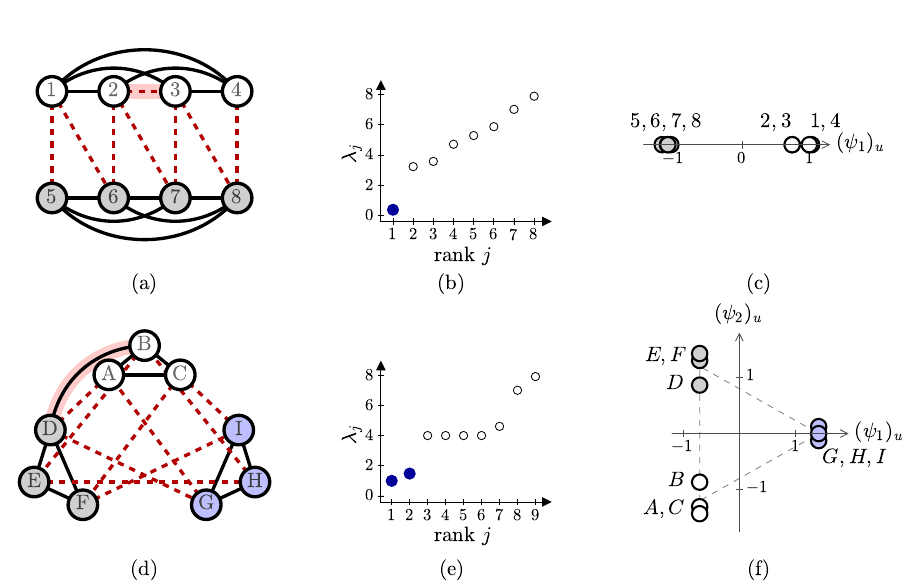}
\caption{Spectral detection of factions in a network with two factions (top row) and in another with three factions (bottom row). (a), (d) The networks. The fill of each vertex indicates its faction in the spectral embedding, and a red halo marks the edge that violates balance in (a) and weak balance in (d). (b), (e) Eigenvalues of $L$ in increasing order. Filled markers indicate the eigenvalues used in the embedding. (c) Embedding given by the entries of $\psi_1$. (f) Embedding given by the entries of $\psi_1$ and $\psi_2$. The dashed triangle joins the mean positions of the three factions.}
\label{fig:spectral}
\end{figure}

To illustrate how $\lambda_1$ and $\psi_1$ reveal the factions of a nearly balanced network, we consider the network of Figure~\ref{fig:spectral}(a)--(c). This network has two factions, $\{1,2,3,4\}$ and $\{5,6,7,8\}$, and a single frustrated edge, the negative edge $\{2,3\}$ inside the first faction. Looking at the spectrum in panel (b), we see one small eigenvalue, $\lambda_1\approx0.37$, well separated from the rest of the spectrum. As a consequence, a single eigenvector is enough to describe the factions. In panel (c), we see that $\psi_1$ is positive on $\{1,2,3,4\}$ and negative on $\{5,6,7,8\}$, so its signs recover the two factions. Moreover, the endpoints $2$ and $3$ of the frustrated edge have the entries of smallest absolute value, which informs us that these two vertices are the least aligned with their corresponding faction. For an example with three factions, see Figure~\ref{fig:spectral}(d)--(f). In this case, panel (e) shows two small eigenvalues separated from the rest of the spectrum, and in panel (f) the embedding of the vertices forms a triangle in the plane, with each faction clustered around one of its corners. In practice, the number of small eigenvalues before a clear gap in the spectrum is often used to estimate the value of $k-1$, and hence the number of factions, although this is a heuristic and not a general result.

\subsection{Other signed Laplacians}
\label{sec:other-laplacians}

The literature uses several matrices besides $L=D-A$. We now describe three common ones.

\paragraph{Signless Laplacian.} The matrix $Q=D+|A|$, known as the signless Laplacian of an unsigned graph \cite{cvetkovic_signless_2007}, is the signed Laplacian of the all-negative graph with the same underlying graph. All the results of this section thus apply to $Q$. In particular, $\dim\ker Q$ is the number of bipartite connected components, since an all-negative graph is balanced if and only if its underlying graph is bipartite.

\paragraph{Normalized Laplacians.} If $G$ has no isolated vertices, we define the symmetric normalized Laplacian and the random walk Laplacian as
\[
L_{\mathrm{sym}}=D^{-1/2}LD^{-1/2}=I-D^{-1/2}AD^{-1/2},
\qquad
L_{\mathrm{rw}}=D^{-1}L=I-D^{-1}A.
\]
The second name comes from the connection between this operator and random walks, which we discuss in Section~\ref{sec:rw}. The two matrices are similar, since $L_{\mathrm{rw}}=D^{-1/2}L_{\mathrm{sym}}D^{1/2}$, so they have the same eigenvalues, which lie in $[0,2]$. For a connected signed graph, $0$ is an eigenvalue if and only if $G$ is balanced, and $2$ is an eigenvalue if and only if $G$ is antibalanced. Indeed, $2I-L_{\mathrm{rw}}=D^{-1}(D+A)$, and $D+A$ is the signed Laplacian of $-G$, which is singular if and only if $-G$ is balanced.

\paragraph{Repelling Laplacian.} Some models of opinion dynamics use the matrix $L_n=D_n-A$, with $D_n$ the diagonal matrix of net degrees. Its rows sum to zero, so $L_n\vec 1=0$ for every signed graph. However, its quadratic form is $x^{T}L_nx=\sum_{\{u,v\}\in E}\sigma(uv)\,(x_u-x_v)^2$, in which negative edges contribute negatively, so $L_n$ may not be positive semidefinite \cite{bronski_spectral_2014}. Moreover, its kernel does not characterize balance, and it is not invariant under switching, because switching changes the net degrees.

\section{Dynamics on signed networks}
\label{sec:dynamics}

In many dynamical processes on networks, every vertex has a state that evolves in time according to a local rule (that is, a rule that only takes into account the states of the neighbours of the vertex). Given that satisfied and violated relations have played a central role in this primer, a reasonable way to generalize dynamics to signed networks is to choose a local rule where vertices try to satisfy the relations imposed by their neighbouring edges. Under this rule, every vertex moves its state towards the state of each positive neighbour and towards the opposite of the state of each negative neighbour. This immediately raises two questions. In a balanced network, does the dynamics reach a state that satisfies all the relations? And what happens in an unbalanced network, where no nontrivial configuration can satisfy all the relations? In this section, we will study three dynamical systems that implement the local rule in different ways, namely consensus dynamics, random walks and coupled oscillators. In the three cases, the signed Laplacian or one of its normalized versions will arise naturally as the generator of the dynamics. Moreover, given the different spectral properties of their Laplacians, balanced and unbalanced networks will have qualitatively different long-time behaviour. Broader reviews of dynamics on signed networks can be found in~\cite{diaz-diaz_signed_2026,shi_dynamics_2019}.

\subsection{Consensus dynamics}
\label{sec:consensus}

Consensus dynamics is the simplest implementation of the local rule. The state of each vertex is a real number $x_u(t)$ (like the states in the energy of Eq.~\eqref{eq:energy}), called the opinion of vertex $u$, which now changes continuously in time. Together, these numbers form the vector $x(t)\in\mathbb{R}^n$. Let us first recall the unsigned consensus model. In it, every vertex changes its opinion towards the opinions of its neighbours: $\dot x_u=\sum_v|A_{uv}|(x_v-x_u)$, or $\dot x=-\bar Lx$ in matrix form. On a connected graph, all the opinions converge to the average of the initial opinions. Altafini~\cite{altafini_consensus_2013} proposed a version of this model that implements the signed local rule,
\begin{equation}\label{eq:altafini}
\dot x_u=\sum_{v}|A_{uv}|\,\big(\sigma(uv)\,x_v-x_u\big),
\qquad\text{or}\qquad
\dot x=-Lx .
\end{equation}
Each neighbour $v$ pulls $x_u$ towards $\sigma(uv)\,x_v$, that is, towards satisfying the relation of the edge $\{u,v\}$ (Eq.~\eqref{eq:satisfied}). Moreover, the dynamics never increases the energy of Eq.~\eqref{eq:energy}. Indeed, the gradient of the energy is $\nabla(x^{T}Lx)=2Lx$, so $\frac{d}{dt}(x^{T}Lx)=\nabla(x^{T}Lx)^{T}\dot x=2x^{T}L(-Lx)=-2\|Lx\|^2\le0$. Hence, the dynamics of Eq.~\eqref{eq:altafini} moves the state in the direction of steepest descent of the energy. In fact, at long times, Altafini's dynamics converges to the following state.

\begin{theorem}[Altafini~\cite{altafini_consensus_2013}]\label{thm:altafini}
Let $G=(V,E,\sigma)$ be a connected signed graph and let $x(t)$ be the solution of Eq.~\eqref{eq:altafini}. If $G$ is balanced and $\Theta$ is the switching matrix of Theorem~\ref{thm:harary}(\ref{it:switching}), then
\[
\lim_{t\to\infty}x(t)=\frac1n\big(\vec 1^{T}\Theta\,x(0)\big)\,\Theta\vec 1 .
\]
If $G$ is unbalanced, then $\lim_{t\to\infty}x(t)=0$ for every initial condition $x(0)$.
\end{theorem}

To prove the theorem, we write the solution of Eq.~\eqref{eq:altafini}, $x(t)=e^{-tL}x(0)$, in an orthonormal basis of eigenvectors $\psi_1,\dots,\psi_n$ of $L$:
\begin{equation}\label{eq:altafini_modes}
x(t)=e^{-tL}x(0)=\sum_{j=1}^n e^{-\lambda_j t}\,\big(\psi_j^{T}x(0)\big)\,\psi_j .
\end{equation}
Each eigenmode decays at a rate equal to its eigenvalue. If the graph is unbalanced, all the eigenvalues are positive (Proposition~\ref{prop:laplacian-kernel}), so every term vanishes. If the graph is balanced, $\lambda_1=0$ is simple and only the first mode survives, with $\psi_1=\Theta\vec 1/\sqrt n$. In the limit, the vertices of one faction agree on the opinion $c=\frac1n\sum_u\theta(u)\,x_u(0)$ and those of the other faction on $-c$, where $c$ is the average of the initial opinions after we reverse the sign of the opinions in one faction. Altafini called this final state \emph{bipartite consensus}.

\begin{figure}[t]
\centering
\includegraphics{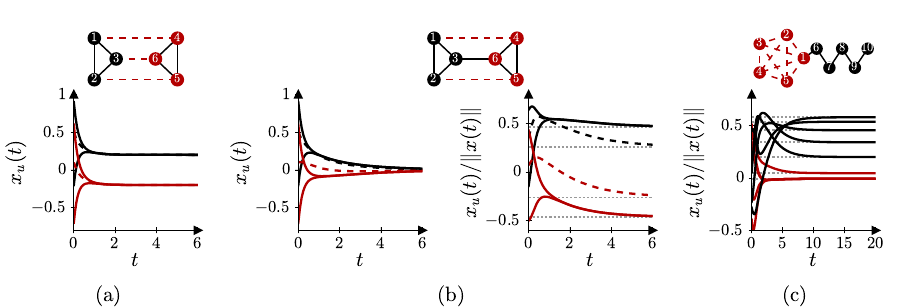}
\caption{Altafini's consensus dynamics on the graphs drawn above the panels. (a) Opinions $x_u(t)$ on a balanced graph, with black and red curves for the two balanced factions. (b) Opinions $x_u(t)$ (left) and normalized opinions $x_u(t)/\|x(t)\|$ (right) on an unbalanced graph that differs from (a) only in the sign of the edge $\{3,6\}$. (c) Normalized opinions on an all-negative complete graph with an all-positive path attached, with red curves for the vertices of the complete graph and black curves for the vertices of the path. In (a) and (b), the curves of the vertices $3$ and $6$ are dashed. In (b, right) and (c), the dotted lines mark the entries of the eigenvector $\psi_1$ of $L$. The initial opinions are $x(0)=(0.9,-0.2,0.5,0.6,-0.7,0.1)^{T}$ in (a) and (b), and $x(0)=(0.9,-0.2,0.5,0.6,-0.7,0.1,0.3,-0.4,0.8,-0.5)^{T}$ in (c).}
\label{fig:altafini}
\end{figure}

On unbalanced networks, the final state is independent of the structure of the network. The opinions, however, can stay away from zero during a long transient. We now study how long this transient lasts and the relative values of the opinions during it. In Eq.~\eqref{eq:altafini_modes}, the smallest eigenvalue $\lambda_1$ determines the slowest possible decay rate. By the bound of Eq.~\eqref{eq:frustration-bound}, a network with few frustrated edges per vertex has a small $\lambda_1$, so its opinions can remain appreciably different from zero for a long time. To study the relative values of these opinions, we assume that $\lambda_1\ll\lambda_2$ and that $\psi_1^{T}x(0)\neq0$. If we multiply Eq.~\eqref{eq:altafini_modes} by $e^{\lambda_1t}$, each term with $j\ge2$ has the factor $e^{-(\lambda_j-\lambda_1)t}\le e^{-(\lambda_2-\lambda_1)t}$, so for $t\gg1/(\lambda_2-\lambda_1)$ these terms are negligible and $x(t)\approx c(t)\,\psi_1$, with $c(t)=e^{-\lambda_1t}\,\psi_1^{T}x(0)$.
Hence $x(t)$ becomes approximately proportional to $\psi_1$ after a time of order $1/(\lambda_2-\lambda_1)$, which is much shorter than the decay time $1/\lambda_1$. During this long transient, the signs of the opinions reproduce the spectral bipartition of Section~\ref{sec:smooth-states}.

We illustrate these results in Figure~\ref{fig:altafini}. On the balanced graph of panel (a), the opinions converge to $\pm c$. On the unbalanced graph of panel (b), which differs from (a) only in the sign of the edge $\{3,6\}$, all the opinions decay to zero, but the normalized state $x(t)/\|x(t)\|$ approaches $\psi_1$ up to sign (panel (b), right). The endpoints $3$ and $6$ of the frustrated edge have the normalized opinions of smallest absolute value, because  pushing $x_3$ and $x_6$ towards zero reduces the energy cost of the frustrated edge. Finally, on the graph of panel (c), $\psi_1$ is localized on the path, so the opinions on the complete subgraph vanish quickly, whereas those on the path persist for a time of order $1/\lambda_1$\footnote{The same type of localization happens in unsigned networks. In sparse networks, the eigenvectors of the smallest nonzero eigenvalues of $\bar L$ tend to localize on small structures that are weakly connected to the rest of the network, such as dangling trees, instead of on the communities. This localization is the main reason why spectral methods based on the Laplacian fail in the sparse regime. Krzakala and coauthors solved this problem with the non-backtracking operator~\cite{krzakala_spectral_2013} and with the Bethe Hessian~\cite{saade_spectral_2014}.}.

Altafini's model is not the only way to include negative edges in  consensus dynamics. In the repelling model, a vertex moves away from the opinion of a negative neighbour, $\dot x_u=\sum_vA_{uv}(x_v-x_u)$, which is equivalent to $\dot x=-L_nx$, with $L_n$ the repelling Laplacian of Section~\ref{sec:other-laplacians}~\cite{shi_dynamics_2019}. Since $L_n$ can have negative eigenvalues (Section~\ref{sec:other-laplacians}), the opinions can grow without bound along the corresponding eigenvectors. Moreover, $L_n$ is not switching-invariant, so balance does not determine the long-time behaviour of this model.

\subsection{Signed random walks}
\label{sec:rw}

Random walks are a fundamental tool to analyse the structure of a network, underlying popular methods such as PageRank and Infomap~\cite{masuda_random_2017}. In the unsigned case, a walker at a vertex $v$ jumps at each step to one of the $d_v$ neighbours of $v$, each with probability $1/d_v$. The vector $p(t)$ of probabilities $p_u(t)$ that the walker is at vertex $u$ after $t$ steps thus evolves as $p(t+1)=|A|D^{-1}p(t)$.

To extend these tools to signed networks, the walk must take the signs of the edges into account. A transition probability cannot be negative, so the sign of an edge cannot enter the probability $1/d_v$. Instead, we typically assume that the walker moves as in the unsigned case, but with a \emph{polarity} $s\in\{+1,-1\}$ that changes whenever the walker crosses a negative edge. Consequently, if the walker starts at vertex $u_0$ with polarity $+1$, its polarity is the sign of the walk followed so far. We can interpret the polarity as the opinion of $u_0$ about the current vertex (for instance, a negative walk indicates that $u_0$ dislikes the current vertex based on that walk). This model can be used to rank the vertices of signed networks~\cite{jung_personalized_2016} and is closely related to the signed Laplacian and to structural balance~\cite{tian_spreading_2024}\footnote{A recent paper~\cite{babul_strong_2025} has introduced a variant adapted to weak balance, in which a walker with polarity $-1$ disappears when it crosses a negative edge instead of changing its polarity to $+1$.}.

Let us now derive the equations for the evolution of the walker. We denote by $p^+_u(t)$ and $p^-_u(t)$ the probabilities that the walker is at  vertex $u$ with polarity $+1$ and $-1$, respectively, after $t$ steps. The walker can reach $u$ with polarity $+1$ in two ways: from a neighbour $v$ with polarity $+1$ through a positive edge, or from a neighbour $v$ with polarity $-1$ through a negative edge. Since each of these jumps has probability $1/d_v$,
\begin{equation*}
p^+_u(t+1)=\sum_{v}\frac{A^+_{uv}}{d_v}\,p^+_v(t)+\sum_{v}\frac{A^-_{uv}}{d_v}\,p^-_v(t),
\end{equation*}
where $A^+$ and $A^-$ are the adjacency matrices of the positive and negative subgraphs (Section~\ref{sec:double-cover}). The equation for $p^-_u(t+1)$ is the same with the roles of $A^+$ and $A^-$ exchanged. If we collect the probabilities in vectors $p^\pm(t)\in\mathbb{R}^n$ and use the diagonal matrix $D$ of degrees, both equations become
\begin{equation}\label{eq:signed_rw_block}
\begin{pmatrix} p^+(t+1)\\ p^-(t+1)\end{pmatrix}
=
\begin{pmatrix} A^+D^{-1} & A^-D^{-1}\\ A^-D^{-1} & A^+D^{-1}\end{pmatrix}
\begin{pmatrix} p^+(t)\\ p^-(t)\end{pmatrix}.
\end{equation}
If we add and subtract the two block rows, we obtain two independent equations for the vectors $p(t)=p^+(t)+p^-(t)$ and $x(t)=p^+(t)-p^-(t)$,
\begin{equation}\label{eq:signed_rw}
p(t+1)=|A|D^{-1}p(t),
\qquad
x(t+1)=AD^{-1}x(t) .
\end{equation}
The first equation states that the probability $p_u(t)$ of finding the walker at $u$, with either polarity, follows the unsigned random walk, since the jumps of the walker do not depend on the signs. The signs only affect the second equation, which describes the \emph{polarization} $x(t)$. Each entry $x_u(t)$ is positive if the walker is more likely to be at $u$ with polarity $+1$ than with polarity $-1$, that is, if $u_0$ is more likely to see $u$ as a friend than as an enemy.

The block matrix in Eq.~\eqref{eq:signed_rw_block} is the transition matrix of an unsigned random walk on the double cover $\widetilde G$ of Section~\ref{sec:double-cover}. A walker at $u^+$ is at $u$ with polarity $+1$, and a walker at $u^-$ is at $u$ with polarity $-1$, so the signed walker on $G$ is an ordinary walker on $\widetilde G$. Moreover, adding and subtracting the two block rows, which took us from Eq.~\eqref{eq:signed_rw_block} to Eq.~\eqref{eq:signed_rw}, is, up to a factor $1/\sqrt2$, the transformation $U$ of Eq.~\eqref{eq:double-cover}. By Proposition~\ref{prop:double-cover}, balance and antibalance determine the long-time behaviour of the walker\footnote{We assume that the underlying graph is not bipartite. Otherwise, the unsigned walk would alternate between its two sides and would not converge. Moreover, all the cycles of $G$ would be even, so $G$ would be either both balanced and antibalanced or neither (Section~\ref{sec:antibalance}).}.

\begin{figure}[t]
\centering
\includegraphics{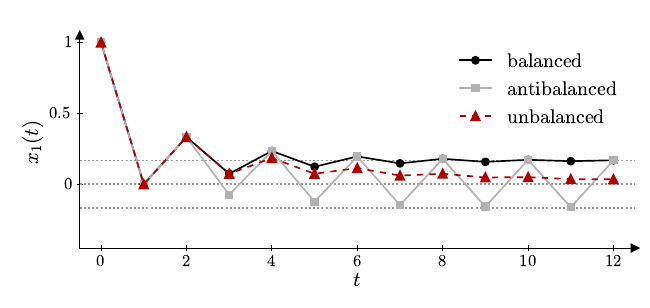}
\caption{Polarization $x_1(t)=p^+_1(t)-p^-_1(t)$ of vertex $1$ for a signed random walk that starts at $u_0=1$ with polarity $+1$, on the three graphs of Figure~\ref{fig:doublecover}. On the balanced graph, $x_1(t)$ converges to $d_1/2m=1/6$. On the antibalanced graph, $|x_1(t)|$ converges to the same value, but the sign of $x_1(t)$ alternates between even and odd steps. On the unbalanced graph, $x_1(t)$ decays to zero. The dotted lines mark $0$ and $\pm1/6$.}
\label{fig:polarization}
\end{figure}

\begin{theorem}[\cite{tian_spreading_2024}]\label{thm:signed-rw}
Let $G=(V,E,\sigma)$ be a connected signed graph whose underlying graph is not bipartite, and consider a walker that starts at the vertex $u_0$ with polarity $+1$. Let $x(t)$ be its polarization.
\begin{enumerate}
\item If $G$ is balanced, then $x_u(t)$ converges to $d_u/2m$ if $u$ belongs to the faction of $u_0$, and to $-d_u/2m$ otherwise.
\item If $G$ is antibalanced, then $|x_u(t)|$ converges to $d_u/2m$ and, for large $t$, the sign of $x_u(t)$ flips at every step.
\item If $G$ is neither balanced nor antibalanced, then $x(t)$ converges to $0$.
\end{enumerate}
\end{theorem}
The three cases of Theorem~\ref{thm:signed-rw} correspond to the three possible structures of the double cover. Recall that an unsigned walker on a connected graph that is not bipartite converges to the stationary distribution, in which the probability of being at a vertex is proportional to its degree~\cite{masuda_random_2017}. If $G$ is balanced, the walker stays in one of the two components of $\widetilde G$. This component is a copy of the underlying graph in which each vertex $u$ appears as $u^+$ if it belongs to the faction of $u_0$ and as $u^-$ otherwise, so $x_u(t)$ converges to $\pm d_u/2m$. If $G$ is antibalanced, $\widetilde G$ is bipartite, so the walker changes side at every step and the sign of $x_u(t)$ alternates. If $G$ is neither, $\widetilde G$ is connected and not bipartite, so in the long run the walker is at $u^+$ and at $u^-$ with the same probability $d_u/4m$, and $x(t)$ converges to zero. Figure~\ref{fig:polarization} shows the three regimes.

Theorem~\ref{thm:signed-rw} does not say how long the walker takes to reach this behaviour. By Eq.~\eqref{eq:signed_rw}, the polarization evolves with the matrix $AD^{-1}=I-LD^{-1}=I-L_{\mathrm{rw}}^{T}$, so $x(t+1)-x(t)=-L_{\mathrm{rw}}^{T}x(t)$, which explains the name ``random walk Laplacian''. The eigenvalues of $AD^{-1}$ are $1-\mu_i$, where each $\mu_i$ is an eigenvalue of $L_{\mathrm{rw}}$ contained in $[0,2]$. The eigenvalue $\mu=0$, present if and only if $G$ is balanced, corresponds to the constant regime of Theorem~\ref{thm:signed-rw}, and $\mu=2$, present if and only if $G$ is antibalanced, corresponds to the alternating regime. Every other eigenvalue contributes a term proportional to $(1-\mu)^t$, which decays to zero. Hence the eigenvalues of $L_{\mathrm{rw}}$ closest to $0$ and to $2$, excluding $0$ and $2$ themselves, set the time that the walker takes to reach its long-time behaviour\footnote{As with the consensus dynamics of Section~\ref{sec:consensus}, this time can be long if a part of the network is close to balance and weakly connected to the rest, such as the path of Figure~\ref{fig:altafini}(c).}. In the same way, the eigenvalues of $D^{-1}\bar L$ set how fast $p(t)$ approaches the stationary distribution of the unsigned walk.

\subsection{Synchronization}
\label{sec:sync}

Synchronization is one of the most common collective phenomena in nature and technology. In many of these systems, for example neuronal populations, some interactions favour synchronization while others oppose it, so signed networks are a natural description. The most popular model of synchronization is the Kuramoto model~\cite{acebron_kuramoto_2005}, in which the state of each oscillator is a single angle, its phase. Since the state $e^{i\varphi_u}$ of an oscillator is on the unit circle, it can never be zero. This is an important difference from the consensus dynamics, in which all the opinions converge to zero on an unbalanced network (Theorem~\ref{thm:altafini}). On an unbalanced network, the long-time state of the oscillators must therefore find a compromise among relations that cannot be satisfied at the same time.

We place at each vertex $u$ an oscillator with phase $\varphi_u(t)\in[0,2\pi)$ and natural frequency $\omega_u$, which moves towards the phases of its positive neighbours and towards the opposite of the phases of its negative neighbours. These rules give the equation
\begin{equation}\label{eq:kuramoto}
\dot\varphi_u=\omega_u+K\sum_vA_{uv}\sin(\varphi_v-\varphi_u),
\end{equation}
where $K>0$ is the coupling strength. A negative edge favours opposite phases, because $-\sin(\varphi_v-\varphi_u)=\sin(\varphi_v+\pi-\varphi_u)$.

If we write the state of each oscillator as the complex number $z_u=e^{i\varphi_u}$, collect these numbers in the vector $z\in\mathbb{C}^n$ and denote by $z^{*}$ its conjugate transpose, we can express Eq.~\eqref{eq:kuramoto} in terms of the signed Laplacian (see SI):
\begin{equation}\label{eq:kuramoto_complex}
\dot\varphi_u=\omega_u-K\,\mathrm{Im}\big(z_u^{*}(Lz)_u\big).
\end{equation}
We now introduce an energy analogous to Eq.~\eqref{eq:energy}:
\[
H(z)=\frac12z^{*}Lz=\sum_{\{u,v\}\in E}\big(1-\sigma(uv)\cos(\varphi_u-\varphi_v)\big).
\]
The contribution of an edge to the energy is zero when its relation is satisfied (either if the edge is positive and its endpoints have equal phases, or if the edge is negative and its endpoints have opposite phases), and at most $2$ otherwise\footnote{Note that, in the literature on oscillators, the phase lag is sometimes called ``frustration'', but the term in that context is unrelated to the signs of the edges.}. Since $\partial H/\partial\varphi_u=\mathrm{Im}\big(z_u^{*}(Lz)_u\big)$, Eq.~\eqref{eq:kuramoto_complex} can be expressed as $\dot\varphi_u=\omega_u-K\,\partial H/\partial\varphi_u$, so each oscillator moves down the gradient of the energy while it rotates with its natural frequency. The following proposition shows how balance constrains the dynamics of the oscillators, and how $\ell(G)$ and $\lambda_1$ bound the lowest energy that the oscillators can reach.

\begin{proposition}\label{prop:kuramoto}
Let $G=(V,E,\sigma)$ be a signed graph with signed Laplacian $L$, and consider Eq.~\eqref{eq:kuramoto} with any natural frequencies $\omega_u$ and any coupling strength $K>0$.
\begin{enumerate}[noitemsep]
\item If all the natural frequencies are equal, the energy never increases with time.
\item If $G$ is balanced, adding $\pi$ to the phases of the vertices of one faction transforms Eq.~\eqref{eq:kuramoto} into the Kuramoto model on the underlying unsigned graph.
\item The minimum energy satisfies $\displaystyle\frac{n\lambda_1}{2}\le\min_{|z_u|=1}H(z)\le2\ell(G)$.
\end{enumerate}
\end{proposition}

Let us briefly comment on some consequences of this proposition. First, since the energy of identical oscillators never increases and is never negative, it approaches a limiting value. Second, item 2 is once more the idea that a balanced graph is somewhat equivalent to an unsigned graph (Section~\ref{sec:balance}): as in the consensus dynamics, the oscillators on a balanced network behave as those on the underlying unsigned network, up to a switching. In particular, the state in which the vertices of each faction have equal phases and the two factions are in antiphase (Figure~\ref{fig:kuramoto}(a))~\cite{zanette_synchronization_2005} has $H=0$, so it is the minimum of the energy and is stable for identical oscillators. Finally, an unbalanced graph has no trivial mapping into an unsigned graph, and its minimum energy cannot be zero.

Using item 3, we can relate this minimum energy to the spectral and combinatorial measures of imbalance discussed in previous sections. The minimum energy is at most $2\ell(G)$, which is the minimum energy if we restrict the phases to $0$ and $\pi$. However, unlike in systems with binary states, such as the Ising model, the energy of the oscillators can be much lower. To see this, consider a cycle $C_k$ with vertices $0,1,\dots,k-1$ and a single negative edge $\{k-1,0\}$, and take the state $\varphi_u=\pi u/k$ (Figure~\ref{fig:kuramoto}(b)). Every edge, positive or negative, then deviates by $\pi/k$ from the relative phase that it favours and contributes $1-\cos(\pi/k)$ to $H$, so the total energy is $H(z)=k\big(1-\cos(\pi/k)\big)\approx\pi^2/2k$ for large $k$. This energy is much smaller than $2\ell(C_k)=2$. In fact, it decreases with the length of the cycle, so a long negative cycle can dilute its violated relation by spreading it among many edges, each of which is almost satisfied. 

To extend this picture to other graphs, we define the \emph{twist} $\tau_{u\to v}\in(-\pi,\pi]$ of an edge as the deviation of $\varphi_v-\varphi_u$ from the relative phase that the edge favours ($0$ if it is positive and $\pi$ if it is negative), so that the edge contributes $1-\cos\tau_{u\to v}$ to $H$~\cite{levnajic_emergent_2011}. Note that the twists along a negative cycle must add up to an odd multiple of $\pi$. How this total twist is distributed among the edges depends on the length of the cycle. Long cycles tend to spread the twist evenly, as in $C_k$. In short cycles, by contrast, the twist of each edge is large even when it is spread out, so it typically pays off to concentrate the twist on an edge shared by many short negative cycles (Figure~\ref{fig:kuramoto}(c)).
\newcommand{\phasearrow}[2]{\draw[->,>=stealth,line width=1.1pt]
   ($(#1)-({90+#2}:0.24)$) -- ($(#1)+({90+#2}:0.24)$);}

\begin{figure}[t]
\centering
\tikzset{ph/.style={posnode, minimum size=7mm}, halo/.style={line width=8pt, line cap=round}}
\hspace*{\fill}\subcaptionbox{}{%
\begin{tikzpicture}
  \coordinate (1) at (0,2); \coordinate (2) at (-0.6,1); \coordinate (3) at (0,0);
  \coordinate (4) at (2.4,2); \coordinate (5) at (3,1); \coordinate (6) at (2.4,0);
  \draw[posedge] (1)--(2); \draw[posedge] (2)--(3); \draw[posedge] (1)--(3);
  \draw[posedge] (4)--(5); \draw[posedge] (5)--(6); \draw[posedge] (4)--(6);
  \draw[negedge] (1)--(4); \draw[negedge] (2)--(5); \draw[negedge] (3)--(6);
  \foreach \v/\p in {1/0,2/0,3/0,4/180,5/180,6/180}{\node[ph] at (\v) {}; \phasearrow{\v}{\p}}
\end{tikzpicture}}
\hfill
\subcaptionbox{}{%
\begin{tikzpicture}
  \foreach \u in {0,...,7} \coordinate (c\u) at ({90-45*\u}:1.45);
  \foreach \u/\w in {0/1,1/2,2/3,3/4,4/5,5/6,6/7,7/0} \draw[halo, red!7.5] (c\u)--(c\w);
  \foreach \u/\w in {0/1,1/2,2/3,3/4,4/5,5/6,6/7} \draw[posedge] (c\u)--(c\w);
  \draw[negedge] (c7)--(c0);
  \foreach \u in {0,...,7}{\node[ph] at (c\u) {}; \phasearrow{c\u}{22.5*\u}}
\end{tikzpicture}}
\hfill
\subcaptionbox{}{%
\begin{tikzpicture}[scale=0.95]
  \coordinate (u) at (0,0); \coordinate (v) at (2.6,0);
  \coordinate (t1) at (1.3,1.9); \coordinate (t2) at (1.3,0.95); \coordinate (t3) at (1.3,-0.95);
  \coordinate (r1) at (2.9,2.05); \coordinate (r2) at (4.2,1.45);
  \coordinate (r3) at (4.2,-0.25); \coordinate (r4) at (2.9,-1.2);
  \draw[halo, red!60] (u)--(v);
  \foreach \x/\y in {t1/r1,r1/r2,r2/r3,r3/r4,r4/t3} \draw[halo, red!10] (\x)--(\y);
  \foreach \x/\y in {u/t1,v/t1,u/t3,v/t3} \draw[halo, red!5] (\x)--(\y);
  \foreach \t in {t1,t2,t3} {\draw[posedge] (u)--(\t); \draw[posedge] (v)--(\t);}
  \foreach \x/\y in {t1/r1,r1/r2,r3/r4,r4/t3} \draw[posedge] (\x)--(\y);
  \draw[negedge] (u)--(v); \draw[negedge] (r2)--(r3);
  \foreach \v/\p in {u/0,v/0,t2/0,t1/14.6,t3/-14.6,r1/44.7,r2/74.9,r3/-74.9,r4/-44.7}
    {\node[ph] at (\v) {}; \phasearrow{\v}{\p}}
\end{tikzpicture}}\hspace*{\fill}
\caption{Phases of minimum energy $H$ for identical oscillators. Each arrow is rotated counterclockwise from the vertical by the phase $\varphi_u$ of its vertex, and the intensity of the red halo of each edge is proportional to the absolute value of its twist. (a) A balanced graph, with the two factions in antiphase. (b) An unbalanced cycle, where the twist spreads evenly across all the edges. (c) An unbalanced graph with negative cycles of very different lengths, where the twist concentrates on a single edge of the short cycles and spreads out along the long one.}
\label{fig:kuramoto}
\end{figure}
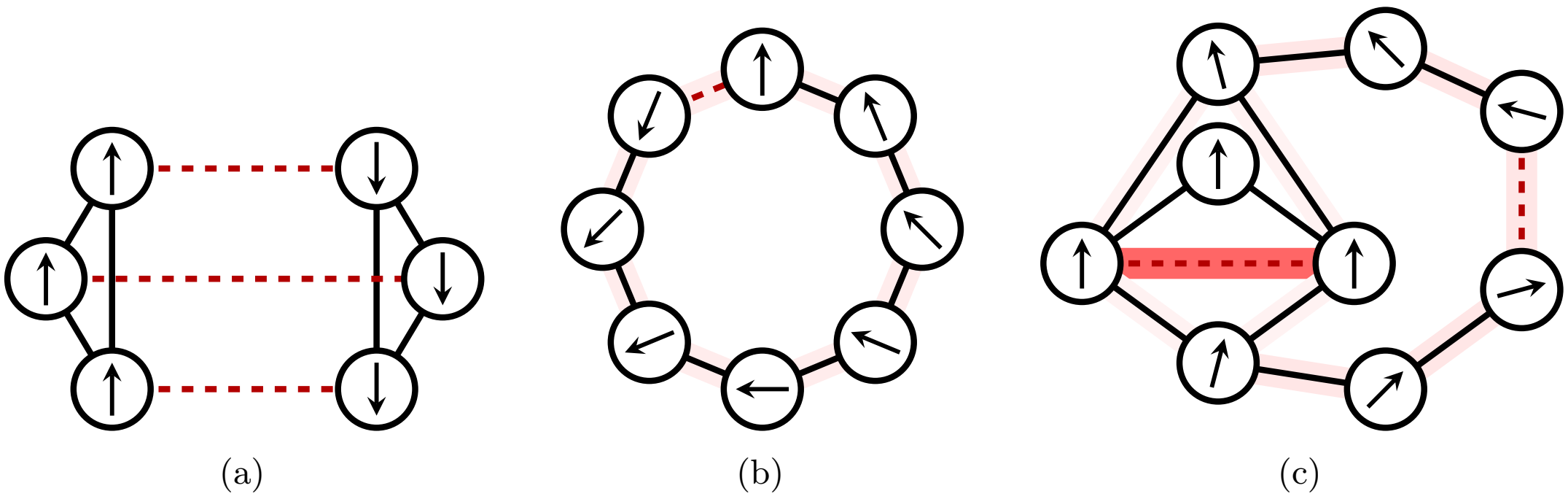

Table~\ref{tab:dynamics} summarizes the three models of this section.

\begin{table}[htbp]
\centering
\footnotesize
\setlength{\tabcolsep}{4pt}
\begin{tabular}{>{\raggedright\arraybackslash}p{2.7cm}>{\raggedright\arraybackslash}p{3.8cm}>{\raggedright\arraybackslash}p{3.1cm}>{\raggedright\arraybackslash}p{4.2cm}}
\hline
\textbf{Model} & \textbf{Dynamics} & \textbf{Long-time state if $G$ is balanced} & \textbf{Long-time state if $G$ is unbalanced} \\
\hline
Consensus (Eq.~\eqref{eq:altafini}), opinions $x_u\in\mathbb{R}$ & $\dot x=-Lx$ & Opposite opinions on the two factions & Opinions decay to zero, approximately proportional to $\psi_1$ during the transient \\
\hline
Random walk (Eq.~\eqref{eq:signed_rw}), polarization $x_u=p^+_u-p^-_u$ & $x(t+1)=AD^{-1}x(t)$ & Opposite polarizations on the two factions & Polarization decays to zero, or alternates in sign if $G$ is antibalanced \\
\hline
Kuramoto (Eq.~\eqref{eq:kuramoto}) with identical oscillators, phases $\varphi_u$ in the rotating frame & $\dot\varphi_u=K\sum_vA_{uv}\sin(\varphi_v-\varphi_u)$ & Two factions in antiphase (state of minimum energy) & Compromise among conflicting relations, with twists concentrated on edges shared by short negative cycles and spread along long ones \\
\hline
\end{tabular}
\caption{Summary of the three dynamical systems of Section~\ref{sec:dynamics} on a connected signed graph $G$. For the random walk, we assume that the underlying graph is not bipartite.}
\label{tab:dynamics}
\end{table}

\section{Conclusion}
\label{sec:conclusion}

In this article, we have presented the mathematics of signed networks around a single idea. Each edge imposes a relation on its endpoints, agreement if it is positive and disagreement if it is negative. The central question is how many of these relations can be satisfied at the same time, with structural balance being the case in which all of them can be satisfied. The equivalent characterizations of balance that we have discussed in Sections~\ref{sec:balance} and~\ref{sec:laplacian} (every cycle is positive, the vertices split into two factions, a switching turns every edge positive, the double cover is disconnected and the signed Laplacian is singular) are different ways of checking that no relation is in conflict with the others. The same idea motivates the local rule upon which we have built the dynamics of Section~\ref{sec:dynamics}, in which each vertex changes its state to satisfy the relations of its edges. 

Since real networks are rarely balanced, we often need to quantify imbalance, for example with the frustration index, which counts the minimum number of violated relations when the states are restricted to $\pm1$. If we allow arbitrary real states $x$, the frustration is generalized into an energy $x^{T}Lx$ that also quantifies \emph{how much} each relation is violated. In between these two cases, we have coupled oscillators, where states are restricted to the unit circle and violations can be spread along cycles. Therefore, the frustration index, the minimum energy of the oscillators and $\lambda_1$ correspond to the minimum of the same quadratic form of $L$ under weaker and weaker constraints (Proposition~\ref{prop:kuramoto}, item 3). Among normalized states, the energy is minimized by the eigenvector $\psi_1$ of the smallest eigenvalue $\lambda_1$ of $L$, with minimum value $\lambda_1$. Hence $\lambda_1$ gives a lower bound on the frustration index, and controls the duration of the transients of the consensus dynamics. Moreover, the signs of $\psi_1$ give an approximate partition into factions. We can therefore see spectral, combinatorial and dynamical approaches to frustration as different perspectives on the same problem.

We have deliberately focused on the mathematical properties of signed networks and left out many important aspects related to the statistical analysis of data, including the principled inference of factions~\cite{zhang2025meso} and the prediction of signs~\cite{leskovec_predicting_2010}. These topics, together with applications, are covered in our recent review~\cite{diaz-diaz_signed_2026}. We have also restricted ourselves to undirected networks, leaving aside directed networks, in which balance competes with alternative theories such as status theory~\cite{leskovec_signed_2010}. Finally, if we replace the sign of each edge by an element $g$ of a group $\mathcal{G}$, we obtain a more general object known as a \textit{gain graph}~\cite{zaslavsky_signed_1982}. In a gain graph, an edge $\{u,v\}$ requires $\theta(u)=g\,\theta(v)$ for the states $\theta(u),\theta(v)\in\mathcal{G}$ of its endpoints. The magnetic Laplacian used for directed networks~\cite{fanuel_magnetic_2018} is one example of the Laplacian of a gain graph in which $g$ is a complex phase.

Several questions within the framework of this primer are still open. First, when more than two states are allowed, as in weak balance, much of the toolbox is missing, although recent work has started to address this gap~\cite{babul_strong_2025}. Second, applying the mathematical tools discussed in this primer to real data requires a statistical baseline, that is, a comparison with an appropriate null model. Which null model is appropriate is still debated~\cite{hao2024proper,gallo_testing_2024}.  Third, the interplay between frustration and nonlinear dynamics, e.g.\ the multistability of oscillators on networks with many overlapping negative cycles, is only partially understood~\cite{levnajic_emergent_2011}. We hope that this primer will make it easier to move between the combinatorial, spectral and dynamical perspectives that these questions will surely require.

\funding{F.D.-D. acknowledges funding from PID2022-141802NB-I00 (BASIC), funded by MCIN/AEI/\ 10.13039/501100011033 and by ``ERDF A way of making Europe'', and from Universidad Carlos III de Madrid through its Programa Propio de Investigaci\'on (Proyectos J\'ovenes PPIT2025, project IDISC, 2025/00800/001).
R.L. acknowledges support from the EPSRC Grants EP/V013068/1, EP/V03474X/1, and EP/Y028872/1.}

\roles{Both authors contributed equally to the conceptualization, writing and revision of this article.}

\suppdata{The code used to generate Figures~\ref{fig:spectral}, \ref{fig:altafini} and~\ref{fig:polarization}, and to compute the values in Figures~\ref{fig:measures-differ} and~\ref{fig:kuramoto}, can be found at \url{https://github.com/fernandodiazdiaz/primer_on_signed_networks}}

\paragraph{AI use declaration} 
The authors used Claude Opus 5.5 (Anthropic) to suggest language corrections to the main text, to double-check the mathematical results, to draft some sections of the Supplementary Information, to write the code that generates the figures and to check references. The choice of included contents, mathematical statements, and conclusions is the authors' own. The authors verified all AI-assisted output and take full responsibility for the article.

\bibliographystyle{jphyscomplex}
{\footnotesize
\bibliography{tutorial_signed_nets}

@article{zaslavsky_signed_1982,
	title = {Signed graphs},
	volume = {4},
	doi = {10.1016/0166-218X(82)90033-6},
	number = {1},
	journal = {Discrete Appl. Math.},
	author = {Zaslavsky, Thomas},
	year = {1982},
	pages = {47--74},
}

@incollection{zaslavsky_matrices_2013,
	title = {Matrices in the theory of signed simple graphs},
	booktitle = {Advances in {Discrete} {Mathematics} and {Applications}: {Mysore}, 2008},
	editor = {Acharya, B. D. and Katona, G. O. H. and Ne{\v{s}}et{\v{r}}il, J.},
	series = {Ramanujan Mathematical Society Lecture Notes Series},
	number = {13},
	pages = {207--229},
	publisher = {Ramanujan Mathematical Society},
	address = {Mysore, India},
	author = {Zaslavsky, Thomas},
	year = {2010},
	note = {arXiv:1303.3083 [math.CO]},
}

@misc{diaz-diaz_signed_2026,
	title = {Signed networks: theory, methods, and applications},
	doi = {10.48550/arXiv.2511.17247},
	author = {Diaz-Diaz, Fernando and Candellone, Elena and Gonzalez-Casado, Miguel A. and Fraxanet, Emma and Vendeville, Antoine and Ferri, Irene and Teixeira, Andreia Sofia},
	year = {2026},
	note = {arXiv:2511.17247},
}

@article{heider_attitudes_1946,
	title = {Attitudes and cognitive organization},
	volume = {21},
	number = {1},
	doi = {10.1080/00223980.1946.9917275},
	journal = {J. Psychol.},
	author = {Heider, Fritz},
	year = {1946},
	pages = {107--112},
}

@article{zaslavsky_mathematical_2018,
	title = {A mathematical bibliography of signed and gain graphs and allied areas},
	journal = {Electron. J. Combin.},
	doi = {10.37236/29},
	author = {Zaslavsky, Thomas},
	year = {2018},
	volume = {DS8},
}

@article{cartwright_structural_1956,
	address = {US},
	title = {Structural balance: a generalization of {Heider}'s theory},
	volume = {63},
	doi = {10.1037/h0046049},
	number = {5},
	journal = {Psychol. Rev.},
	publisher = {American Psychological Association},
	author = {Cartwright, Dorwin and Harary, Frank},
	year = {1956},
	pages = {277--293},
}

@article{harary_measurement_1959,
	title = {On the measurement of structural balance},
	volume = {4},
	doi = {10.1002/bs.3830040405},
	number = {4},
	journal = {Behav. Sci.},
	author = {Harary, Frank},
	year = {1959},
	pages = {316--323},
}

@article{harary_structural_1957,
	title = {Structural duality},
	volume = {2},
	doi = {10.1002/bs.3830020403},
	number = {4},
	journal = {Behav. Sci.},
	author = {Harary, Frank},
	year = {1957},
	pages = {255--265},
}

@article{harary_notion_1953,
	title = {On the notion of balance of a signed graph},
	volume = {2},
	doi = {10.1307/mmj/1028989917},
	number = {2},
	journal = {Michigan Math. J.},
	publisher = {University of Michigan, Department of Mathematics},
	author = {Harary, Frank},
	year = {1953},
	pages = {143--146},
}

@article{gallo_testing_2024,
	title = {Testing structural balance theories in heterogeneous signed networks},
	volume = {7},
	doi = {10.1038/s42005-024-01640-7},
	number = {1},
	journal = {Commun. Phys.},
	publisher = {Nature Publishing Group},
	author = {Gallo, Anna and Garlaschelli, Diego and Lambiotte, Renaud and Saracco, Fabio and Squartini, Tiziano},
	year = {2024},
	pages = {154},
}

@article{toulouse_theory_1977,
	title = {Theory of the frustration effect in spin glasses: {I}},
	volume = {2},
	journal = {Communications on Physics},
	author = {Toulouse, G\'erard},
	year = {1977},
	pages = {115--119},
	note = {Reprinted in M. M\'ezard, G. Parisi and M. A. Virasoro, Spin Glass Theory and Beyond, World Scientific, 1987, pp. 99--103.},
}

@book{heider_psychology_1958,
	address = {New York},
	title = {The psychology of interpersonal relations},
	doi = {10.1037/10628-000},
	publisher = {Wiley},
	author = {Heider, Fritz},
	year = {1958},
}

@article{davis_clustering_1967,
	title = {Clustering and structural balance in graphs},
	volume = {20},
	doi = {10.1177/001872676702000206},
	number = {2},
	journal = {Hum. Relat.},
	publisher = {SAGE Publications Ltd},
	author = {Davis, James A.},
	year = {1967},
	pages = {181--187},
}

@article{aref_balance_2019,
	title = {Balance and frustration in signed networks},
	volume = {7},
	doi = {10.1093/comnet/cny015},
	number = {2},
	journal = {J. Complex Netw.},
	author = {Aref, Samin and Wilson, Mark C.},
	year = {2019},
	pages = {163--189},
}

@inproceedings{leskovec_predicting_2010,
	address = {New York},
	title = {Predicting positive and negative links in online social networks},
	doi = {10.1145/1772690.1772756},
	booktitle = {Proceedings of the 19th International Conference on World Wide Web},
	publisher = {ACM},
	author = {Leskovec, Jure and Huttenlocher, Daniel and Kleinberg, Jon},
	year = {2010},
	pages = {641--650},
}

@article{kirkley_balance_2019,
	title = {Balance in signed networks},
	volume = {99},
	doi = {10.1103/PhysRevE.99.012320},
	number = {1},
	journal = {Phys. Rev. E},
	publisher = {American Physical Society},
	author = {Kirkley, Alec and Cantwell, George T. and Newman, M. E. J.},
	year = {2019},
	pages = {012320},
}

@article{estrada_walk-based_2014,
	title = {Walk-based measure of balance in signed networks: detecting lack of balance in social networks},
	volume = {90},
	doi = {10.1103/PhysRevE.90.042802},
	number = {4},
	journal = {Phys. Rev. E},
	publisher = {American Physical Society},
	author = {Estrada, Ernesto and Benzi, Michele},
	year = {2014},
	pages = {042802},
}

@article{estrada_rethinking_2019,
	title = {Rethinking structural balance in signed social networks},
	volume = {268},
	doi = {10.1016/j.dam.2019.04.019},
	journal = {Discrete Appl. Math.},
	author = {Estrada, Ernesto},
	year = {2019},
	pages = {70--90},
}

@article{talaga_polarization_2023,
	title = {Polarization and multiscale structural balance in signed networks},
	volume = {6},
	doi = {10.1038/s42005-023-01467-8},
	number = {1},
	journal = {Commun. Phys.},
	publisher = {Nature Publishing Group},
	author = {Talaga, Szymon and Stella, Massimo and Swanson, Trevor James and Teixeira, Andreia Sofia},
	year = {2023},
	pages = {349},
}

@article{diaz-diaz_mathematical_2024,
	title = {Mathematical modeling of local balance in signed networks and its applications to global international analysis},
	volume = {70},
	doi = {10.1007/s12190-024-02204-2},
	number = {6},
	journal = {J. Appl. Math. Comput.},
	author = {Diaz-Diaz, Fernando and Bartesaghi, Paolo and Estrada, Ernesto},
	year = {2024},
	pages = {6195--6218},
}

@article{singh_measuring_2017,
	title = {Measuring the balance of signed networks and its application to sign prediction},
	volume = {2017},
	doi = {10.1088/1742-5468/aa73ef},
	number = {6},
	journal = {J. Stat. Mech.},
	publisher = {IOP Publishing and SISSA},
	author = {Singh, Ranveer and Adhikari, Bibhas},
	year = {2017},
	pages = {063302},
}

@article{tian_spreading_2024,
	title = {Spreading and structural balance on signed networks},
	volume = {23},
	number = {1},
	doi = {10.1137/22M1542325},
	journal = {SIAM J. Appl. Dyn. Syst.},
	author = {Tian, Yu and Lambiotte, Renaud},
	year = {2024},
	pages = {50--80},
}

@article{barahona_computational_1982,
	title = {On the computational complexity of {Ising} spin glass models},
	volume = {15},
	doi = {10.1088/0305-4470/15/10/028},
	number = {10},
	journal = {J. Phys. A: Math. Gen.},
	author = {Barahona, F.},
	year = {1982},
	pages = {3241},
}

@article{facchetti_computing_2011,
	title = {Computing global structural balance in large-scale signed social networks},
	volume = {108},
	doi = {10.1073/pnas.1109521108},
	number = {52},
	journal = {Proc. Natl Acad. Sci. USA},
	publisher = {Proceedings of the National Academy of Sciences},
	author = {Facchetti, Giuseppe and Iacono, Giovanni and Altafini, Claudio},
	year = {2011},
	pages = {20953--20958},
}

@article{aref_modeling_2020,
	title = {A modeling and computational study of the frustration index in signed networks},
	volume = {75},
	doi = {10.1002/net.21907},
	number = {1},
	journal = {Networks},
	author = {Aref, Samin and Mason, Andrew J. and Wilson, Mark C.},
	year = {2020},
	pages = {95--110},
}

@misc{diaz-diaz_gremban_2025,
	title = {{Gremban} expansion for signed networks: algebraic and combinatorial foundations for community-faction detection},
	doi = {10.48550/arXiv.2509.14193},
	author = {Diaz-Diaz, Fernando and Devriendt, Karel and Lambiotte, Renaud},
	year = {2025},
	note = {arXiv:2509.14193},
}

@incollection{traag_partitioning_2019,
	title = {Partitioning signed networks},
	booktitle = {Advances in {Network} {Clustering} and {Blockmodeling}},
	publisher = {Wiley},
	author = {Traag, Vincent and Doreian, Patrick and Mrvar, Andrej},
	year = {2019},
	pages = {225--249},
	doi = {10.1002/9781119483298.ch8},
	editor = {Doreian, Patrick and Batagelj, Vladimir and Ferligoj, Anu{\v s}ka},
}

@book{peixoto_descriptive_2023,
	address = {Cambridge},
	series = {Elements in the {Structure} and {Dynamics} of {Complex} {Networks}},
	title = {Descriptive vs. {Inferential} {Community} {Detection} in {Networks}: {Pitfalls}, {Myths} and {Half}-{Truths}},
	doi = {10.1017/9781009118897},
	publisher = {Cambridge University Press},
	author = {Peixoto, Tiago P.},
	year = {2023},
}

@article{babul_strong_2025,
	title = {Strong and weak random walks on signed networks},
	volume = {2},
	number = {1},
	doi = {10.1038/s44260-025-00027-1},
	journal = {npj Complex.},
	author = {Babul, Shazia'Ayn and Tian, Yu and Lambiotte, Renaud},
	year = {2025},
	pages = {4},
}

@article{bansal_correlation_2004,
	title = {Correlation clustering},
	volume = {56},
	number = {1--3},
	doi = {10.1023/B:MACH.0000033116.57574.95},
	journal = {Mach. Learn.},
	author = {Bansal, Nikhil and Blum, Avrim and Chawla, Shuchi},
	year = {2004},
	pages = {89--113},
}

@article{akiyama_balancing_1981,
	title = {Balancing signed graphs},
	volume = {3},
	number = {4},
	doi = {10.1016/0166-218X(81)90001-9},
	journal = {Discrete Appl. Math.},
	author = {Akiyama, Jin and Avis, David and Chv\'atal, Va\v{s}ek and Era, Hiroshi},
	year = {1981},
	pages = {227--233},
}

@article{hao2024proper,
	title = {Proper network randomization is key to assessing social balance},
	volume = {10},
	number = {18},
	pages = {eadj0104},
	journal = {Sci. Adv.},
	author = {Hao, Bingjie and Kov\'acs, Istv\'an A.},
	year = {2024},
	publisher = {American Association for the Advancement of Science},
	doi = {10.1126/sciadv.adj0104},
}

@article{iacono2010determining,
	title = {Determining the distance to monotonicity of a biological network: a graph-theoretical approach},
	volume = {4},
	number = {3},
	pages = {223--235},
	journal = {IET Syst. Biol.},
	author = {Iacono, Giovanni and Ramezani, Fahimeh and Soranzo, Nicola and Altafini, Claudio},
	year = {2010},
	publisher = {IET},
	doi = {10.1049/iet-syb.2009.0040},
}

@article{zhang2025meso,
	title = {Mesoscale structures in signed networks},
	volume = {12},
	number = {41},
	doi = {10.1126/sciadv.aee5886},
	journal = {Sci. Adv.},
	author = {Zhang, Wei and Boichak, Olga and Alexander, Tristram J. and Peixoto, Tiago P. and Altmann, Eduardo G.},
	year = {2026},
	pages = {eaee5886},
}

@inproceedings{kunegis_spectral_2010,
	title = {Spectral analysis of signed graphs for clustering, prediction and visualization},
	booktitle = {Proceedings of the 2010 {SIAM} International Conference on Data Mining},
	author = {Kunegis, J{\'e}r{\^o}me and Schmidt, Stephan and Lommatzsch, Andreas and Lerner, J{\"u}rgen and De Luca, Ernesto W. and Albayrak, Sahin},
	year = {2010},
	pages = {559--570},
	doi = {10.1137/1.9781611972801.49},
}

@article{atay_cheeger_2020,
	title = {Cheeger constants, structural balance, and spectral clustering analysis for signed graphs},
	volume = {343},
	number = {1},
	journal = {Discrete Math.},
	author = {Atay, Fatihcan M. and Liu, Shiping},
	year = {2020},
	pages = {111616},
	doi = {10.1016/j.disc.2019.111616},
}

@article{cvetkovic_signless_2007,
	title = {Signless {Laplacians} of finite graphs},
	volume = {423},
	number = {1},
	journal = {Linear Algebra Appl.},
	author = {Cvetkovi{\'c}, Drago{\v s} and Rowlinson, Peter and Simi{\'c}, Slobodan K.},
	year = {2007},
	pages = {155--171},
	doi = {10.1016/j.laa.2007.01.009},
}

@article{shi_dynamics_2019,
	title = {Dynamics over signed networks},
	volume = {61},
	number = {2},
	journal = {SIAM Rev.},
	author = {Shi, Guodong and Altafini, Claudio and Baras, John S.},
	year = {2019},
	pages = {229--257},
	doi = {10.1137/17M1134172},
}

@article{hou_laplacian_2003,
	title = {On the {Laplacian} eigenvalues of signed graphs},
	volume = {51},
	number = {1},
	journal = {Linear Multilinear Algebra},
	author = {Hou, Yaoping and Li, Jiongsheng and Pan, Yongliang},
	year = {2003},
	pages = {21--30},
	doi = {10.1080/0308108031000053611},
}

@article{fiedler_algebraic_1973,
	title = {Algebraic connectivity of graphs},
	volume = {23},
	number = {2},
	journal = {Czechoslovak Mathematical Journal},
	author = {Fiedler, Miroslav},
	year = {1973},
	pages = {298--305},
	doi = {10.21136/CMJ.1973.101168},
}

@article{altafini_consensus_2013,
	title = {Consensus problems on networks with antagonistic interactions},
	volume = {58},
	number = {4},
	journal = {IEEE Trans. Autom. Control},
	author = {Altafini, Claudio},
	year = {2013},
	pages = {935--946},
	doi = {10.1109/TAC.2012.2224251},
}

@article{bronski_spectral_2014,
	title = {Spectral theory for dynamics on graphs containing attractive and repulsive interactions},
	volume = {74},
	number = {1},
	journal = {SIAM J. Appl. Math.},
	author = {Bronski, Jared C. and DeVille, Lee},
	year = {2014},
	pages = {83--105},
	doi = {10.1137/130913973},
}

@article{acebron_kuramoto_2005,
	title = {The {Kuramoto} model: {A} simple paradigm for synchronization phenomena},
	volume = {77},
	number = {1},
	doi = {10.1103/RevModPhys.77.137},
	journal = {Rev. Mod. Phys.},
	author = {Acebr{\'o}n, Juan A. and Bonilla, L. L. and P{\'e}rez Vicente, Conrad J. and Ritort, F{\'e}lix and Spigler, Renato},
	year = {2005},
	pages = {137--185},
}

@article{zanette_synchronization_2005,
	title = {Synchronization and frustration in oscillator networks with attractive and repulsive interactions},
	volume = {72},
	number = {2},
	doi = {10.1209/epl/i2005-10238-4},
	journal = {Europhys. Lett.},
	author = {Zanette, Dami{\'a}n H.},
	year = {2005},
	pages = {190--196},
}

@inproceedings{jung_personalized_2016,
  author    = {Jung, Jinhong and Jin, Woojeong and Sael, Lee and Kang, U},
  title = {Personalized ranking in signed networks using signed random walk with restart},
  booktitle = {2016 IEEE 16th International Conference on Data Mining (ICDM)},
  pages     = {973--978},
  year      = {2016}
}

@phdthesis{gremban_combinatorial_1996,
  author = {Gremban, Keith D.},
  title = {Combinatorial Preconditioners for Sparse, Symmetric, Diagonally Dominant Linear Systems},
  school = {Carnegie Mellon University},
  year   = {1996},
	address = {Pittsburgh, PA},
	note = {{Technical Report CMU-CS-96-123}},
}

@article{fox_numerical_2017,
  author  = {Fox, Alyson and Manteuffel, Thomas and Sanders, Geoffrey},
  title = {Numerical methods for {Gremban}'s expansion of signed graphs},
  journal = {SIAM J. Sci. Comput.},
  volume  = {39},
  number  = {5},
  pages   = {S945--S968},
  year    = {2017},
	doi = {10.1137/16M1082433},
}

@article{masuda_random_2017,
  author  = {Masuda, Naoki and Porter, Mason A. and Lambiotte, Renaud},
  title   = {Random walks and diffusion on networks},
  journal = {Phys. Rep.},
  volume  = {716--717},
  pages   = {1--58},
  year    = {2017},
	doi = {10.1016/j.physrep.2017.07.007},
}

@article{levnajic_emergent_2011,
  author  = {Levnaji\'c, Zoran},
  title   = {Emergent multistability and frustration in phase-repulsive networks of oscillators},
  journal = {Phys. Rev. E},
  volume  = {84},
  pages   = {016231},
  year    = {2011},
	doi = {10.1103/PhysRevE.84.016231},
}

@inproceedings{leskovec_signed_2010,
	address = {New York},
	title = {Signed networks in social media},
	doi = {10.1145/1753326.1753532},
	booktitle = {Proceedings of the SIGCHI Conference on Human Factors in Computing Systems},
	publisher = {ACM},
	author = {Leskovec, Jure and Huttenlocher, Daniel and Kleinberg, Jon},
	year = {2010},
	pages = {1361--1370},
}

@article{fanuel_magnetic_2018,
  author  = {Fanuel, Micha{\"e}l and Ala{\'i}z, Carlos M. and Fern{\'a}ndez, {\'A}ngela and Suykens, Johan A. K.},
  title   = {Magnetic eigenmaps for the visualization of directed networks},
  journal = {Applied and Computational Harmonic Analysis},
  volume  = {44},
  number  = {1},
  pages   = {189--199},
  year    = {2018},
  doi     = {10.1016/j.acha.2017.01.004}
}

@inproceedings{cucuringu_sponge_2019,
  author    = {Cucuringu, Mihai and Davies, Peter and Glielmo, Aldo and Tyagi, Hemant},
  title     = {{SPONGE}: A generalized eigenproblem for clustering signed networks},
  booktitle = {Proceedings of the Twenty-Second International Conference on Artificial Intelligence and Statistics},
  series    = {Proceedings of Machine Learning Research},
  volume    = {89},
  pages     = {1088--1098},
  publisher = {PMLR},
  year      = {2019},
  url       = {https://proceedings.mlr.press/v89/cucuringu19a.html}
}

@article{krzakala_spectral_2013,
  author  = {Krzakala, Florent and Moore, Cristopher and Mossel, Elchanan and Neeman, Joe and Sly, Allan and Zdeborov{\'a}, Lenka and Zhang, Pan},
  title   = {Spectral redemption in clustering sparse networks},
  journal = {Proceedings of the National Academy of Sciences},
  volume  = {110},
  number  = {52},
  pages   = {20935--20940},
  year    = {2013}
}

@inproceedings{saade_spectral_2014,
  author    = {Saade, Alaa and Krzakala, Florent and Zdeborov{\'a}, Lenka},
  title     = {Spectral clustering of graphs with the {B}ethe {H}essian},
  booktitle = {Advances in Neural Information Processing Systems 27},
  pages     = {406--414},
  year      = {2014}
}
}

\clearpage
\setcounter{section}{0}
\setcounter{equation}{0}
\setcounter{figure}{0}
\setcounter{table}{0}
\setcounter{theorem}{0}
\setcounter{definition}{0}
\renewcommand{\thesection}{S\arabic{section}}
\renewcommand{\theequation}{S\arabic{equation}}
\renewcommand{\thefigure}{S\arabic{figure}}
\renewcommand{\thetable}{S\arabic{table}}
\renewcommand{\theHsection}{S\arabic{section}}
\renewcommand{\theHequation}{S\arabic{equation}}
\renewcommand{\theHfigure}{S\arabic{figure}}
\renewcommand{\theHtable}{S\arabic{table}}
\renewcommand{\theHtheorem}{S\thesection.\arabic{theorem}}
\renewcommand{\theHdefinition}{S\thesection.\arabic{definition}}

\begin{center}
{\Large\bfseries Supplementary Information for\\[2pt] ``A primer on the mathematics of signed networks''\par}
\vspace{3mm}
{Fernando Diaz-Diaz and Renaud Lambiotte\par}
\end{center}
\vspace{4mm}

\noindent This Supplementary Information contains the proofs of the results stated in the main text, together with additional material that complements its discussion of frustration. In Section~\ref{sec:proofs}, we will prove the results of the main text in the order in which they appear, restating each of them before its proof. We will skip Proposition~\ref{prop:switching-invariance} (switching invariance of the spectrum of $A$) and Theorem~\ref{thm:altafini} (long-time behaviour of the consensus dynamics) because the main text already contains their complete proofs. Section~\ref{sec:estimating} contains the bounds and estimation methods for the frustration index mentioned in the main text, whereas Section~\ref{sec:cheeger} states and proves the signed Cheeger inequality.

We will use the notation of the main text, with $G=(V,E,\sigma)$ a signed graph with $n$ vertices, $m$ edges and signed adjacency matrix $A$. We will write a walk of length $|W|=k$ as the sequence $W=(u_0,u_1,\dots,u_k)$ of the vertices that it visits, where $\{u_{i-1},u_i\}\in E$ for $i=1,\dots,k$. A \emph{closed walk} is a walk with $u_k=u_0$. Since the \emph{reverse} $(u_k,\dots,u_0)$ of $W$ uses the same edges as $W$, both walks have the same sign. Finally, if a walk $W'$ starts at the last vertex of $W$, we will write $WW'$ for the walk that follows $W$ and then $W'$. Its edges are those of $W$ together with those of $W'$, so its sign is $\sigma(WW')=\sigma(W)\sigma(W')$.

\section{Proofs of the results of the main text}
\label{sec:proofs}

\begin{restated}{Theorem}{thm:walks}
Let $G=(V,E,\sigma)$ be a signed graph with signed adjacency matrix $A$. For every integer $k\ge1$, the $(u,v)$-entry of $A^k$ is equal to the number of positive walks of length $k$ from $u$ to $v$ minus the number of negative walks of length $k$ from $u$ to $v$. That is,
\[
(A^k)_{uv}=w^+_{uv}(k)-w^-_{uv}(k),
\]
where $w^+_{uv}(k)$ and $w^-_{uv}(k)$ denote the number of positive and negative walks of length $k$ from $u$ to $v$.
\end{restated}

\begin{proof}
As in the unsigned case, we will build the walks of length $k+1$ by adding one edge at the end of the walks of length $k$. The only new ingredient is that this last edge multiplies the sign of the walk by its own sign.

We will proceed by induction on $k$. For $k=1$, a walk of length one from $u$ to $v$ is a single edge. If $\{u,v\}\in E$, there is exactly one such walk, whose sign is $\sigma(uv)$, so $w^+_{uv}(1)-w^-_{uv}(1)=\sigma(uv)=A_{uv}$. If $\{u,v\}\notin E$, there are no walks and $A_{uv}=0$.

Let us now assume the result for some $k\ge1$ and fix two vertices $u$ and $v$. If we remove the last edge of a walk of length $k+1$ from $u$ to $v$, we obtain a walk $W$ of length $k$ from $u$ to a neighbour $v'$ of $v$. Conversely, if we add the edge $\{v',v\}$ at the end of any walk $W$ of length $k$ from $u$ to a neighbour $v'$ of $v$, we obtain a walk of length $k+1$ from $u$ to $v$. Hence the walks of length $k+1$ from $u$ to $v$ correspond one to one to the pairs formed by a neighbour $v'$ of $v$ and a walk $W$ of length $k$ from $u$ to $v'$. Since the sign of a walk is the product of the signs of its edges, the walk that corresponds to the pair $(v',W)$ has sign $\sigma(W)\,\sigma(v'v)$. To count the walks that end with the edge $\{v',v\}$, we will distinguish two cases.

\begin{itemize}
\item If $\{v',v\}$ is positive, the long walk has the same sign as $W$. The positive (resp.\ negative) walks from $u$ to $v'$ then produce positive (resp.\ negative) walks from $u$ to $v$, so their contribution to the difference $w^+_{uv}(k+1)-w^-_{uv}(k+1)$ is $w^+_{uv'}(k)-w^-_{uv'}(k)$.
\item If $\{v',v\}$ is negative, the long walk has the opposite sign to $W$. The positive (resp.\ negative) walks from $u$ to $v'$ then produce negative (resp.\ positive) walks from $u$ to $v$, so their contribution is $-\big(w^+_{uv'}(k)-w^-_{uv'}(k)\big)$.
\end{itemize}
In both cases, the contribution of the neighbour $v'$ is $\big(w^+_{uv'}(k)-w^-_{uv'}(k)\big)A_{v'v}$. If we add up these contributions over all the neighbours $v'$ of $v$, we obtain
\[
w^+_{uv}(k+1)-w^-_{uv}(k+1)=\sum_{v'\in V}\big(w^+_{uv'}(k)-w^-_{uv'}(k)\big)A_{v'v}=\sum_{v'\in V}(A^k)_{uv'}A_{v'v}=(A^{k+1})_{uv}.
\]
In the first equality, we have extended the sum to all the vertices $v'\in V$. This extension does not change the sum because $A_{v'v}=0$ when $v'$ is not a neighbour of $v$. In the second equality, we have used the induction hypothesis.
\end{proof}

The main text states that the sign of a cycle is a switching invariant. We will prove a slightly more general statement that we will use several times in this section.

\begin{proposition}\label{prop:walk-switching}
Let $\theta$ be a switching function and let $W=(u_0,\dots,u_k)$ be a walk of $G$. The sign of $W$ in the switched graph $G^\theta$ is
\begin{equation}\label{eq:walk-switching}
\sigma^\theta(W)=\theta(u_0)\,\sigma(W)\,\theta(u_k).
\end{equation}
In particular, the sign of every closed walk (and hence of every cycle) is a switching invariant.
\end{proposition}

\begin{proof}
By definition of switching, the sign of the edge $\{u_{i-1},u_i\}$ in $G^\theta$ is $\theta(u_{i-1})\sigma(u_{i-1}u_i)\theta(u_i)$. Hence
\[
\sigma^\theta(W)=\prod_{i=1}^{k}\theta(u_{i-1})\,\sigma(u_{i-1}u_i)\,\theta(u_i)
=\theta(u_0)\Big(\prod_{i=1}^{k-1}\theta(u_i)^2\Big)\theta(u_k)\prod_{i=1}^{k}\sigma(u_{i-1}u_i).
\]
In the second equality, we have regrouped the factors $\theta$. While $u_0$ and $u_k$ appear once, every intermediate vertex $u_i$ with $1\le i\le k-1$ appears twice, as an endpoint of both $\{u_{i-1},u_i\}$ and $\{u_i,u_{i+1}\}$. Since $\theta(u_i)^2=1$, the middle product is equal to one, whereas the last product is $\sigma(W)$, so we obtain Eq.~\eqref{eq:walk-switching}. If $W$ is closed, then $u_k=u_0$ and $\theta(u_0)\theta(u_k)=\theta(u_0)^2=1$, so that $\sigma^\theta(W)=\sigma(W)$. Finally, every cycle is a closed walk.
\end{proof}

In words, a walk that passes through a switched vertex enters it through one edge and leaves it through another. Since the two sign reversals cancel each other, only the endpoints of the walk can change its sign, as in the cycle $1-2-5-4-1$ of Figure~\ref{fig:switching} of the main text.

Several proofs of this section will use closed walks instead of cycles because closed walks are easier to build. For example, if we go from a vertex to a cycle, traverse the cycle and come back along the same route, we obtain a closed walk that is usually not a cycle because it repeats vertices. The following lemma will allow us to pass from closed walks to cycles.

\begin{figure}[t]
\centering
\tikzset{
  vtx/.style={circle, draw=black, line width=1.2pt, fill=white, minimum size=4mm, inner sep=0pt},
  midarrow/.style={postaction={decorate}, decoration={markings, mark=at position 0.6 with {\arrow{Stealth[length=2.5mm]}}}},
  walkA/.style={blue!60!black, line width=1.6pt, midarrow},
  walkB/.style={orange!85!black, line width=1.6pt, midarrow},
}
\begin{subfigure}[b]{0.45\textwidth}
\centering
\begin{tikzpicture}
  \coordinate (u0) at (0,0);
  \coordinate (a) at (1.2,1);
  \coordinate (w) at (2.4,0);
  \coordinate (b) at (1.2,-1);
  \coordinate (c) at (3.6,1);
  \coordinate (d) at (4.8,0);
  \coordinate (e) at (3.6,-1);
  \draw[walkA] (u0) -- (a);
  \draw[walkA] (a) -- (w);
  \draw[walkB] (w) -- (c);
  \draw[walkB] (c) -- (d);
  \draw[walkB] (d) -- (e);
  \draw[walkB] (e) -- (w);
  \draw[walkA] (w) -- (b);
  \draw[walkA] (b) -- (u0);
  \foreach \p in {u0,a,w,b,c,d,e} \node[vtx] at (\p) {};
  \node[left=2.5mm] at (u0) {$u_0$};
  \node[below=7mm] at (w) {$u_i=u_j$};
\end{tikzpicture}
\caption{}
\end{subfigure}
\hfill
\begin{subfigure}[b]{0.45\textwidth}
\centering
\begin{tikzpicture}
  \coordinate (r) at (0,0);
  \coordinate (p1) at (1,0);
  \coordinate (p2) at (2,0);
  \coordinate (c1) at (2.8,0.85);
  \coordinate (c2) at (3.9,0.5);
  \coordinate (c3) at (3.9,-0.5);
  \coordinate (c4) at (2.8,-0.85);
  \draw[posedge] (r) -- (p1) -- (p2);
  \draw[posedge] (p2) -- (c1) -- (c2);
  \draw[negedge] (c2) -- (c3);
  \draw[posedge] (c3) -- (c4) -- (p2);
  \foreach \p in {r,p1,p2,c1,c2,c3,c4} \node[vtx] at (\p) {};
  \node[left=2.5mm] at (r) {$r$};
  \node[above=2mm] at ($(r)!0.5!(p2)$) {$P$};
  \node at (3.3,0) {$C$};
\end{tikzpicture}
\caption{}
\end{subfigure}
\caption{Two constructions with closed walks. (a) A closed walk that starts at $u_0$ and visits the vertex $u_i=u_j$ twice. The detour $W_1$ (orange) and the closed walk $W_2$ that skips it (blue) are two shorter closed walks whose signs multiply to the sign of the original walk. (b) A path $P$ from a vertex $r$ to a negative cycle $C$. The closed walk $PC\bar P$ follows $P$, traverses $C$ and comes back along $P$, so its sign is $\sigma(P)^2\sigma(C)=-1$.}
\label{fig:walks}
\end{figure}
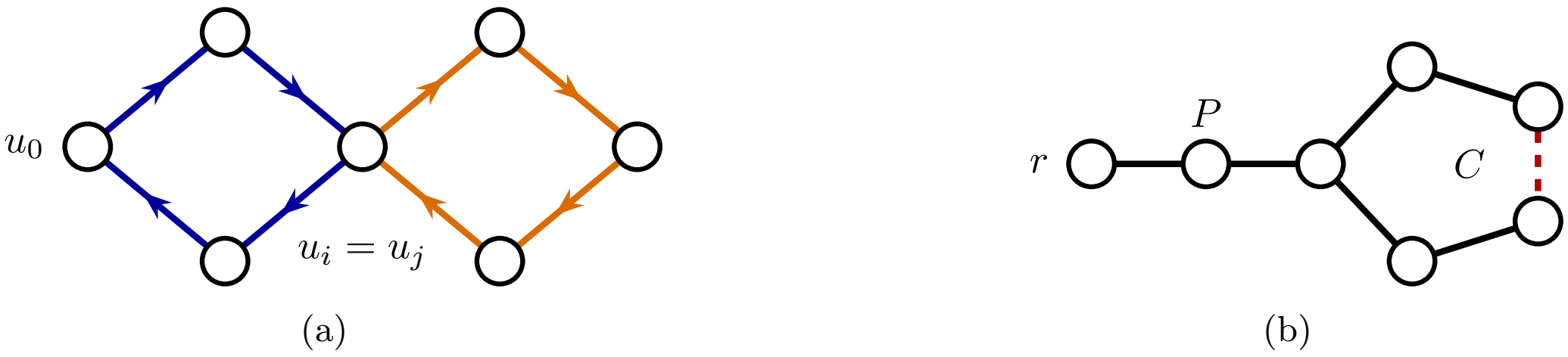

\begin{lemma}\label{lem:closed-walks}
The sign of every closed walk of $G$ is the product of the signs of some cycles of $G$. As a consequence, every cycle of $G$ is positive if and only if every closed walk of $G$ is positive.
\end{lemma}

\begin{proof}
When a closed walk repeats a vertex, it makes a detour that starts and ends at that vertex. If we cut the detour out, we split the closed walk into two shorter closed walks whose signs multiply to the sign of the original walk.

To make this argument precise, we will proceed by induction on the length $k$ of the closed walk $W=(u_0,u_1,\dots,u_k=u_0)$. If $k=0$, the walk has no edges and $\sigma(W)=1$ (we follow the usual convention that a product without factors is equal to one). Let us assume $k\ge1$ and the result for all closed walks shorter than $W$. Since $G$ has no loops, $k\ge2$, so we will distinguish two cases depending on whether $W$ repeats a vertex.

First, let us assume that the vertices $u_0,\dots,u_{k-1}$ are all different. If $k\ge3$, then $W$ is a cycle and there is nothing to prove. If $k=2$, then $W=(u_0,u_1,u_0)$ traverses the edge $\{u_0,u_1\}$ twice, so $\sigma(W)=\sigma(u_0u_1)^2=1$. By the convention of the case $k=0$, this sign is equal to the product of the signs over zero cycles.

Second, let us assume that there are indices $0\le i<j\le k-1$ with $u_i=u_j$. We then split $W$ into the detour $W_1=(u_i,u_{i+1},\dots,u_j)$ and the closed walk $W_2=(u_0,\dots,u_i,u_{j+1},\dots,u_k)$ that skips the detour (see Figure~\ref{fig:walks}(a)). The sequence $W_2$ is a valid walk because $u_i=u_j$ is adjacent to $u_{j+1}$. Since every edge of $W$ belongs to exactly one of $W_1$ and $W_2$, we have $\sigma(W)=\sigma(W_1)\sigma(W_2)$. Moreover, both $|W_1|=j-i$ and $|W_2|=k-(j-i)$ are at most $k-1$. The induction hypothesis therefore applies to $W_1$ and $W_2$, so $\sigma(W)$ is a product of signs of cycles.

For the second statement, we note that every cycle is a closed walk, so the positivity of all closed walks implies the positivity of all cycles. Conversely, if every cycle is positive, the first statement means we can write the sign of every closed walk as a product of factors $+1$.
\end{proof}

\begin{restated}{Theorem}{thm:harary}
For a signed graph $G$, the following statements are equivalent.
\begin{enumerate}
\item $G$ is balanced.
\item $G$ can be switched into an all-positive graph.
\item Every cycle of $G$ is positive.
\item Any two paths joining the same pair of vertices have the same sign.
\end{enumerate}
\end{restated}

\begin{proof}
We will first assume that $G$ is connected and prove the implications $1\Leftrightarrow2$, $2\Rightarrow3$, $3\Rightarrow4$ and $4\Rightarrow2$.

\emph{Statements 1 and 2 are equivalent.} Both a partition into two factions and a switching function assign one of two states to each vertex, so we only have to check that the two descriptions match. Given balanced factions $V_1,V_2$, we consider the switching function $\theta$ with $\theta(u)=+1$ on $V_1$ and $\theta(u)=-1$ on $V_2$. Since a positive edge has both endpoints in the same faction, it satisfies $\theta(u)\theta(v)=+1$, whereas a negative edge connects different factions and satisfies $\theta(u)\theta(v)=-1$. In both cases $\theta(u)\sigma(uv)\theta(v)=+1$, so every edge is positive in $G^\theta$. Conversely, if $G^\theta$ is all-positive, we define $V_1=\{u:\theta(u)=+1\}$ and $V_2=\{u:\theta(u)=-1\}$. Every edge then satisfies $\theta(u)\sigma(uv)\theta(v)=+1$, that is, $\sigma(uv)=\theta(u)\theta(v)$, so positive edges connect vertices of the same set whereas negative edges connect vertices of different sets.

\emph{Statement 2 implies statement 3.} If $G^\theta$ is all-positive, Proposition~\ref{prop:walk-switching} shows that every cycle $C$ satisfies $\sigma(C)=\sigma^\theta(C)=+1$.

\emph{Statement 3 implies statement 4.} Let $P$ and $Q$ be two paths from $u$ to $v$. If $\bar Q$ denotes the reverse of $Q$, then $P\bar Q$ is a closed walk with sign $\sigma(P)\sigma(Q)$. By statement~3 and Lemma~\ref{lem:closed-walks}, this sign is positive, so $\sigma(P)=\sigma(Q)$.

\emph{Statement 4 implies statement 2.} In this step, we have to build a switching function from the information that any two paths with the same endpoints have the same sign. To do so, we will fix a reference vertex $r$ with state $+1$ and propagate this state along the edges, leaving it unchanged across positive edges and reversing it across negative ones. Each vertex then receives the sign of a path that reaches it from $r$, so the construction is consistent only if all the paths from $r$ to a vertex have the same sign. In the unbalanced graph of Figure~\ref{fig:running} of the main text, for instance, the path $1-3-6$ assigns the state $+1$ to vertex~6 if we start at vertex~1, whereas the path $1-4-6$ assigns the state $-1$.

Let us now formalize this argument. For every vertex $u$, we choose a path $P_u$ from $r$ to $u$ (which exists because $G$ is connected) and define $\theta(u)=\sigma(P_u)$, with $\theta(r)=+1$ for the path of length zero. By statement~4, $\theta(u)$ does not depend on the choice of $P_u$. We still have to show that every edge $\{u,v\}$ satisfies $\theta(v)=\theta(u)\sigma(uv)$, distinguishing two cases. If $v$ does not belong to $P_u$, then $P_u$ followed by the edge $\{u,v\}$ is a path from $r$ to $v$, so $\theta(v)=\theta(u)\sigma(uv)$. If $v$ belongs to $P_u$, we split $P_u$ into a path $P'$ from $r$ to $v$ and a path $Q$ from $v$ to $u$, so that $\theta(v)=\sigma(P')$ and $\theta(u)=\sigma(P')\sigma(Q)$. Since $Q$ and the single edge $(v,u)$ are two paths from $v$ to $u$, statement~4 implies $\sigma(Q)=\sigma(uv)$, so again $\theta(u)=\theta(v)\sigma(uv)$. In both cases, if we multiply by $\theta(v)$, we obtain $\theta(u)\sigma(uv)\theta(v)=1$, so $G^\theta$ is all-positive.

Finally, let $G$ be disconnected. Every cycle and every path is inside a single connected component. Since we can choose the factions (resp.\ the switching function) independently on each component, $G$ admits balanced factions (resp.\ an all-positive switching) if and only if every component does. Each statement is therefore true for $G$ if and only if it is true for every component, so the result for connected graphs implies the general result.
\end{proof}

Note that the proof of the implication $4\Rightarrow2$ is constructive. It computes the balanced factions of a balanced graph with a single traversal of the network, for example with a breadth-first search from $r$ in which every vertex receives the state of its parent multiplied by the sign of the edge that connects them.

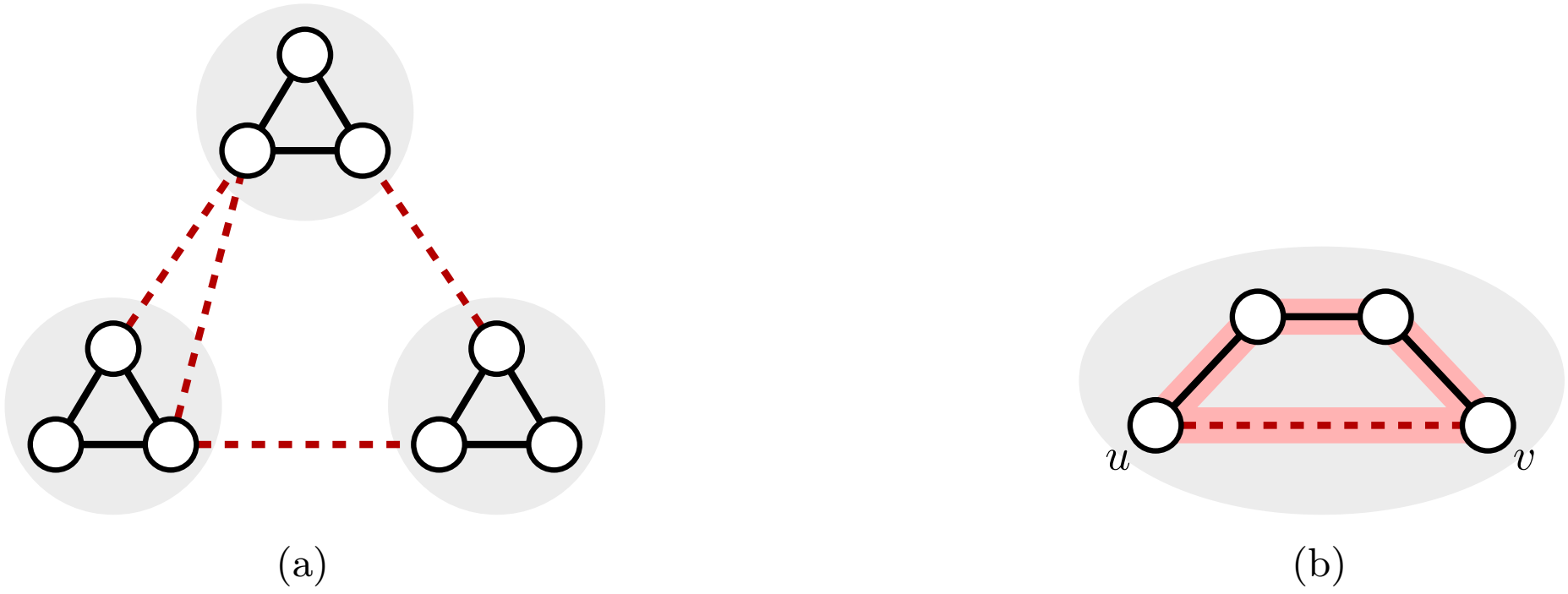
\begin{figure}[t]
\centering
\tikzset{
  vtx/.style={circle, draw=black, line width=1.2pt, fill=white, minimum size=4mm, inner sep=0pt},
  group/.style={fill=gray!15, draw=none},
  halo/.style={red!30, line width=8pt, line cap=round, line join=round},
}
\begin{subfigure}[b]{0.48\textwidth}
\centering
\begin{tikzpicture}
  \foreach \g/\cx/\cy in {A/0/0, B/3/0, C/1.5/2.3} {
    \fill[group] (\cx,\cy) circle (0.85);
    \coordinate (\g1) at (\cx,\cy+0.45);
    \coordinate (\g2) at (\cx-0.45,\cy-0.3);
    \coordinate (\g3) at (\cx+0.45,\cy-0.3);
    \draw[posedge] (\g1) -- (\g2) -- (\g3) -- (\g1);
  }
  \draw[negedge] (A3) -- (B2);
  \draw[negedge] (A1) -- (C2);
  \draw[negedge] (B1) -- (C3);
  \draw[negedge] (A3) -- (C2);
  \foreach \g in {A,B,C} \foreach \i in {1,2,3} \node[vtx] at (\g\i) {};
\end{tikzpicture}
\caption{}
\end{subfigure}
\hfill
\begin{subfigure}[b]{0.48\textwidth}
\centering
\begin{tikzpicture}
  \fill[group] (1.3,0.35) ellipse (1.9 and 1.05);
  \coordinate (u) at (0,0);
  \coordinate (w1) at (0.8,0.85);
  \coordinate (w2) at (1.8,0.85);
  \coordinate (v) at (2.6,0);
  \draw[halo] (u) -- (w1) -- (w2) -- (v) -- cycle;
  \draw[posedge] (u) -- (w1) -- (w2) -- (v);
  \draw[negedge] (u) -- (v);
  \foreach \p in {u,w1,w2,v} \node[vtx] at (\p) {};
  \node[below left=1mm] at (u) {$u$};
  \node[below right=1mm] at (v) {$v$};
\end{tikzpicture}
\caption{}
\end{subfigure}
\caption{The partition used in the proof of Theorem~\ref{thm:davis} of the main text. (a) A weakly balanced graph. The grey discs are the connected components of the subgraph $G^+$ formed by the positive edges. All the negative edges connect different discs. (b) A connected component of $G^+$ with a negative edge $\{u,v\}$ inside it. The path of positive edges from $u$ to $v$ and the edge $\{u,v\}$ form a cycle with exactly one negative edge, which is negative (red halo).}
\label{fig:davis}
\end{figure}

\begin{restated}{Theorem}{thm:davis}
A signed graph is weakly balanced if and only if it does not contain any cycle with exactly one negative edge.
\end{restated}

\begin{proof}
We will first show that a cycle with a single negative edge is an obstruction to weak balance. Let us assume that $G$ is weakly balanced with subsets $V_1,\dots,V_k$ and suppose that $G$ contains a cycle $C$ with exactly one negative edge $\{u,v\}$. If we remove $\{u,v\}$ from $C$, we obtain a path of positive edges from $u$ to $v$. Since each of these edges has both endpoints in the same subset, all the vertices of the path are in the same subset as $u$ and $v$. The negative edge $\{u,v\}$ then connects two vertices of the same subset, against the definition of weak balance.

For the converse, we will use the finest partition compatible with the positive edges. Let us assume that $G$ has no cycle with exactly one negative edge and consider the subgraph $G^+=(V,E^+)$ formed by the set $E^+$ of positive edges. We take as subsets $V_1,\dots,V_k$ the vertex sets of the connected components of $G^+$ (Figure~\ref{fig:davis}(a)), so that every positive edge has its endpoints in the same subset. Let us suppose that a negative edge $\{u,v\}$ has both endpoints in the same subset $V_i$. Since $V_i$ is a connected component of $G^+$, there is a path $P$ of positive edges from $u$ to $v$. This path does not use the negative edge $\{u,v\}$, so $P$ followed by the edge $\{v,u\}$ is a cycle with exactly one negative edge (Figure~\ref{fig:davis}(b)), against the assumption. Hence every negative edge connects different subsets, so $G$ is weakly balanced.
\end{proof}

\begin{restated}{Proposition}{prop:double-cover}
Let $G$ be a connected signed graph and let $\widetilde G$ be its double cover. Then $G$ is balanced if and only if $\widetilde G$ is disconnected, in which case $\widetilde G$ consists of two copies of the underlying graph. If, moreover, the underlying graph of $G$ is not bipartite, then $G$ is antibalanced if and only if $\widetilde G$ is bipartite.
\end{restated}

The first part of this proof will use the correspondence between walks of $G$ and walks of $\widetilde G$. Let us recall that every vertex $u$ of $G$ has two copies $u^+$ and $u^-$ in $\widetilde G$. A positive edge $\{u,v\}$ connects $u^s$ with $v^s$ for $s=\pm1$, and a negative edge connects $u^s$ with $v^{-s}$. In other words, the edge $\{u,v\}$ connects $u^s$ with $v^{s\sigma(uv)}$. Given a walk $W=(u_0,\dots,u_k)$ of $G$ and a sign $s\in\{+1,-1\}$, the \emph{lift} of $W$ from $u_0^s$ is the walk of $\widetilde G$ that starts at $u_0^s$ and crosses, at every step, the copy of the edge $\{u_{i-1},u_i\}$ that starts at the current copy of $u_{i-1}$. By induction on $i$, the lift is at the copy $u_i^{s\,\sigma(u_0,\dots,u_i)}$ after $i$ steps, so it ends at
\begin{equation}\label{eq:lift}
u_k^{\,s\,\sigma(W)} .
\end{equation}
In words, the lift that starts at the copy $+$ ends at the copy $+$ if the walk is positive and at the copy $-$ if it is negative. For example, Figure~\ref{fig:doublecover}(c) of the main text shows how the lift of the negative cycle $1-3-6-4-1$ from $1^+$ ends at $1^-$. Conversely, if we replace every copy $u^{\pm}$ by $u$, every walk of $\widetilde G$ projects onto a walk of $G$ with the same length, so that the walk of $\widetilde G$ is the lift of its projection.

\begin{proof}
We start with the first statement. Let us assume that $G$ is balanced. By Theorem~\ref{thm:harary}, there is a switching function $\theta$ such that $G^\theta$ is all-positive. We assign to every vertex $u^s$ of $\widetilde G$ the label $c(u^s)=s\,\theta(u)\in\{+1,-1\}$. Since an edge of $\widetilde G$ connects $u^s$ with $v^{s\sigma(uv)}$, we have
\[
c\big(v^{s\sigma(uv)}\big)=s\,\sigma(uv)\,\theta(v)=s\,\theta(u)\big(\theta(u)\sigma(uv)\theta(v)\big)=s\,\theta(u)=c(u^s),
\]
where we have used $\theta(u)^2=1$ in the second equality and the positivity of every edge of $G^\theta$ in the third. Hence no edge of $\widetilde G$ connects the sets $\{c=+1\}$ and $\{c=-1\}$. Each of these sets contains exactly one copy of every vertex of $G$. Moreover, every edge of $G$ has one copy inside each set, so each set induces a copy of the underlying graph. This copy is connected because $G$ is connected. Therefore $\widetilde G$ has exactly two connected components, each of them a copy of the underlying graph.

Let us now assume that $G$ is unbalanced. We will connect the two copies of a vertex $r$ with the lift of a negative closed walk through $r$. By Theorem~\ref{thm:harary}, $G$ has a negative cycle $C$. If we fix a path $P$ from $r$ to a vertex of $C$, the closed walk $W_r=PC\bar P$ that follows $P$, then $C$ and finally the reverse of $P$ (Figure~\ref{fig:walks}(b)) has sign $\sigma(P)^2\sigma(C)=-1$. By Eq.~\eqref{eq:lift}, its lift from $r^+$ ends at $r^-$. Now let $u^s$ be any vertex of $\widetilde G$ and let $W$ be a walk of $G$ from $r$ to $u$. By Eq.~\eqref{eq:lift}, the lift of $W$ from $r^{s\sigma(W)}$ ends at $u^{s}$, so $u^s$ is connected to one of the two copies of $r$. Since these copies are connected to each other, $\widetilde G$ is connected.

We now prove the second statement with the same label $c(u^s)=s\,\theta(u)$. For balance, $c$ took the same value at the two endpoints of every edge of $\widetilde G$. For antibalance, we will see that $c$ takes opposite values at the two endpoints of every edge, so that it splits $\widetilde G$ into the two sides of a bipartition.

Let us first assume that $G$ is antibalanced. As the main text explains, there is then a switching function $\theta$ such that $G^\theta$ is all-negative, that is, $\theta(u)\sigma(uv)\theta(v)=-1$ for every edge. An edge of $\widetilde G$ joins $u^s$ with $v^{s\sigma(uv)}$, so
\[
c\big(v^{s\sigma(uv)}\big)=s\,\sigma(uv)\,\theta(v)=s\,\theta(u)\big(\theta(u)\sigma(uv)\theta(v)\big)=-s\,\theta(u)=-c(u^s).
\]
Hence every edge of $\widetilde G$ joins the sets $\{c=+1\}$ and $\{c=-1\}$, so $\widetilde G$ is bipartite.

Conversely, let us assume that $\widetilde G$ is bipartite. We denote by $c(w)\in\{+1,-1\}$ the side of each vertex $w$ of $\widetilde G$, so that $c$ takes opposite values at the two endpoints of every edge. To build $\theta$ from $c$, we first need to show that the two copies of every vertex are on opposite sides. The two copies of an edge $\{u,v\}$ of $G$ connect $u^+$ with $v^{\sigma(uv)}$ and $u^-$ with $v^{-\sigma(uv)}$, so
\begin{equation}\label{eq:sides}
c\big(v^{\sigma(uv)}\big)=-c(u^+),\qquad c\big(v^{-\sigma(uv)}\big)=-c(u^-).
\end{equation}
If we multiply these two identities, we obtain $c(v^+)c(v^-)=c(u^+)c(u^-)$ for each $\{u,v\}$. But $G$ is connected, so any pair of nodes can be joined by concatenating edges, each fulfilling $c(v^+)c(v^-)=c(u^+)c(u^-)$. Therefore, the product $c(u^+)c(u^-)$ must take the same value at every vertex $u$. If this value were $+1$, the two copies of every vertex $u$ would be on the same side of $\widetilde G$, so we could assign $u$ to that side. By the first identity in Eq.~\eqref{eq:sides}, the endpoints of every edge $\{u,v\}$ would then be assigned to opposite sides, so the underlying graph would be bipartite, which is excluded by assumption. Hence $c(u^-)=-c(u^+)$ for every vertex $u$, proving that the two copies of every vertex are on opposite sides. 

We can now finally define $\theta(u)=c(u^+)$. By the first identity in Eq.~\eqref{eq:sides}, we know that $c\big(v^{\sigma(uv)}\big)=-c(u^+)=-\theta(u)$. But at the same time, we have just shown that the two copies of every vertex lie on opposite sides, so $c(v^-)=-c(v^+)=-\theta(v)$. Hence $c\big(v^{\sigma(uv)}\big)$ is equal to $c(v^+)=\theta(v)$ if the edge $\{u,v\}$ is positive and to $c(v^-)=-\theta(v)$ if it is negative, that is, $c\big(v^{\sigma(uv)}\big)=\sigma(uv)\,\theta(v)$ in both cases. Therefore, $\sigma(uv)\theta(v)=-\theta(u)$. If we multiply both sides by $\theta(u)$, we obtain $\theta(u)\sigma(uv)\theta(v)=-1$ for every edge, so $G^\theta$ is all-negative and $G$ is antibalanced.
\end{proof}

\begin{restated}{Proposition}{prop:Kf}
For any signed graph $G$, $K_f(G)$ is switching-invariant. Moreover, if $\operatorname{tr}f(|A|)>0$, then $-1\le K_f(G)\le1$, and if $\omega_k>0$ for every $k\ge0$, then $K_f(G)=1$ if and only if $G$ is balanced.
\end{restated}

Let us recall that $f(x)=\sum_{k=0}^\infty\omega_kx^k$ with $\omega_k\ge0$ and that $K_f(G)=\operatorname{tr}f(A)/\operatorname{tr}f(|A|)$. As in the main text, we will assume that the weights decay fast enough for the series $\operatorname{tr}f(|A|)=\sum_k\omega_k\operatorname{tr}|A|^k$ to converge. Since $|\operatorname{tr}A^k|\le\operatorname{tr}|A|^k$ (see Eq.~\eqref{eq:Kf-difference} below), the series $\operatorname{tr}f(A)$ then converges absolutely.

\begin{proof}
To prove switching invariance, we recall that $A(G^\theta)=\Theta A\Theta$, where $\Theta=\operatorname{diag}(\theta)$ satisfies $\Theta^2=I$. Since $(\Theta A\Theta)^k=\Theta A\Theta\,\Theta A\Theta\cdots\Theta A\Theta=\Theta A^k\Theta$ for every $k$, we have $f(\Theta A\Theta)=\Theta f(A)\Theta$. By the cyclic property of the trace, $\operatorname{tr}\big(\Theta f(A)\Theta\big)=\operatorname{tr}\big(f(A)\Theta^2\big)=\operatorname{tr}f(A)$. Switching does not change $|A|$ either, because it only changes signs, so $K_f(G^\theta)=K_f(G)$.

We now look into the bounds. The idea is that the numerator of $K_f$ counts the closed walks with their signs, whereas the denominator counts them without signs. To make this idea precise, we will first write $\operatorname{tr}A^k$ and $\operatorname{tr}|A|^k$ in terms of closed walks. By Theorem~\ref{thm:walks}, $\operatorname{tr}A^k=\sum_u\big(w^+_{uu}(k)-w^-_{uu}(k)\big)$. If we apply the same theorem to the all-positive graph with adjacency matrix $|A|$, in which every walk is positive, we obtain $\operatorname{tr}|A|^k=\sum_u\big(w^+_{uu}(k)+w^-_{uu}(k)\big)$, where $w^\pm_{uu}(k)$ still refer to the signs in $G$. If we subtract and add these two expressions, we obtain
\[
\operatorname{tr}|A|^k-\operatorname{tr}A^k=2\sum_{u\in V}w^-_{uu}(k),
\qquad
\operatorname{tr}|A|^k+\operatorname{tr}A^k=2\sum_{u\in V}w^+_{uu}(k).
\]
We now combine all the lengths. By linearity of the trace, $\operatorname{tr}f(A)=\sum_{k=0}^\infty\omega_k\operatorname{tr}A^k$ and $\operatorname{tr}f(|A|)=\sum_{k=0}^\infty\omega_k\operatorname{tr}|A|^k$. Hence, if we multiply the two identities above by $\omega_k$ and add up over $k$, we obtain
\begin{equation}\label{eq:Kf-difference}
\operatorname{tr}f(|A|)-\operatorname{tr}f(A)=2\sum_{k=0}^\infty\omega_k\sum_{u\in V}w^-_{uu}(k),
\qquad
\operatorname{tr}f(|A|)+\operatorname{tr}f(A)=2\sum_{k=0}^\infty\omega_k\sum_{u\in V}w^+_{uu}(k).
\end{equation}
Both right-hand sides are nonnegative, because both the weights $\omega_k$ and the numbers of walks $w^\pm_{uu}(k)$ are nonnegative. The first identity therefore gives $\operatorname{tr}f(A)\le\operatorname{tr}f(|A|)$, whereas the second gives $-\operatorname{tr}f(|A|)\le\operatorname{tr}f(A)$. If we divide these two inequalities by $\operatorname{tr}f(|A|)>0$, we obtain $-1\le K_f(G)\le1$.

Finally, for the last statement, let us assume that $\omega_k>0$ for every $k$. Since $\operatorname{tr}f(|A|)\ge\omega_0\operatorname{tr}I=\omega_0 n>0$, the index $K_f(G)$ is well defined. By the first identity in Eq.~\eqref{eq:Kf-difference}, $K_f(G)=1$ if and only if the sum $\sum_k\omega_k\sum_uw^-_{uu}(k)$ vanishes. Because all the terms of this sum are nonnegative and all the weights are positive, the sum vanishes if and only if $w^-_{uu}(k)=0$ for every $u$ and every $k$, that is, if and only if every closed walk of $G$ is positive. By Lemma~\ref{lem:closed-walks} and Theorem~\ref{thm:harary}, this condition is equivalent to balance.
\end{proof}

\begin{restated}{Proposition}{prop:frustequiv}
For any signed graph $G$, the following quantities are equal.
\begin{enumerate}
\item The minimum number of edge deletions that produce a balanced graph.
\item The minimum number of edge sign flips that produce a balanced graph.
\item The minimum number of frustrated edges over all bipartitions $V=V_1\cup V_2$, where one of the two subsets may be empty.
\item The minimum, over all switchings, of the number of negative edges in the switched graph,
\[
\ell(G)=\min_\theta\big|\{e=\{u,v\}\in E:\ \theta(u)\sigma(uv)\theta(v)=-1\}\big| .
\]
\end{enumerate}
\end{restated}

We will denote these four quantities by $\ell_1,\ell_2,\ell_3,\ell_4$, so that $\ell_1=\ell(G)$ by definition. Let us recall that an edge $\{u,v\}$ is frustrated with respect to a bipartition $(V_1,V_2)$ if it is positive and connects $V_1$ with $V_2$, or if it is negative and has both endpoints in the same subset.

\begin{proof}
We will relate the four minimizations using two observations. On the one hand, a bipartition determines a set of edges whose deletion or sign flip produces a balanced graph, namely the edges that it frustrates. On the other hand, after a set of deletions or flips produces a balanced graph, the balanced factions of the new graph form a bipartition that frustrates only the modified edges.

\emph{Equality $\ell_3=\ell_4$.} Each bipartition $(V_1,V_2)$ corresponds to the switching function $\theta$ with $\theta(u)=+1$ on $V_1$ and $\theta(u)=-1$ on $V_2$. Conversely, every switching function arises in this way. Since an edge is frustrated for $(V_1,V_2)$ if and only if $\theta(u)\sigma(uv)\theta(v)=-1$, that is, if and only if it is negative in $G^\theta$, the two minimizations run over the same objects and minimize the same number.

\emph{Equality $\ell_1=\ell_3$.} Let $(V_1,V_2)$ be any bipartition and let $F$ be the set of edges that it frustrates. In the graph $G-F$, every positive edge is inside a subset and every negative edge connects the two subsets. Hence $V_1,V_2$ are balanced factions of $G-F$, so $F$ is a frustration set. If we choose a bipartition with $\ell_3$ frustrated edges, we obtain $\ell_1\le\ell_3$. Conversely, given a frustration set $F$ with $|F|=\ell_1$, we choose balanced factions $V_1,V_2$ of the balanced graph $G-F$. Every edge outside $F$ belongs to $G-F$ and is therefore not frustrated for $(V_1,V_2)$, so the frustrated edges of $(V_1,V_2)$ are in $F$ and $\ell_3\le|F|=\ell_1$.

\emph{Equality $\ell_2=\ell_3$.} If we flip the signs of the $\ell_3$ edges frustrated by an optimal bipartition, each of them becomes non-frustrated for the same bipartition. Since this bipartition frustrates no edge of the new graph, the new graph is balanced, so $\ell_2\le\ell_3$. Conversely, let $F'$ be a set of $\ell_2$ edges whose sign flip produces a balanced graph $G'$ with balanced factions $(V_1,V_2)$. The edges outside $F'$ have the same sign in $G$ and in $G'$, so they are not frustrated for $(V_1,V_2)$ in $G$ either. Hence the frustrated edges of $(V_1,V_2)$ in $G$ are in $F'$, and $\ell_3\le\ell_2$.
\end{proof}

\begin{restated}{Proposition}{prop:laplacian-kernel}
For every signed graph $G$, $\dim\ker(L)$ is equal to the number of balanced connected components of $G$. In particular, a connected signed graph is balanced if and only if its signed Laplacian is singular, and its signed Laplacian is positive definite otherwise.
\end{restated}

\begin{proof}
We will first show that the kernel consists of the states that satisfy every relation. For every $x\in\mathbb{R}^n$, the factorization $L=BB^{T}$ gives $x^{T}Lx=\|B^{T}x\|^2\ge0$. If $Lx=0$, then $x^{T}Lx=0$ and hence $B^{T}x=0$, whereas $B^{T}x=0$ implies $Lx=B(B^{T}x)=0$. Since $(B^{T}x)_e=x_u-\sigma(uv)x_v$ for an edge $e$ oriented from $u$ to $v$, we obtain
\[
\ker L=\ker B^{T}=\{x\in\mathbb{R}^n:\ x_u=\sigma(uv)x_v\ \text{for every edge }\{u,v\}\}.
\]

We will now show that a vector of the kernel vanishes on the unbalanced components. Let $x\in\ker L$ and let $C$ be a connected component of $G$. Since $|x_u|=|\sigma(uv)x_v|=|x_v|$ along every edge and every two vertices of $C$ are connected by a path, $|x|$ takes a constant value $c\ge0$ on $C$. If $c>0$, the function $\theta(u)=x_u/c$ defined on $C$ takes the values $\pm1$ and satisfies $\theta(u)=\sigma(uv)\theta(v)$, that is, $\theta(u)\sigma(uv)\theta(v)=+1$, for every edge of $C$. By Theorem~\ref{thm:harary}, such a function exists only if $C$ is balanced, so $c=0$ on every unbalanced component.

To prove that each balanced component contributes one dimension to $\ker L$, let $C$ be a balanced component. By Theorem~\ref{thm:harary}, there is a switching function $\theta_C$ on $C$ with $\theta_C(u)\sigma(uv)\theta_C(v)=+1$ for every edge of $C$. If we extend $\theta_C$ by zero outside $C$, we obtain a vector of $\ker L$ that we will denote with the same symbol. Now let $x\in\ker L$. For every edge $\{u,v\}$ of $C$,
\[
x_u\theta_C(u)=\sigma(uv)\,x_v\,\theta_C(u)=x_v\,\theta_C(v).
\]
In the first equality, we have used that $x\in\ker L$. In the second one, we have used that $\sigma(uv)\theta_C(u)=\theta_C(v)$. Since $C$ is connected, $x_u\theta_C(u)$ takes the same value $a_C$ at every vertex of $C$, so the restriction of $x$ to $C$ is equal to $a_C\,\theta_C$.

By the last two steps, every $x\in\ker L$ is a linear combination of the vectors $\theta_C$, one per balanced component. Since these vectors belong to $\ker L$ and have disjoint supports, they are linearly independent and form a basis of $\ker L$, so $\dim\ker L$ is the number of balanced components. If $G$ is connected, $\dim\ker L$ is equal to one if $G$ is balanced and to zero otherwise. In the latter case, all the eigenvalues of the positive semidefinite matrix $L$ are positive, so $L$ is positive definite.
\end{proof}

\begin{restated}{Theorem}{thm:signed-rw}
Let $G=(V,E,\sigma)$ be a connected signed graph whose underlying graph is not bipartite, and consider a walker that starts at the vertex $u_0$ with polarity $+1$. Let $x(t)$ be its polarization.
\begin{enumerate}
\item If $G$ is balanced, then $x_u(t)$ converges to $d_u/2m$ if $u$ belongs to the faction of $u_0$, and to $-d_u/2m$ otherwise.
\item If $G$ is antibalanced, then $|x_u(t)|$ converges to $d_u/2m$ and, for large $t$, the sign of $x_u(t)$ flips at every step.
\item If $G$ is neither balanced nor antibalanced, then $x(t)$ converges to $0$.
\end{enumerate}
\end{restated}

As explained in the main text, the signed walker on $G$ is an unsigned walker on the double cover $\widetilde G$ that starts at $u_0^+$. Its polarization is $x_u(t)=p^+_u(t)-p^-_u(t)$, where $p^\pm_u(t)$ is the probability that the unsigned walker is at $u^\pm$ after $t$ steps. We will use two classical facts about unsigned random walks on a connected graph $H$ with $m_H$ edges~\cite{masuda_random_2017}.
\begin{itemize}
\item If $H$ is not bipartite, the probability of finding the walker at a vertex $w$ tends to $d_w/2m_H$, whatever the starting vertex.
\item If $H$ is bipartite, the walker changes side at every step. The probability of finding it at $w$ is zero at the steps at which the walker is on the other side, whereas it tends to $d_w/m_H$ for the steps at which the walker is on the side of $w$. The factor $2$ with respect to the non-bipartite case appears because the walker is on the side of $w$ only every other step.
\end{itemize}
We also note that $G$ cannot be both balanced and antibalanced, since its underlying graph is not bipartite. Indeed, if $G^\theta$ were all-positive and $G^{\theta'}$ all-negative for two switching functions $\theta$ and $\theta'$, every edge would satisfy $\theta(u)\sigma(uv)\theta(v)=+1$ and $\theta'(u)\sigma(uv)\theta'(v)=-1$. If we multiplied these two identities, we would obtain $\theta(u)\theta'(u)\,\theta(v)\theta'(v)=-1$. The function $u\mapsto\theta(u)\theta'(u)$ would then take opposite values at the endpoints of every edge, so the underlying graph would be bipartite.

\begin{proof}
By Proposition~\ref{prop:double-cover}, the double cover has three possible structures, each of them corresponding to one case of the theorem.

We start with statement~1. Let $\theta$ be a switching function such that $G^\theta$ is all-positive. In the proof of Proposition~\ref{prop:double-cover}, we saw that the two components of $\widetilde G$ are the sets $\{u^s:\ s\,\theta(u)=+1\}$ and $\{u^s:\ s\,\theta(u)=-1\}$, each of them a copy of the underlying graph with $m$ edges. The walker stays in the component of $u_0^+$, formed by the vertices $u^s$ with $s\,\theta(u)=\theta(u_0)$, that is, with $s=\theta(u)\theta(u_0)$. Since the underlying graph is not bipartite, the probability of finding the walker at $u^{\theta(u)\theta(u_0)}$ tends to $d_u/2m$, whereas the probability of finding it at the other copy of $u$ is zero at every step. Hence $x_u(t)\to\theta(u)\theta(u_0)\,d_u/2m$. This limit is $d_u/2m$ if $u$ belongs to the faction of $u_0$ (where $\theta(u)=\theta(u_0)$) and $-d_u/2m$ otherwise.

Let us now consider statement~2. In this case, $G$ is unbalanced because it cannot be both balanced and antibalanced. By Proposition~\ref{prop:double-cover}, $\widetilde G$ is then connected and bipartite. Moreover, in the proof of Proposition~\ref{prop:double-cover}, we saw that $u^+$ and $u^-$ are on opposite sides of $\widetilde G$ for every vertex $u$, as we can also see in Figure~\ref{fig:doublecover}(b) of the main text. Since the walker changes side at every step, it can only be at $u^+$ at the steps of one parity and only at $u^-$ at the steps of the other parity. Hence $x_u(t)$ is equal to $p^+_u(t)$ at the steps of the first parity and to $-p^-_u(t)$ at the steps of the second. As $\widetilde G$ has $2m$ edges and every copy $u^s$ has degree $d_u$, both $p^+_u(t)$ and $p^-_u(t)$ tend to $d_u/2m$ if we consider only the steps of their respective parities. We conclude that $|x_u(t)|\to d_u/2m$ and that the sign of $x_u(t)$ changes at every step for large $t$.

Finally, in statement~3, $G$ is neither balanced nor antibalanced. Then Proposition~\ref{prop:double-cover} shows that $\widetilde G$ is connected and not bipartite. Since it has $2m$ edges, the probabilities of finding the walker at $u^+$ and at $u^-$ both tend to $d_u/4m$, so $x_u(t)\to0$.
\end{proof}

\begin{restated}{Proposition}{prop:kuramoto}
Let $G=(V,E,\sigma)$ be a signed graph with signed Laplacian $L$, and consider the signed Kuramoto model $\dot\varphi_u=\omega_u+K\sum_vA_{uv}\sin(\varphi_v-\varphi_u)$ with any natural frequencies $\omega_u$ and any coupling strength $K>0$.
\begin{enumerate}
\item If all the natural frequencies are equal, the energy never increases with time.
\item If $G$ is balanced, adding $\pi$ to the phases of the vertices of one faction transforms the model into the Kuramoto model on the underlying unsigned graph.
\item The minimum energy satisfies $\dfrac{n\lambda_1}{2}\le\displaystyle\min_{|z_u|=1}H(z)\le2\ell(G)$.
\end{enumerate}
\end{restated}

As in the main text, we write the state of each oscillator as the complex number $z_u=e^{i\varphi_u}$ and collect these numbers in the vector $z\in\mathbb{C}^n$, whose conjugate transpose we denote by $z^{*}$. The energy is $H(z)=\frac12z^{*}Lz$.

\begin{proof}
All three statements use two expressions for the energy, one with the signed Laplacian and one edge by edge. We will first derive the edge-by-edge expression and use it to write the dynamics as a gradient descent of the energy.

Since $L=BB^{T}$,
\[
H(z)=\frac12z^{*}Lz=\frac12\|B^{T}z\|^2=\frac12\sum_{\{u,v\}\in E}|z_u-\sigma(uv)z_v|^2 .
\]
Because $|z_u|=|z_v|=1$ and $z_u^{*}z_v=e^{i(\varphi_v-\varphi_u)}$, each term expands as $|z_u|^2+|z_v|^2-2\sigma(uv)\,\mathrm{Re}(z_u^{*}z_v)=2-2\sigma(uv)\cos(\varphi_u-\varphi_v)$. Hence
\begin{equation}\label{eq:H-edges}
H(z)=\sum_{\{u,v\}\in E}\big(1-\sigma(uv)\cos(\varphi_u-\varphi_v)\big).
\end{equation}
The phase $\varphi_u$ appears in this sum only through the edges incident to $u$, for which $\sigma(uv)=A_{uv}$. Therefore
\begin{equation}\label{eq:dH}
\frac{\partial H}{\partial\varphi_u}=\sum_v A_{uv}\sin(\varphi_u-\varphi_v)=-\sum_v A_{uv}\sin(\varphi_v-\varphi_u).
\end{equation}
Since the right-hand side is, up to the factor $-K$, the coupling term of Eq.~(\ref{eq:kuramoto}) of the main text, the dynamics can be written as
\begin{equation}\label{eq:gradient-form}
\dot\varphi_u=\omega_u-K\,\frac{\partial H}{\partial\varphi_u}.
\end{equation}
In other words, each oscillator moves down the gradient of the energy while it rotates with its natural frequency. To express the same derivative with the Laplacian, we use $L=D-A$ to write $(Lz)_u=d_uz_u-\sum_vA_{uv}z_v$. Since $z_u^{*}z_u=1$, $d_u$ is real and $\mathrm{Im}(z_u^{*}z_v)=\sin(\varphi_v-\varphi_u)$, we obtain
\[
\mathrm{Im}\big(z_u^{*}(Lz)_u\big)=-\sum_vA_{uv}\sin(\varphi_v-\varphi_u)=\frac{\partial H}{\partial\varphi_u},
\]
which, together with Eq.~\eqref{eq:gradient-form}, proves Eq.~(\ref{eq:kuramoto_complex}) of the main text.

We can now prove statement~1, in which $\omega_u=\omega$ for every vertex $u$. By the chain rule and Eq.~\eqref{eq:gradient-form},
\[
\frac{dH}{dt}=\sum_u\frac{\partial H}{\partial\varphi_u}\,\dot\varphi_u=\omega\sum_u\frac{\partial H}{\partial\varphi_u}-K\sum_u\Big(\frac{\partial H}{\partial\varphi_u}\Big)^2 .
\]
The first sum vanishes because $H$ depends only on the differences between phases. Indeed, $H$ does not change if we add the same constant $c$ to every phase, so that $0=\frac{d}{dc}H(\varphi+c\vec 1)\big|_{c=0}=\sum_u\partial H/\partial\varphi_u$. Therefore $dH/dt=-K\sum_u(\partial H/\partial\varphi_u)^2\le0$, so the energy never increases.

Statement~2 is the switching argument of Theorem~\ref{thm:harary} applied to phases, since adding $\pi$ to a phase reverses the state $e^{i\varphi_u}$ in the same way as switching reverses the state $\theta(u)$. Let $G$ be balanced with balanced factions $V_1$ and $V_2$ (Definition~\ref{def:balance}). We define the new phases $\tilde\varphi_u=\varphi_u$ for $u\in V_1$ and $\tilde\varphi_u=\varphi_u+\pi$ for $u\in V_2$. These phases satisfy $\dot{\tilde\varphi}_u=\dot\varphi_u$ because the shift does not depend on time. If the endpoints of an edge $\{u,v\}$ belong to the same faction, the edge is positive and $\tilde\varphi_v-\tilde\varphi_u=\varphi_v-\varphi_u$, so
\[
A_{uv}\sin(\varphi_v-\varphi_u)=\sin(\tilde\varphi_v-\tilde\varphi_u)=|A_{uv}|\sin(\tilde\varphi_v-\tilde\varphi_u).
\]
If they belong to different factions, the edge is negative and $\tilde\varphi_v-\tilde\varphi_u=\varphi_v-\varphi_u\pm\pi$. Since $\sin(\alpha\pm\pi)=-\sin\alpha$ for every angle $\alpha$, we obtain again
\[
A_{uv}\sin(\varphi_v-\varphi_u)=-\sin(\varphi_v-\varphi_u)=\sin(\tilde\varphi_v-\tilde\varphi_u)=|A_{uv}|\sin(\tilde\varphi_v-\tilde\varphi_u).
\]
If we substitute these identities into Eq.~(\ref{eq:kuramoto}) of the main text, we obtain
\[
\dot{\tilde\varphi}_u=\omega_u+K\sum_v|A_{uv}|\sin(\tilde\varphi_v-\tilde\varphi_u),
\]
which is the Kuramoto model on the underlying unsigned graph for any values of $\omega_u$ and $K$.

To prove the upper bound of statement~3, we will compare the minimum energy with the minimum over the states whose phases are all equal to $0$ or $\pi$. Such a state defines a switching function $\theta(u)=\cos\varphi_u\in\{+1,-1\}$. Since the sines of these phases vanish, $\cos(\varphi_u-\varphi_v)=\cos\varphi_u\cos\varphi_v+\sin\varphi_u\sin\varphi_v=\theta(u)\theta(v)$, so Eq.~\eqref{eq:H-edges} shows that each edge contributes $1-\theta(u)\sigma(uv)\theta(v)$ to $H$. This contribution is equal to $0$ if the edge is not frustrated with respect to $\theta$ and to $2$ if it is frustrated, so the energy of the state is twice its number of frustrated edges. By formulation~4 of Proposition~\ref{prop:frustequiv}, the minimum of this number over all switching functions is $\ell(G)$. The minimum energy over these restricted states is therefore $2\ell(G)$. Since the minimum over all states can only be smaller, it is at most $2\ell(G)$.

For the lower bound, we will relax the constraint $|z_u|=1$ to a constraint on the norm of $z$, as in the spectral bound on the frustration index of Eq.~(\ref{eq:frustration-bound}) of the main text. The Rayleigh--Ritz theorem for the Hermitian matrix $L$ states that $z^{*}Lz\ge\lambda_1\|z\|^2$ for every $z\in\mathbb{C}^n$, where $\lambda_1$ is the smallest eigenvalue of $L$. Since $|z_u|=1$ for every $u$, we have $\|z\|^2=n$ and therefore $H(z)=\frac12z^{*}Lz\ge n\lambda_1/2$ for every state. If we combine the two bounds, we obtain
\[
\frac{n\lambda_1}{2}\;\le\;\min_{|z_u|=1}H(z)\;\le\;2\ell(G). \qedhere
\]
\end{proof}

\section{Bounds and estimation of the frustration index}
\label{sec:estimating}

Since computing $\ell(G)$ is NP-hard~\cite{barahona_computational_1982}, exact algorithms are only practical for networks of moderate size, using integer programming solvers~\cite{aref_balance_2019}. For large networks, we will instead compute an upper and a lower bound on $\ell(G)$ with fast heuristics. If the two bounds are close, they will determine $\ell(G)$ up to a small uncertainty. 

\subsection{General bounds}

\begin{proposition}\label{prop:frustration-bounds}
Let $E^-$ be the set of negative edges of $G$. Let $r$ be the maximum number of pairwise edge-disjoint negative cycles of $G$. Then
\[
r\le\ell(G)\le\min\Big\{|E^-|,\Big\lfloor\frac m2\Big\rfloor\Big\}.
\]
\end{proposition}

\begin{proof}
We start with the lower bound. A frustration set contains at least one edge of every negative cycle, since otherwise this cycle would still be present after the deletion and, by Theorem~\ref{thm:harary}, the resulting graph would be unbalanced. If $C_1,\dots,C_r$ are pairwise edge-disjoint negative cycles, the edges that a frustration set contains in each of them are all different, so every frustration set has at least $r$ edges.

For the upper bound $|E^-|$, it is enough to note that the deletion of all the negative edges produces an all-positive graph. Since this graph is balanced, $E^-$ is a frustration set.

To prove the upper bound $\lfloor m/2\rfloor$, we will use formulation~4 of Proposition~\ref{prop:frustequiv} with a random switching function. Let us choose the values $\theta(u)$ independently and uniformly in $\{+1,-1\}$. For every edge $\{u,v\}$, the product $\theta(u)\theta(v)$ is equal to $+1$ or $-1$ with probability $1/2$ each, so the edge is negative in $G^\theta$ with probability $1/2$ whatever its original sign. By linearity of expectation, the expected number of negative edges in $G^\theta$ is $m/2$. A random variable takes, for at least one outcome, a value no larger than its expectation, so there is a switching function $\theta$ for which $G^\theta$ has at most $m/2$ negative edges. Hence $\ell(G)\le m/2$, and since $\ell(G)$ is an integer, $\ell(G)\le\lfloor m/2\rfloor$.
\end{proof}

These bounds can be improved considerably; see, for instance, \cite{akiyama_balancing_1981,iacono2010determining}.

\subsection{Exact computation}

For networks of moderate size, we can compute $\ell(G)$ exactly with integer linear programming~\cite{aref_balance_2019,aref_modeling_2020}. To do so, we assign to each vertex $u$ a binary variable $x_u\in\{0,1\}$ that indicates its subset in a bipartition. We also assign to each edge $e$ a binary variable $f_e\in\{0,1\}$ that indicates whether $e$ is frustrated. The frustration index is the optimal value of
\begin{equation}\label{eq:ilp}
\begin{aligned}
\min\ & \sum_{e\in E}f_e\\
\text{subject to}\ & f_e\ge x_u-x_v,\quad f_e\ge x_v-x_u && \text{for every positive edge } e=\{u,v\},\\
& f_e\ge x_u+x_v-1,\quad f_e\ge 1-x_u-x_v && \text{for every negative edge } e=\{u,v\},\\
& x_u,f_e\in\{0,1\}.
\end{aligned}
\end{equation}
To see why, we note that the first two constraints force $f_e\ge|x_u-x_v|$ for every positive edge, that is, $f_e=1$ if $x_u\ne x_v$ and $f_e\ge0$ otherwise. This encodes the fact that a positive edge is frustrated if and only if its endpoints are in different states, $x_u\neq x_v$. In contrast, the third constraint forces $f_e\ge1$ when $x_u=x_v=1$ and the fourth constraint does the same when $x_u=x_v=0$, and both reduce to $f_e\ge0$ when $x_u\ne x_v$. This encapsulates that a negative edge is frustrated if and only if $x_u=x_v$. So, after finding the optimum, each $f_e$ has taken its smallest feasible value and $f_e=1$ exactly on the frustrated edges. Hence Eq.~\eqref{eq:ilp} minimizes the number of frustrated edges over all bipartitions, which is equal to $\ell(G)$ by Proposition~\ref{prop:frustequiv}. This program has $n+m$ variables and $2m$ constraints. Although integer programming solvers reduce the search with relaxations and branching, the computational cost can still grow exponentially with the size of the network.

The weak frustration index $\ell_w(G)$ admits a similar formulation, but with a partition into any number of subsets instead of a bipartition. $\ell_w(G)$ is the minimum, over all partitions of the vertices, of the number of positive edges between different subsets plus the number of negative edges within a subset. To model this as an optimization problem, we assign to each pair of distinct vertices $u,v$ a binary variable $y_{uv}=y_{vu}\in\{0,1\}$ that indicates whether $u$ and $v$ belong to the same subset. These variables describe a partition if and only if the relation ``belong to the same subset'' is transitive, that is, if and only if $y_{uv}+y_{vw}-y_{uw}\le1$ for all distinct $u,v,w$. This constraint forbids the situation $y_{uv}=y_{vw}=1$ and $y_{uw}=0$, in which $u$ is with $v$ and $v$ is with $w$ but $u$ is not with $w$. A positive edge $\{u,v\}$ is frustrated if $y_{uv}=0$ and a negative edge if $y_{uv}=1$, so we can express the weak frustration index as
\[
\ell_w(G)=\min\Big\{\sum_{\{u,v\}\in E^+}(1-y_{uv})+\sum_{\{u,v\}\in E^-}y_{uv}\ :\ y\ \text{binary and transitive}\Big\},
\]
where $E^+$ and $E^-$ are the sets of positive and negative edges, respectively. This problem for complete networks is known as correlation clustering~\cite{bansal_correlation_2004}. It has $n(n-1)/2$ variables and of the order of $n^3$ constraints, so its cost grows rapidly with the size of the network~\cite{aref_balance_2019,aref_modeling_2020}.

\subsection{Heuristics for large networks}

Here, we will describe heuristic algorithms that compute an upper and a lower bound on the frustration index. These algorithms do not guarantee tight bounds, but in practice the two bounds are often close, so together they give a good estimate of $\ell(G)$ without the computational cost of an exact minimization.

For the upper bound, one uses formulation~4 of Proposition~\ref{prop:frustequiv}. By this formulation, the number of negative edges of $G^\theta$ is an upper bound on $\ell(G)$ for every switching function $\theta$, and the best switching function gives exactly $\ell(G)$. A switching function chosen at random will typically give a poor bound, so one improves it step by step with a local search. The basic step is to switch a single vertex $w$. This operation changes the sign of every edge incident to $w$ and leaves the other edges unchanged. As a result, when $w$ has more negative than positive incident edges in $G^\theta$, switching $w$ decreases the number of negative edges. The local search algorithm repeats this step until every vertex has at least as many positive as negative incident edges. Since every step decreases the number of negative edges by at least one, the local search stops after at most $m$ steps. At that point, no single switch can decrease the number of negative edges further, so the algorithm has reached a local minimum, although not necessarily the global one. For this reason, in practice one runs the local search from several random initial switching functions and keeps the smallest number of negative edges found~\cite{iacono2010determining,facchetti_computing_2011}.

For the lower bound, one uses Proposition~\ref{prop:frustration-bounds}. By this result, any family of $r$ pairwise edge-disjoint negative cycles implies that $\ell(G)\ge r$. To find these cycles, one possibility is a greedy strategy in which one finds a short negative cycle, deletes its edges from the graph and repeats the process until no negative cycle is left~\cite{iacono2010determining}. The deletions guarantee that the collected cycles are pairwise edge-disjoint. Short cycles are preferable because each of them uses up few edges, which leaves more edges available for the remaining cycles.

Neither heuristic computes $\ell(G)$ by itself, but together they bound it between two numbers that are cheap to obtain. The quality of the result is measured by the gap between the two bounds. For the large biological networks studied in~\cite{iacono2010determining}, this gap was small enough to determine $\ell(G)$ with little uncertainty.

\section{The signed Cheeger inequality}
\label{sec:cheeger}

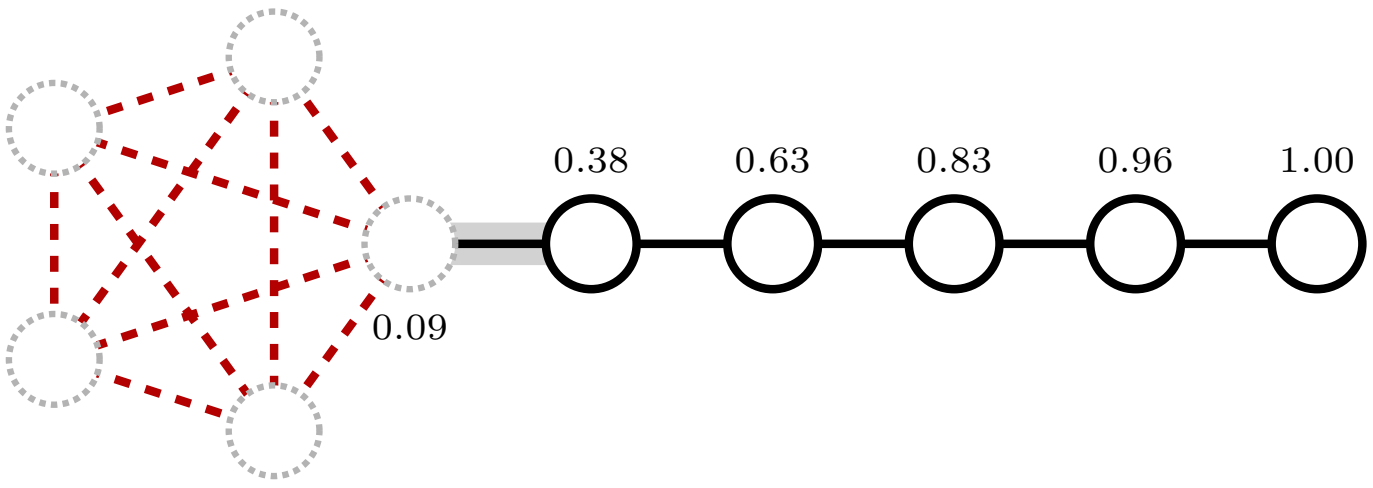
\begin{figure}[t]
\centering
\tikzset{
  boundary/.style={gray!35, line width=8pt, line cap=round},
  outnode/.style={circle, draw=gray!60, line width=1.2pt, densely dotted, fill=white, minimum size=6mm, inner sep=0pt},
}
\begin{tikzpicture}
  \draw[boundary] (1.3,0) -- (2.5,0);
  \draw[negedge] (1.3,0) -- (0.402,1.236);
  \draw[negedge] (1.3,0) -- (-1.052,0.764);
  \draw[negedge] (1.3,0) -- (-1.052,-0.764);
  \draw[negedge] (1.3,0) -- (0.402,-1.236);
  \draw[negedge] (0.402,1.236) -- (-1.052,0.764);
  \draw[negedge] (0.402,1.236) -- (-1.052,-0.764);
  \draw[negedge] (0.402,1.236) -- (0.402,-1.236);
  \draw[negedge] (-1.052,0.764) -- (-1.052,-0.764);
  \draw[negedge] (-1.052,0.764) -- (0.402,-1.236);
  \draw[negedge] (-1.052,-0.764) -- (0.402,-1.236);
  \draw[posedge] (1.3,0) -- (2.5,0);
  \draw[posedge] (2.5,0) -- (3.7,0);
  \draw[posedge] (3.7,0) -- (4.9,0);
  \draw[posedge] (4.9,0) -- (6.1,0);
  \draw[posedge] (6.1,0) -- (7.3,0);
  \node[outnode] at (1.3,0) {};
  \node[outnode] at (0.402,1.236) {};
  \node[outnode] at (-1.052,0.764) {};
  \node[outnode] at (-1.052,-0.764) {};
  \node[outnode] at (0.402,-1.236) {};
  \node[font=\scriptsize] at (1.3,-0.55) {$0.09$};
  \node[posnode, minimum size=6mm] at (2.5,0) {};
  \node[font=\scriptsize, above=3.5mm] at (2.5,0) {$0.38$};
  \node[posnode, minimum size=6mm] at (3.7,0) {};
  \node[font=\scriptsize, above=3.5mm] at (3.7,0) {$0.63$};
  \node[posnode, minimum size=6mm] at (4.9,0) {};
  \node[font=\scriptsize, above=3.5mm] at (4.9,0) {$0.83$};
  \node[posnode, minimum size=6mm] at (6.1,0) {};
  \node[font=\scriptsize, above=3.5mm] at (6.1,0) {$0.96$};
  \node[posnode, minimum size=6mm] at (7.3,0) {};
  \node[font=\scriptsize, above=3.5mm] at (7.3,0) {$1.00$};
\end{tikzpicture}
\caption{An all-negative complete graph on five vertices (dotted borders) with an all-positive path of five vertices attached (solid borders). The vertices of the path form the set $V_1$ of a partial bipartition with $V_2=\emptyset$. The grey halo marks the only boundary edge of this partial bipartition. The numbers are the entries of the eigenvector of the smallest eigenvalue $\mu_1$ of $L_{\mathrm{rw}}$, scaled so that its largest entry is $1$. The four vertices of the complete graph have the entry $-0.01$, which is not shown.}
\label{fig:cheeger}
\end{figure}

In Section~\ref{sec:smooth-states} of the main text, we saw that $\lambda_1\le4\ell(G)/n$, where $\lambda_1$ is the smallest eigenvalue of $L$. In other words, a network with few frustrated edges has a small $\lambda_1$. Unfortunately, the reverse implication is false, i.e. a small $\lambda_1$ does not imply a small frustration index. To see this, consider the graph in Figure~\ref{fig:cheeger}, where we attach an all-positive path of five vertices to an all-negative complete graph on five vertices. Any bipartition of the five vertices of the complete graph leaves at least four edges inside the subsets, so $\ell(G)=4$. However, a state that is close to zero on the complete graph and grows slowly along the path violates the relations imposed by the graph only slightly. The energy of this state is therefore small, so $\lambda_1\approx0.07$ is small even though the frustration index is large. A small eigenvalue only guarantees that some part of the network (here, the path) is close to balance and weakly connected to the rest. This was formulated in a rigorous way by Atay and Liu by introducing the \textit{signed Cheeger inequality}~\cite{atay_cheeger_2020}.

\subsection{The signed Cheeger constant}

To state the inequality, we will consider partial bipartitions, that is, pairs of disjoint vertex sets $V_1$ and $V_2$, not both empty, whose union $U=V_1\cup V_2$ does not need to be the whole vertex set. We write $\operatorname{vol}(U)=\sum_{u\in U}d_u$ for the volume of $U$ and $|\partial U|$ for the number of edges with exactly one endpoint in $U$.

\begin{definition}
Let $G$ be a signed graph without isolated vertices. For a partial bipartition $(V_1,V_2)$ with $U=V_1\cup V_2$, let $f(V_1,V_2)$ be the number of edges inside $U$ that are frustrated with respect to $(V_1,V_2)$, that is, the positive edges between $V_1$ and $V_2$ and the negative edges inside $V_1$ or inside $V_2$. The \emph{signed Cheeger constant} of $G$ is
\[
h(G)=\min_{(V_1,V_2)}\frac{2f(V_1,V_2)+|\partial U|}{\operatorname{vol}(U)} ,
\]
where the minimum runs over all partial bipartitions.
\end{definition}

The numerator counts the two obstacles that prevent the vertices of $U$ from forming an isolated balanced part, namely the frustrated edges inside $U$ and the edges that join $U$ with the rest of the network. The denominator controls the size of $U$, so that a small set cannot reach a small ratio just because it has few edges. Hence $h(G)$ is small if and only if the network contains a part $U$ that is close to balance (few frustrated edges) and weakly connected to the rest (few boundary edges). If $G$ is connected and balanced, for example, the choice $U=V$ with the balanced factions as $V_1,V_2$ has $f=0$ and $|\partial U|=0$, so that $h(G)=0$.

We now encode a partial bipartition in the vector $x\in\{-1,0,1\}^n$ with $x_u=1$ on $V_1$, $x_u=-1$ on $V_2$ and $x_u=0$ outside $U$, so that every nonzero vector of $\{-1,0,1\}^n$ encodes one partial bipartition. For an edge $\{u,v\}$, the quantity $|x_u-\sigma(uv)x_v|$ is equal to $2$ if the edge is inside $U$ and is frustrated, to $1$ if it belongs to $\partial U$ and to $0$ otherwise. Since moreover $\sum_{u\in V}d_u|x_u|=\operatorname{vol}(U)$, we can express the signed Cheeger constant as
\begin{equation}\label{eq:cheeger-vector}
h(G)=\min_{x\in\{-1,0,1\}^n,\ x\neq0}\ \frac{\sum_{\{u,v\}\in E}|x_u-\sigma(uv)x_v|}{\sum_{u\in V}d_u|x_u|} .
\end{equation}
Note that the numerator of Eq.~\eqref{eq:cheeger-vector} is the 1-norm $\|B^{T}x\|_1$ of the signed gradient introduced in Section~\ref{sec:incidence}.

\subsection{Statement and proof}

\begin{figure}[t]
\centering
\tikzset{
  inV1/.style={circle, draw=black, line width=1.2pt, fill=white, minimum size=3.5mm, inner sep=0pt},
  inV2/.style={circle, draw=black, line width=1.2pt, fill=gray!45, minimum size=3.5mm, inner sep=0pt},
  outU/.style={circle, draw=gray!60, line width=1.2pt, densely dotted, fill=white, minimum size=3.5mm, inner sep=0pt},
  seg/.style={orange!85!black, line width=3pt},
  segtwo/.style={blue!60!black, line width=3pt},
}
\begin{subfigure}[b]{\textwidth}
\centering
\begin{tikzpicture}[x=3.6cm]
  \fill[gray!15] (-0.4,-0.25) rectangle (0.4,0.25);
  \draw[line width=0.8pt] (-1.05,0) -- (1.05,0);
  \foreach \x/\l in {-1/{-1}, -0.4/{-\sqrt{t}}, 0/{0}, 0.4/{\sqrt{t}}, 1/{1}} {
    \draw (\x,-0.08) -- (\x,0.08);
    \node[below=1.5mm, font=\scriptsize] at (\x,0) {$\l$};
  }
  \foreach \x in {-0.8,-0.55} \node[inV2] at (\x,0) {};
  \foreach \x in {-0.25,-0.08,0.12,0.28} \node[outU] at (\x,0) {};
  \foreach \x in {0.55,0.78,1} \node[inV1] at (\x,0) {};
\end{tikzpicture}
\caption{}
\end{subfigure}

\vspace{3mm}
\begin{subfigure}[b]{0.45\textwidth}
\centering
\begin{tikzpicture}[x=4.8cm]
  \draw[line width=0.8pt] (0,0) -- (1.05,0);
  \draw[seg] (0.25,0) -- (0.65,0);
  \foreach \x/\l in {0/{0}, 0.25/{b^2}, 0.65/{a^2}, 1/{1}} {
    \draw (\x,-0.08) -- (\x,0.08);
    \node[below=1.5mm, font=\scriptsize] at (\x,0) {$\l$};
  }
  \node[above=1mm, font=\scriptsize] at (0.125,0) {$0$};
  \node[above=1mm, font=\scriptsize] at (0.45,0) {$1$};
  \node[above=1mm, font=\scriptsize] at (0.825,0) {$0$};
  \node[right, font=\scriptsize] at (1.05,0) {$t$};
\end{tikzpicture}
\caption{}
\end{subfigure}
\hfill
\begin{subfigure}[b]{0.45\textwidth}
\centering
\begin{tikzpicture}[x=4.8cm]
  \draw[line width=0.8pt] (0,0) -- (1.05,0);
  \draw[segtwo] (0,0) -- (0.25,0);
  \draw[seg] (0.25,0) -- (0.65,0);
  \foreach \x/\l in {0/{0}, 0.25/{b^2}, 0.65/{a^2}, 1/{1}} {
    \draw (\x,-0.08) -- (\x,0.08);
    \node[below=1.5mm, font=\scriptsize] at (\x,0) {$\l$};
  }
  \node[above=1mm, font=\scriptsize] at (0.125,0) {$2$};
  \node[above=1mm, font=\scriptsize] at (0.45,0) {$1$};
  \node[above=1mm, font=\scriptsize] at (0.825,0) {$0$};
  \node[right, font=\scriptsize] at (1.05,0) {$t$};
\end{tikzpicture}
\caption{}
\end{subfigure}
\caption{The threshold rounding in the proof of the upper bound of Theorem~\ref{thm:cheeger}. (a) Entries $y_u$ of the eigenvector $y$ on the real line, for a threshold $t$. The vertices with $y_u\ge\sqrt t$ form $V_1$ (white), those with $y_u\le-\sqrt t$ form $V_2$ (grey). The vertices in the shaded interval $(-\sqrt t,\sqrt t)$ are left out of $U$ (dotted borders). (b), (c) Value of $|x^{(t)}_u-\sigma(uv)x^{(t)}_v|$ as a function of the threshold $t\in(0,1]$ for an edge with $a=y_u$, $b=\sigma(uv)y_v$ and $b^2\le a^2$, when $a$ and $b$ have the same sign (b) and opposite signs (c). The expectation over a uniform $t$ is the total length of the coloured segments, weighted by the values written above them.}
\label{fig:rounding}
\end{figure}
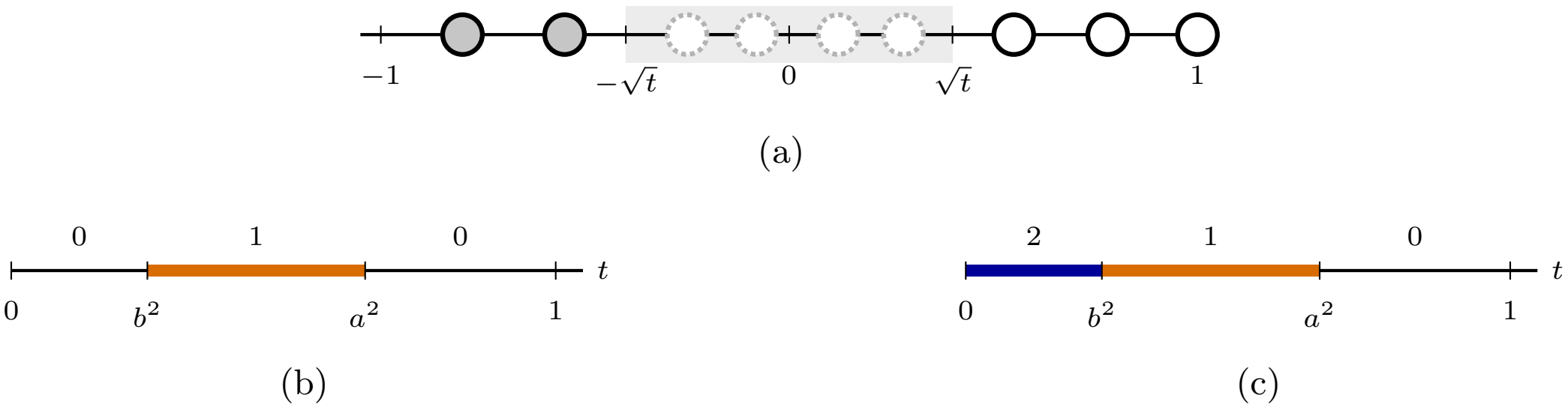

\begin{theorem}[Atay and Liu~\cite{atay_cheeger_2020}]\label{thm:cheeger}
Let $G$ be a signed graph without isolated vertices. Let $\mu_1$ be the smallest eigenvalue of $L_{\mathrm{rw}}=D^{-1}L$. Then
\begin{equation}\label{eq:cheeger}
\frac{\mu_1}{2}\le h(G)\le\sqrt{2\mu_1}.
\end{equation}
\end{theorem}

To get both bounds, we will need to write $\mu_1$ as the minimum of a quotient. Since $D^{-1}L=D^{-1/2}\big(D^{-1/2}LD^{-1/2}\big)D^{1/2}$, the matrix $D^{-1}L$ is similar to the symmetric matrix $D^{-1/2}LD^{-1/2}$, so both matrices have the same real eigenvalues. If we apply the Rayleigh--Ritz theorem to $D^{-1/2}LD^{-1/2}$ and change variables to $z=D^{1/2}y$, we obtain
\begin{equation}\label{eq:mu1-quotient}
\mu_1=\min_{z\neq0}\frac{z^{T}D^{-1/2}LD^{-1/2}z}{z^{T}z}=\min_{y\neq0}\frac{y^{T}Ly}{y^{T}Dy},
\end{equation}
where the minimum is attained at every vector $y$ with $Ly=\mu_1Dy$, that is, at every eigenvector of $L_{\mathrm{rw}}$ with eigenvalue $\mu_1$.

\begin{proof}

We start with the lower bound. Let $x\in\{-1,0,1\}^n$ be the nonzero vector of any partial bipartition. For each edge $\{u,v\}$, the number $t_{uv}=|x_u-\sigma(uv)x_v|$ takes one of the values $0$, $1$ or $2$, for which $t_{uv}^2\le2t_{uv}$ (since $0\le0$, $1\le2$ and $4\le4$). If we use the expression of the energy as a sum over edges, we obtain
\[
x^{T}Lx=\sum_{\{u,v\}\in E}t_{uv}^2\le2\sum_{\{u,v\}\in E}t_{uv}.
\]
On the other hand, $x_u^2=|x_u|$ for $x_u\in\{-1,0,1\}$, so the denominator $x^{T}Dx=\sum_{u\in V}d_u|x_u|=\operatorname{vol}(U)$ is positive because $x\neq0$ and $G$ has no isolated vertices. By Eq.~\eqref{eq:mu1-quotient},
\[
\mu_1\le\frac{x^{T}Lx}{x^{T}Dx}\le2\,\frac{\sum_{\{u,v\}\in E}|x_u-\sigma(uv)x_v|}{\sum_{u\in V}d_u|x_u|}.
\]
If we take the minimum over all nonzero $x\in\{-1,0,1\}^n$ and use Eq.~\eqref{eq:cheeger-vector}, we obtain $\mu_1\le2h(G)$.

For the upper bound, we have to produce a partial bipartition from the real eigenvector of $\mu_1$. To do so, we will round this eigenvector with a threshold and show that, on average over the threshold, the rounded vector has a quotient at most $\sqrt{2\mu_1}$. Let $y\in\mathbb{R}^n$ be an eigenvector of $L_{\mathrm{rw}}$ with eigenvalue $\mu_1$, scaled so that $\max_u|y_u|=1$. For every threshold $t\in(0,1]$, we define the vector $x^{(t)}\in\{-1,0,1\}^n$ by
\[
x^{(t)}_u=\begin{cases}\operatorname{sign}(y_u) & \text{if } y_u^2\ge t,\\ 0 & \text{otherwise.}\end{cases}
\]
In other words, $V_1$ contains the vertices with $y_u\ge\sqrt t$ and $V_2$ those with $y_u\le-\sqrt t$, whereas the vertices with $|y_u|<\sqrt t$ are left out of $U$ (Figure~\ref{fig:rounding}(a)). Since $t\le1$, the vertex where $|y_u|=1$ belongs to $V_1\cup V_2$, so that $x^{(t)}\ne0$. We now choose $t$ uniformly at random in $(0,1]$ and compute the expectations of the numerator $N(t)=\sum_{\{u,v\}\in E}|x^{(t)}_u-\sigma(uv)x^{(t)}_v|$ and the denominator $M(t)=\sum_ud_u|x^{(t)}_u|$ of Eq.~\eqref{eq:cheeger-vector}.

For the denominator, we note that $|x^{(t)}_u|=1$ if and only if $t\le y_u^2$, an event with probability $y_u^2$ because $y_u^2\in[0,1]$. Hence
\[
\mathbb{E}[M(t)]=\sum_ud_uy_u^2=y^{T}Dy .
\]

For the numerator, we fix an edge $\{u,v\}$ and write $a=y_u$ and $b=\sigma(uv)y_v$, so that $b^2=y_v^2$ and $\sigma(uv)x^{(t)}_v$ is equal to $\operatorname{sign}(b)$ if $b^2\ge t$ and to zero otherwise. We will show that
\begin{equation}\label{eq:edge-expectation}
\mathbb{E}\,|x^{(t)}_u-\sigma(uv)x^{(t)}_v|\le|a-b|\,\big(|a|+|b|\big)
\end{equation}
by distinguishing two cases, which Figure~\ref{fig:rounding}(b) and (c) illustrate.
\begin{itemize}
\item If $a$ and $b$ have the same sign (or one of them is zero), we can assume $|a|\ge|b|$. The two rounded values are equal when $t\le b^2$ (both equal to the common sign) or $t>a^2$ (both zero), whereas they differ by $1$ when $b^2<t\le a^2$. The expectation is therefore $a^2-b^2=(|a|-|b|)(|a|+|b|)=|a-b|(|a|+|b|)$, where the last equality uses $|a|-|b|=|a-b|$ for numbers of the same sign.
\item If $a$ and $b$ have opposite signs, the two rounded values differ by $2$ when $t\le\min(a^2,b^2)$ and by $1$ when $\min(a^2,b^2)<t\le\max(a^2,b^2)$. The expectation is therefore $2\min(a^2,b^2)+\big(\max(a^2,b^2)-\min(a^2,b^2)\big)=a^2+b^2$. Since $|a-b|=|a|+|b|$ for numbers of opposite signs, the right-hand side of Eq.~\eqref{eq:edge-expectation} is $(|a|+|b|)^2\ge a^2+b^2$.
\end{itemize}
If we add up Eq.~\eqref{eq:edge-expectation} over the edges and use the Cauchy--Schwarz inequality, we obtain
\begin{align*}
\mathbb{E}[N(t)]&\le\sum_{\{u,v\}\in E}|y_u-\sigma(uv)y_v|\,\big(|y_u|+|y_v|\big)\\
&\le\Big(\sum_{\{u,v\}\in E}\big(y_u-\sigma(uv)y_v\big)^2\Big)^{1/2}\Big(\sum_{\{u,v\}\in E}\big(|y_u|+|y_v|\big)^2\Big)^{1/2}.
\end{align*}
Because $Ly=\mu_1Dy$, the first factor is $(y^{T}Ly)^{1/2}=(\mu_1\,y^{T}Dy)^{1/2}$. To bound the second factor, we use $(|y_u|+|y_v|)^2\le2(y_u^2+y_v^2)$ together with $\sum_{\{u,v\}\in E}(y_u^2+y_v^2)=\sum_ud_uy_u^2=y^{T}Dy$, an identity that is true because $y_u^2$ appears once for every edge incident to $u$. The second factor is therefore at most $(2\,y^{T}Dy)^{1/2}$, so that
\[
\mathbb{E}[N(t)]\le\sqrt{2\mu_1}\;y^{T}Dy=\sqrt{2\mu_1}\;\mathbb{E}[M(t)].
\]
In other words, the random variable $N(t)-\sqrt{2\mu_1}\,M(t)$ has a nonpositive expectation, so there is at least one threshold $t\in(0,1]$ with $N(t)\le\sqrt{2\mu_1}\,M(t)$. Since $M(t)>0$ for this threshold, Eq.~\eqref{eq:cheeger-vector} gives $h(G)\le N(t)/M(t)\le\sqrt{2\mu_1}$.
\end{proof}

\subsection{Consequences}

By Eq.~\eqref{eq:cheeger}, $\mu_1$ is small if and only if $h(G)$ is small, that is, if and only if the network contains a nearly balanced part that is weakly connected to the rest. To see this in Figure~\ref{fig:cheeger}, let us consider a path of $k$ vertices and take $V_1$ to be the path and $V_2=\emptyset$. This partial bipartition has no frustrated edge and a single edge towards the complete graph. Its volume is $\operatorname{vol}(U)=2k-1$ because the end vertex of the path has degree one while the other $k-1$ vertices have degree two, so $h(G)\le1/(2k-1)$. By Eq.~\eqref{eq:cheeger}, we obtain $\mu_1\le2/(2k-1)$, a bound that decreases as the path becomes longer while $\ell(G)=4$ does not change. For $k=5$, the bound is $\mu_1\le2/9$ and the actual value is $\mu_1\approx0.04$.
Furthermore, the eigenvector associated with $\mu_1$ has entries close to zero on the four vertices of the complete graph that are not attached to the path, so every threshold $t$ larger than their squares (about $1.7\times10^{-4}$) leaves these vertices outside $U$. The partial bipartition then separates the path from the frustrated part of the network. 

The same example explains the long transient of the consensus dynamics in Section~\ref{sec:consensus} (Figure~\ref{fig:altafini}(c) of the main text). Since the eigenvector $\psi_1$ of $L$ is localized on the path, the opinions on the complete graph vanish quickly whereas those on the path persist for a long time. A long transient therefore does not imply that the whole network is close to balance.

\end{document}